\documentclass[
  aps,
  prx,
  reprint,            
  superscriptaddress,
  nofootinbib,
  longbibliography,
  floatfix
]{revtex4-2}

\usepackage{amsmath,amssymb,amsfonts,amsthm}
\usepackage{mathtools}
\usepackage{graphicx}
\usepackage{booktabs}
\usepackage{array}
\usepackage{bm}
\usepackage{braket}
\usepackage{xcolor}
\usepackage{xr-hyper}
\usepackage[colorlinks=true,linkcolor=blue,citecolor=blue,urlcolor=blue]{hyperref}

\usepackage{orcidlink}

\theoremstyle{plain}
\newtheorem{theorem}{Theorem}
\newtheorem{proposition}[theorem]{Proposition}

\theoremstyle{definition}

\newcommand{\Rea}{\mathbb{R}}

\newcommand{\psucc}{p_{\mathrm{succ}}}
\newcommand{\Ccl}{\mathcal{C}_{\mathrm{cl}}}
\newcommand{\Shots}{\mathcal{S}}
\newcommand{\Queries}{\mathcal{Q}}
\newcommand{\Gates}{\mathcal{G}}

\begin{document}

\title{A Size--precision Admissibility Criterion for Quantum Advantage\texorpdfstring{\\}{ }
       in Quantum Linear Solvers}

\author{Julien Baglio\orcidlink{0000-0001-6691-6108}}
\email{julien.baglio@unibas.ch}
\affiliation{Center for Quantum Computing and Quantum Coherence (QC2),
  \href{https://ror.org/02s6k3f65}{University of Basel}, Klingelbergstrasse 82, 4056 Basel, Switzerland}
\affiliation{\href{https://ror.org/04jxggp80}{QuantumBasel}, Schorenweg 44b, 4144 Arlesheim, Switzerland}

\date{\today}

\begin{abstract}
Quantum advantage for linear solvers is usually argued from query
complexity, but the decisive quantities lie elsewhere. The quantum cost
factorizes into shots, queries, and gates per query, and the shots,
which read out the state, are not algorithmic. We prove that sampling
$D$ components to accuracy $\epsilon$ takes
$\Omega(D_{\mathrm{eff}}/(\psucc f\epsilon^{2}))$ repetitions, for
post-selection probability $\psucc$, register share $f$ and effective
length $D_{\mathrm{eff}}\le D$; with the solver's inverse, the best
known readout costs $\sqrt{D D_{\mathrm{eff}}/(\psucc f)}/\epsilon$.
Against the classical cost, this gives a two-stage criterion for
advantage, necessary but not sufficient, usable before any
algorithm exists: \emph{an exponent gate}, then \emph{a
constant-factor test}, reduced to one number, the break-even price
$r^{*}$, the classical operations a logical gate may cost, to set
against hardware roadmaps. It originates in AC power flow, where
our Carleman lift removes the per-iteration readout seen as the
main obstacle. Power flow still fails, structurally: on grids of up to
$9{,}241$ buses, readout and data access grow at least as fast as the
classical solve, and much faster with conditioning. The criterion
discriminates: a claimed exponential speedup for elastic waves is at
most polynomial and fails, while the coupled oscillators it builds on
pass, as does a 3D Poisson functional with linear elements and 
closed-form source. As consistency checks, it reproduces and sharpens
three published verdicts by other groups. For the disputed nitrogenase
(FeMoco) benchmark, the price alone decides: $r^{*}\approx10^{10}$ per
logical Toffoli lies between a gate's cost in qubit-cycles and in equivalent
exascale operations, and, for a non-decaying initial-state overlap, we predict 
the quantum route beats an exascale machine at $N=404$ orbitals
\emph{only} if classical cost grows faster than $N^7$ to $N^8$.
\end{abstract}

\maketitle

\section{Introduction}
\label{sec:intro}

Quantum linear solvers are among the few quantum algorithms with an
exponential speedup over the best known classical methods, under
well-defined conditions on how the matrix is accessed and how the answer
is used~\cite{Aaronson2015}. They originate in the seminal work of
Harrow, Hassidim, and Lloyd, who introduced in 2009 one of the central
primitives in quantum computing: the HHL algorithm~\cite{HHL2009}. The
cost of HHL, and of quantum linear solvers in general, is usually
measured by query complexity~\cite{HHL2009,Childs2017,CostaAn2022},
and the resulting exponents are what claims of advantage rest
on. However, those exponents are not the full cost of an answer, and
the gap between the cost induced by query complexity and the full cost
is not a constant factor to be absorbed later: it decides, for a given
problem class and at a given precision, whether any algorithm in the
family of quantum linear solvers can win at all.

That gap has just become easy to state. While this work was being
finalized, the query complexity of the quantum linear systems problem
in the standard sparse-access model was settled at
$\Theta(\kappa\sqrt{s}\log(1/\epsilon))$, with $\epsilon$ the target
accuracy of the solution, $\kappa$ the condition number of the linear
system, and $s$ the sparsity, i.e., the number of nonzeros per
row. This was obtained in two independent publications, one with a
matching algorithm and lower bound~\cite{BravoPrieto2026} and the
other with an independent concurrent lower
bound~\cite{Patel2026}. Preparing the solution state has been
exponentially cheap in accuracy since Ref.~\cite{Childs2017}, and is
now known to be optimally so: its cost grows as
$\log(1/\epsilon)$. The cost of learning what that state contains,
however, has not moved. It is proportional to $1/\epsilon^{2}$ by
sampling and $1/\epsilon$ with the solver's inverse, in both cases
times a factor of the length of the vector read. This factor is not
algorithmic, and it is the focus of our work.

The applications these algorithms target are rarely a single linear system.
They are sequences of them, for example: a Newton-type iteration, a
time-stepped discretization, or an optimization loop; and the quantum
solver sits inside, returning a state that the next step must read. In
particular, the AC power flow problem is a use case where the
resulting obstacle was named explicitly: as reported in
Ref.~\cite{soevarsson2022}, the readout required at every iteration is
what defeats the exponential advantage of a quantum linear solver
placed in that loop. We hence investigate the power flow
problem and remove the loop, using a Carleman linearization of the
fast-decoupled load-flow map, unrolled over $K$ steps, turning the
whole iteration into one sparse linear system whose solution contains
the entire trajectory. A single readout replaces the $K$ per-iteration
readouts, which removes the blocker identified in
Ref.~\cite{soevarsson2022}; see Sec.~\ref{sec:lift}. Our
construction is an instantiation, for the power flow problem, of the
history-state encoding of the quantum ODE
solvers~\cite{Berry2014,LiuKolden2021,Krovi2023}; consuming the whole
history, rather than post-selecting its last step, is Liu and Lin's dense
output~\cite{LiuLin2024}. Carleman embeddings of nonlinear discrete
maps have been studied before, for gradient descent with all steps
stacked into one linear system~\cite{LiuML2024} and for general
discrete dynamical systems~\cite{WuLi2026}. As far as we know, our
work is the first to implement this instantiation for power flow. We
prove (Appendix~\ref{app:lift}) that, for starts close enough to the
solution, the explicit lift converges wherever the iteration it lifts
is locally contracting, with an error bounded uniformly in the number
$K$ of unrolled steps; we find its conditioning cost mild, and its
structure computable by an arithmetic oracle, leaving only the branch
data of the grid to be loaded (Sec.~\ref{sec:lift}).

This implementation has led to our main finding. Indeed, its
application to the power flow problem did not restore the exponential
advantage, and the reason for this failure is not specific to power
flow but more fundamental.
The end-to-end cost of returning a classical answer factorizes into shots,
queries and gates per query; the literature reports the middle
one. Shot cost, which prices the readout, is not an algorithmic cost and is
the critical one when the solution of the quantum linear solver is a
vector, since the quantum state the algorithm outputs must then be
read out. By sampling, reading $D$ components to an accuracy
$\epsilon$ relative to the largest component costs at least of order
$D_{\mathrm{eff}}/(\psucc f \epsilon^{2})$ repetitions, fixed by the
post-selection probability $\psucc$, the fraction of the register carrying the
answer, $f$, the target accuracy $\epsilon$, and the effective length
$D_{\mathrm{eff}}\le D$ of the vector. With the solver run forward and
backward, the best known procedure needs $\sqrt{D
  D_{\mathrm{eff}}/(\psucc f)}/\epsilon$ coherent solves instead. As
such, pricing the readout (especially at the absolute floor $\psucc
f=1$) against the classical cost requires nothing from power flow. It
needs a classical cost exponent, a condition-number exponent,
the growth of the data the solver must load, the answer to whether the
deliverable is a vector or a functional, and, for a vector, its
effective length. For power flow, the readout alone grows more
slowly than the classical solve, but with the data the solver must
load, the quantum cost grows at least as fast, before the condition
number is counted. From the study of the power flow problem, 
we derive \emph{the central contribution of this work that earlier
  analyses of quantum linear solvers do not provide: a two-stage
  admissibility criterion for quantum advantage, necessary though not
  sufficient, that can be evaluated before an algorithm is designed: an
  exponent gate, then a constant-factor test}. We also provide the
procedure to apply it to any problem amenable to linear solvers, see
Sec.~\ref{sec:recipe}.

We provide new instance-level readout bounds with explicit
constants (Theorem~\ref{thm:readout}), proving that, for any readout
that is accurate on the vectors near the solution, reading a solution
vector to an accuracy $\epsilon$ relative to its largest component
takes at least $(\ln[1/(4\delta(1-\delta))]/16)\,D_{\mathrm{eff}}/(\psucc
f\epsilon^{2})$ repetitions by sampling, with
$\ln[1/(4\delta(1-\delta))]/16 = 0.1$ at $95\,\%$ confidence. With
$D_{1/2}$ the number of components within a factor two of the largest,
it takes of order $D_{1/2}/\epsilon$ calls with the solver's inverse,
within a factor $\sqrt{D D_{\mathrm{eff}}}/D_{1/2}$ of the best known
procedure.
The bounds hold at the given vector
rather than in the worst case, so they can be evaluated on measured
data. The sampling bound is tight up to constant and logarithmic
factors, and the coherent bound is tight in the worst case over
vectors~\cite{vanApeldoorn2023}. The readout owes nothing to the matrix, the
encoding, the solver, or the quantum hardware; these enter only through
$\psucc$ and $f$, which can only raise the sampling cost, since
$\psucc f\le1$. Error correction can open the coherent route, which
trades $1/\epsilon^{2}$ for $1/\epsilon$, but no device removes the
factor of the vector's effective length: each component of a vector
spread over $D_{\mathrm{eff}}$ comparable entries is carried by an
amplitude of order $1/\sqrt{D_{\mathrm{eff}}}$, and resolving such an
amplitude to a relative accuracy $\epsilon$ is what that factor prices. 

The second stage of the criterion provides a deliverable which can be used
against quantum hardware roadmaps. For a problem of
given size, a single number is calculated, the \emph{break-even price}
$r^{*} = \Ccl/\Gates_{\mathrm{tot}}$. This is the equivalent number of
classical operations one logical gate may cost for the quantum
route, which uses a total number of $\Gates_{\mathrm{tot}}$ logical
gates, such that the quantum solution costs no more than the best
known classical solution. This break-even price separates what the
algorithm determines from what the hardware determines. The
algorithmic side fixes $r^{*}$; the hardware side fixes the actual
price of a logical gate, set by the error-correction overhead, the
physical gate time and the classical machine it is compared against. A
hardware roadmap can therefore be held against $r^{*}$ directly, once
the logical width, code distance, and Toffoli throughput of the target
computation are estimated: this is a layout-level estimate, not a new
algorithmic analysis. We set this break-even price against one
operation per gate and against two prices derived from a recent
fault-tolerant estimate~\cite{Low2025}, in Sec.~\ref{sec:two_stage}:
$1.4\times10^{8}$ physical qubit-cycles per logical Toffoli gate (a
work price), and the $3.4\times10^{13}$ operations an exascale machine
performs in the average time of one such gate (a time price).

We present a check of the criterion against three published analyses
independent of this work: (i) the computation of the electromagnetic
scattering cross section of an arbitrary target, proposed with a
preconditioned quantum linear solver in Ref.~\cite{Clader2013}, whose
circuit was built and costed in Ref.~\cite{Scherer2017}; (ii) the
analysis of a quantum finite-element method for the Poisson
problem~\cite{Montanaro2016}; (iii) the most recent study, the lattice
Boltzmann equation in computational fluid
dynamics~\cite{Jennings2026}. In each case, the criterion's verdict,
mainly whether the exponent gate is passed, is computed from the
deliverable and the published exponents \emph{before} the comparison
with the conclusion of each paper, rather than after: a test that could
only ever agree would not be worth reporting. The sharpest result
comes from Ref.~\cite{Jennings2026}: applied to their end-to-end
lattice-Boltzmann analysis, the criterion places the cost in the query
count rather than in the sampling floor, since the deliverable is a
scalar drag force, as that analysis finds; applied to its own
exponents, the criterion then recovers its surviving advantage,
$\mathrm{Re}^{0.287}$. We also comment on classical
shadows~\cite{Huang2020} and variational solvers, which could be seen
as ways around the readout floor. The analysis we present in
Sec.~\ref{sec:beyond_floor} shows they are not.

We stress that the test has a discriminative power: it does not
dismiss every problem. A vector deliverable whose components stay
comparable carries a readout that grows with the problem, so against a
near-linear classical solver it passes the gate only if its condition
number barely grows and its data cost little to load. We will show
that the power flow problem fails on that count on our own data, and
that the Poisson field fails in every dimension. A functional of the
same problem escapes the readout factor: asked as accurately as the
mesh allows, it pays $n^{2/3}$ in three dimensions against multigrid's
$n^{1}$ with linear elements, above the critical dimension $d=2$ found by
an earlier finite-element analysis for smooth
solutions~\cite{Montanaro2016}. We also apply the criterion to two
other applications from the literature, ruling out a recent claim of an
exponential speedup for elastic-wave simulation~\cite{Schade2024},
while admitting the coupled oscillators of Ref.~\cite{Babbush2023},
against a linear-time classical method, making explicit the conditions
under which their proven speedup holds. As such, the criterion
discriminates, and problems that pass it exist. None of these verdicts
depends on how our construction is built. 

We also apply the criterion to a disputed claim of quantum advantage in
quantum chemistry, the ground-state energy of the FeMo-cofactor of
nitrogenase~\cite{Low2025,Zhai2026}, and we make several
predictions. At the problem size investigated in the literature, 76
active orbitals, the break-even price is
$r^{*}\approx1.1\times10^{10}$ classical operations per logical
Toffoli gate, and $4.6\times10^{9}$ to $1.8\times10^{13}$ over the
classical protocols of Ref.~\cite{Zhai2026}, all between the work and
time prices above: the comparison turns neither on exponents nor on
overlaps, but on the price of a logical gate. Beyond 76 orbitals, applying the 
criterion turns the comparison into a hardware-portable threshold on
how fast the classical cost of chemical accuracy grows with the active
space, one that classical methods can test: at $404$ orbitals, granted
an overlap that does not decay, the quantum route is faster in
wall-clock time only if that cost grows faster than $N^{7}$ to
$N^{8}$.

It is worth noting that the readout caveat is not new. It was
identified in Ref.~\cite{Aaronson2015}, and then repeated in
end-to-end surveys
since~\cite{Babbush2021,Hoefler2023,Dalzell2025}. The recent
lattice-Boltzmann analysis in computational fluid
dynamics~\cite{Jennings2026} names all three of our factors (readout,
conditioning and data access). However, none of these references
states what the readout caveat becomes when the three quantities those
statements leave generic, $\psucc$, $f$ and $D_{\mathrm{eff}}$, are
\emph{measured} rather than merely bounded. With $\psucc$, $f$ and
$D_{\mathrm{eff}}$ in hand for a specific encoding, and set against a
\emph{measured} classical exponent rather than the dense
$\mathcal{O}(n^{3})$ intuition, the caveat becomes a threshold in size
and precision: a number at which a problem class stops being worth
attempting, and computable in hours on a classical computer, before
any circuit exists. Our work hence transforms a caveat into a
computable threshold that can be applied in advance to a new
application. More explicitly, exponent comparisons appear in
Refs.~\cite{Montanaro2016,Linden2022,Pareek2024}, and the cost of an
error-corrected gate has been set against classical operations in
Refs.~\cite{Babbush2021,Hoefler2023}; our break-even price $r^{*}$
reduces the latter comparison to one number. Our work adds:
(i)~instance-level readout bounds with explicit constants, evaluated
on measured vectors through $D_{\mathrm{eff}}$ and $D_{1/2}$
(Theorem~\ref{thm:readout}); (ii)~the measurement of $\psucc$, $f$ and
$D_{\mathrm{eff}}$ for a concrete encoding; (iii)~the split of the
comparison into an exponent gate that does not depend on $\epsilon$
and a constant-factor test reduced to $r^{*}$, set against reference
prices derived from a published fault-tolerant estimate; and (iv)~a
procedure that names the deliverable first and can be run before any
algorithm is designed.

This paper is organized as follows. Section~\ref{sec:summary}
summarizes the results. Section~\ref{sec:criterion} derives the floor
and the two-stage criterion, and gives the procedure to use it in
practice. We present the power flow problem and the criterion applied
to it in Section~\ref{sec:pf}, including a short description of the
Carleman construction we built for the problem (Sec.~\ref{sec:lift})
before the detailed step-by-step application of the criterion
(Sec.~\ref{sec:pf_verdict}). Section~\ref{sec:beyond} applies the
criterion to the three analyses we did not author, as a cross-check,
examines whether the readout floor can be avoided, then applies the
criterion to the Poisson family and to three applications for which we
make predictions, including the disputed FeMo-cofactor
problem. Section~\ref{sec:discussion} provides a discussion of our
findings and a conclusion. Appendix~\ref{app:readout} proves the
readout bounds; Appendix~\ref{app:lift} gives the power flow
construction, proves its convergence and checks it numerically.

\section{Summary of results}
\label{sec:summary}

We summarize here the criterion and its scope; its results on
the power flow problem, its agreement with independent verdicts, and
its predictions for three applications, among them the FeMo-cofactor
(FeMoco) of nitrogenase; and, finally, the boundaries of our
claims. Sections~\ref{sec:criterion}--\ref{sec:beyond} derive all the
statements made in this summary.

\subsection{The criterion}

The end-to-end cost of obtaining a classical answer from a quantum linear
solver is evaluated as the total number of logical gates needed to
run the calculation end-to-end, $\Gates_{\mathrm{tot}} $, and it is a
product of three factors,
\begin{equation}
  \label{eq:three_factors_summary}
  \Gates_{\mathrm{tot}} \;=\;
  \underbrace{\Shots}_{\text{shots}} \times
  \underbrace{\Queries}_{\text{queries}} \times
  \underbrace{\Gates}_{\text{gates per query}},
\end{equation}
of which the literature conventionally reports the middle one. The
first factor is not algorithmic: because the solution is a quantum state it
must be read out. Reading $D$ components of a vector $x$, each of them
to an accuracy $\epsilon$ relative to the largest component, takes a
number of repetitions
\begin{equation}
  \label{eq:floor_summary}
  \Shots \;\mathrel{\gtrsim}\; \frac{D_{\mathrm{eff}}}{\psucc\, f\, \epsilon^{2}}
\end{equation}
by sampling, up to the constant of Theorem~\ref{thm:readout}(a), set
by the post-selection probability $\psucc$, the fraction $f$ of the
successful state's weight carried by the wanted block, the target
accuracy $\epsilon$, and the effective length $D_{\mathrm{eff}} = \lVert
x\rVert_{2}^{2}/\lVert x\rVert_{\infty}^{2}\le D$ of the vector, and
by nothing else: the matrix, the encoding, the solver, the condition
number, and the hardware enter only through $\psucc$ and $f$, which
can only raise the sampling cost, since $\psucc f\le1$. Reading the
vector coherently instead, with the solver run forward and backward,
trades $1/\epsilon^{2}$ for $1/\epsilon$ but keeps a factor $\sqrt{D
  D_{\mathrm{eff}}}$ of the vector's length. We prove lower bounds
on both routes (the coherent one for procedures that call the solver
as a black box): the first is tight up to constant and logarithmic
factors~\cite{vanApeldoorn2023}, the second up to a factor
$\min\{\sqrt{D},\sqrt{D D_{\mathrm{eff}}}/D_{1/2}\}$ ($1.3$ to
$6.3$ on the vectors of this paper), constants and logarithms, with
$D_{1/2}$ the number of components within a factor two of the largest. Stage~2
therefore prices the coherent route at the cost of the best known
procedure, not at a proven bound; every verdict uses the smaller of
the two (Sec.~\ref{sec:floor}).

Comparing that readout bound against the classical cost $\Ccl(n)$ of the same
problem gives an admissibility test in two stages:

\begin{quote}
  \emph{Stage 1 (exponent gate).} Let $n$ be the characteristic size of
  the problem, and let the classical cost grow as $\Ccl \sim n^{g_{\mathrm{cl}}}$,
  the condition number of the linear system as $\kappa \sim n^{g_{\kappa}}$, the
  readout as $n^{g_{R}}$, and the logical gates per query as $n^{g_{G}}$. The
  quantum cost can fall below the classical one as the problem grows
  \emph{only} if $g_{R} + g_{\kappa} + g_{G} < g_{\mathrm{cl}}$. For a
  functional, $g_{R} = 0$; for a vector whose components stay
  comparable, a fixed fraction of them within a factor two of the largest,
  $g_{R} = 1$; for a matrix that carries data loaded by a circuit, without a
  quantum random-access memory, $g_{G}\ge1/2$ in non-Clifford
  gates. This is decided by exponents, and does not involve the target
  accuracy $\epsilon$ unless the application ties it to the size.

  \emph{Stage 2 (constant-factor test).} For problem classes that clear
  stage~1, the size $n^{*}$ of the problem, at which $\Ccl(n)$ first
  exceeds the readout bound, locates the crossover; for classes that fail it,
  the same equation locates the reverse crossover below which a constant-factor
  advantage may survive. The crossover $n^{*}$ grows at least as
  $\epsilon^{-p/(g_{\mathrm{cl}}-g_{R}-g_{\kappa}-g_{G})}$, with $p = 1$ coherently
  and $p = 2$ by sampling. At a given size, the test is one number, the
  break-even price $r^{*} = \Ccl/\Gates_{\mathrm{tot}}$ of a logical gate in
  classical operations, to be held against the price the hardware achieves: the
  quantum route fails stage~2 at a price $r$ if $r^{*}<r$, and at any price if
  $r^{*}<1$. This is a proof where $\Gates_{\mathrm{tot}}$ is a proven lower bound, as
  for the sampling floor, and an estimate where it is the cost of a best known
  procedure.
\end{quote}

Both stages are computable from measurable quantities before any
algorithm is designed. One branch rule governs which factor binds: if
the deliverable is a \emph{functional} of the solution rather than the
solution vector, it can be recovered by amplitude estimation, the
accuracy cost becomes $1/\epsilon$ inside the circuit, the fraction of
the amplitude the functional sees enters only through its square root,
and the sampling floor is silent. In that case, $\Queries$ or $\Gates$
must bind instead. If the deliverable is the vector, the floor
applies, with its factor $D_{\mathrm{eff}}$.

The break-even price is a quantitative deliverable of the
criterion. It needs no assumption about the hardware, so it can be
compared with any roadmap, and in particular with two reference
prices: a work price of $1.4\times10^{8}$ physical qubit-cycles per
logical Toffoli gate in a recent fault-tolerant
estimate~\cite{Low2025} and a time price of $3.4\times10^{13}$
operations that an exascale machine performs in the average time of
that gate (Secs.~\ref{sec:two_stage}
and~\ref{sec:atlas}).

\begin{figure}[t]
  \centering
  \includegraphics[width=\columnwidth]{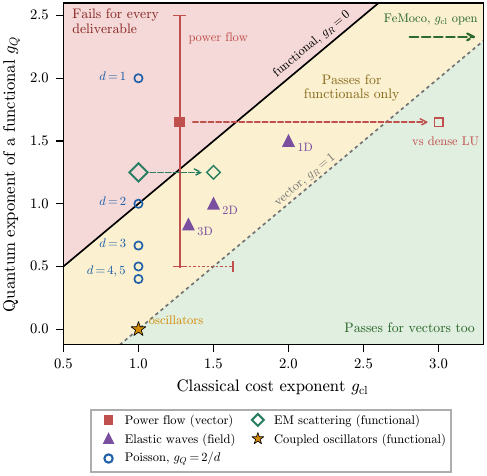}
  \caption{The exponent gate (stage~1). Each problem class sits on a
    point $(g_{\mathrm{cl}},g_{Q})$, the growth exponents of its
    classical cost and of the quantum cost of a functional of its
    solution, $g_{Q}=g_{\kappa}+g_{G}$ plus the readout exponent of
    the functional when the accuracy is tied to the size or its
    overlap with the solution shrinks. Solid line:
    the gate for a functional, $g_{Q}=g_{\mathrm{cl}}$, separating the
    red region (problem failure in all cases) from the yellow region
    (problem passes for functional deliverable only); dotted: the gate
    for a vector with $g_{R}=1$, $g_{Q}=g_{\mathrm{cl}}-1$, separating
    the yellow region from the green region, where the problem passes
    stage~1 also for a vector deliverable. Power flow: bar from
    $\kappa=1$ with the least data-loading cost, $g_{G}=1/2$ (bottom),
    to the external estimate of $\kappa$ (top), square at the measured
    $\kappa$, dotted foot to the fit above a thousand buses, arrow to
    a dense factorization. EM scattering: diamond against an
    $\mathcal{O}(N)$ solver; nested dissection moves it to
    $g_{\mathrm{cl}}=1.5$ in the yellow region. Poisson and elastic
    waves are labeled by dimension.}
  \label{fig:admissibility}
\end{figure}

\begin{figure}[t]
  \centering
  \includegraphics[width=\columnwidth]{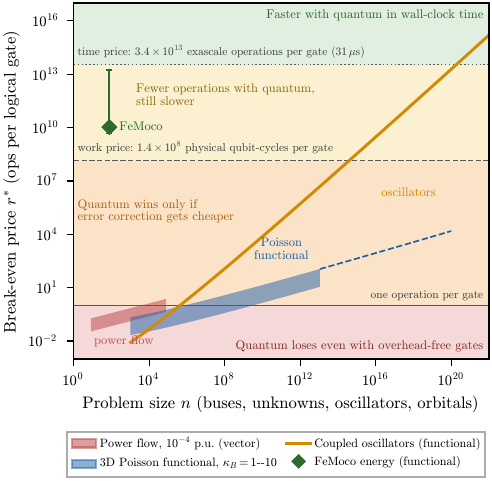}
  \caption{The constant-factor test (stage~2): the break-even price
    $r^{*}$ of Eq.~\eqref{eq:rstar} against problem size, in the units
    of each case. Horizontal lines: one classical operation per
    logical gate (solid), the work price (dashed) and the time price
    (dotted) of Sec.~\ref{sec:two_stage}. A problem passes at a given
    price when it lies above it. Power flow: coherent readout at
    $10^{-4}$~p.u., $\kappa=1$ and one gate per solver call, over the
    measured angle spreads, up to the largest public grid. Poisson:
    the three-dimensional functional, $\kappa_{B}=1$ to $10$, dashed
    beyond the largest size solved. Oscillators: sampling, with
    succinct springs. FeMoco: the $76$-orbital model, diamond at the
    reference classical protocol, bar over the protocols of
    Ref.~\cite{Zhai2026}.}
  \label{fig:breakeven}
\end{figure}

Figure~\ref{fig:admissibility} summarizes
stage~1 as a plane, on several problems discussed below. A class above
its line, the diagonal for a functional and the dotted line for a
vector, fails as the problem grows, at any accuracy; below it, the
constants of stage~2 decide. The vector line is also the one that
iterative refinement must clear (Sec.~\ref{sec:floor}). Figure~\ref{fig:breakeven}
summarizes stage~2 and the interpretation of the break-even price. The
bands in the latter figure, defined in Sec.~\ref{sec:two_stage}, are
set by one operation per logical gate, which ignores error correction,
and by the two reference prices, which count it: in the red band the
quantum route loses even with overhead-free gates; in the orange band
it wins only if error correction gets cheaper; in the yellow band it
needs fewer operations, overhead included, but is still slower than an
exascale machine; in the green band it is faster in wall-clock time as
well. A use case passes at a given price when it lies above it. A use
case whose quantum cost grows exponentially more slowly than the
classical one for increasing size $n$ climbs steeply through the
bands, but at fixed prices any positive stage-1 margin eventually
carries $r^{*}$ into the green band.

\subsection{Scope of the criterion}

The criterion is a \emph{necessary} condition. Failing stage~1 rules
out, at any precision, a quantum advantage that grows as the problem
grows: any advantage is confined to sizes below a reverse crossover,
which stage~2 locates. Failing stage~2 at a price $r$, that is
$r^{*}<r$ at every size of interest, rules it out at the given
precision on hardware of that price, and on any hardware if $r^{*}<1$;
it is a proof where the quantum cost is a proven bound, and a
statement about the best known procedures otherwise. Clearing both
does not establish advantage: it only means the obstruction this paper
prices is not the binding one for a quantum advantage claim. The
criterion is a gate applied early and cheaply, not a substitute for
the resource analysis that follows when an application passes it.

It applies to \emph{any} fault-tolerant quantum linear solver on any
application: with an outer loop or without one, with a Carleman lift or
none. Indeed, pricing Eq.~\eqref{eq:floor_summary} needs only
a classical cost exponent, a condition-number exponent, the growth of
the data the oracle loads, and whether
the deliverable is a vector or a functional, with the effective length
of the vector if this is the deliverable. Its floor, its branch rule
and its stage~2 are actually applicable beyond quantum linear solvers:
they should bind any quantum algorithm whose deliverable is a vector
encoded in the amplitude of a state, including variational linear
solvers and the final readout of a variational optimization, whereas
stage~1, which prices a $\kappa$-dependent query count, must be
re-derived from each family's own cost model
(Sec.~\ref{sec:discussion}). It is silent, by construction, on answers
returned as classical objects, as by annealing and regression
surrogates, which pay no such floor. Hence, they are not addressed
here.

\subsection{Application of the criterion: power flow, independent
  verdicts, and three predictions}

Power flow is the problem from which we derived the criterion. The
first hardware study named the per-iteration readout of the classical
outer loop as the barrier to a quantum advantage on this
problem~\cite{soevarsson2022}; we remove it with a Carleman lift that
unrolls the fast-decoupled iteration into one sparse linear system, so
that one readout replaces $K$ iterations (Sec.~\ref{sec:lift} and
Appendix~\ref{app:lift}). Power flow nevertheless fails stage~1 on our
own data: on the fit over fifteen grids of up to $m=9{,}240$ non-slack
buses, we have $g_{\mathrm{cl}}=1.27$. The readout alone, $g_{R}=1$,
grows more slowly than the classical solve, but with the data access,
$g_{G}\ge1/2$, the quantum cost grows at least as fast as it before
the condition number is counted (the fit above a thousand buses does
not resolve that margin), and much faster once it is: $\kappa \propto
m^{1.15}$ after equilibration and $\kappa\propto m^{2}$
unequilibrated~\cite{Pareek2024,Khanpour2026} (see
Sec.~\ref{sec:pf_verdict}). Granted $\kappa=1$, a block-encoding
normalization $\alpha=1$, one gate per query and ideal post-selection,
a solver held to sampling is excluded at the $10^{-4}$ per-unit (p.u.)
tolerance the application requires, and one run with its inverse pays
more for the readout than the classical solve costs on fourteen of the
fifteen grids, the largest included.

We have applied the criterion to three published analyses as
consistency checks, and it is consistent with each of them, see
Table~\ref{tab:cases}, which collects every case of this paper, and
Sec.~\ref{sec:validation} for the details. Besides power flow, we have
applied the criterion to the electromagnetic (EM) scattering cross
section~\cite{Clader2013}, to the Poisson problem, including a
finite-element method~\cite{Montanaro2016}, and to the lattice
Boltzmann equation of computational fluid
dynamics~\cite{Jennings2026}. In every case, the criterion's verdict 
is computed from the deliverable and the published exponents alone,
and only then is it compared with the published conclusion.

For electromagnetic scattering, a cross section read on a contour
fails stage~1 against an $\mathcal{O}(N)$ solver and passes against nested
dissection, where the binding cost sits in the query and gate
factors $\Queries\Gates$ of Eq.~\eqref{eq:three_factors_summary}, as the
circuit count of Ref.~\cite{Scherer2017} finds. The Poisson rows are
our own application of Sec.~\ref{sec:generality}, for which no
independent verdict exists; the functional shares a row with the
finite-element analysis because both locate the same critical
dimension, while the field, read as a vector, fails in every
dimension.

\begin{table*}[t]
  \centering
  \small
  \setlength{\tabcolsep}{4pt}
  \begin{ruledtabular}
  \begin{tabular}{@{}>{\raggedright\arraybackslash}p{0.12\textwidth}
                    >{\raggedright\arraybackslash}p{0.08\textwidth}
                    >{\raggedright\arraybackslash}p{0.10\textwidth}
                    >{\raggedright\arraybackslash}p{0.10\textwidth}
                    >{\raggedright\arraybackslash}p{0.13\textwidth}
                    >{\raggedright\arraybackslash}p{0.17\textwidth}
                    >{\raggedright\arraybackslash}p{0.20\textwidth}@{}}
    Case & Deliv\-erable & $g_{R},\,g_{\kappa},\,g_{G}\mid g_{\mathrm{cl}}$
      & Stage~1 & Stage~2: $r^{*}$ & Earlier verdict & What the criterion adds \\
    \colrule
    Power flow (Sec.~\ref{sec:pf})
      & Vector & $1$, $1.15^{a}$, ${\ge}0.5\mid1.27$
      & Fails, even at $g_{\kappa}=0$
      & $0.16$ at $9{,}241$ buses ($0.09$--$1.2$ on 15 grids); sampling excluded by $>2\times10^{3}$
      & No advantage: $D\kappa^{3/2}\ll m/s$~\cite{Pareek2024}; $\Omega(m\kappa/\epsilon)$
        against Newton--CG~\cite{Pareek2026}; $\kappa$ grows polynomially~\cite{Khanpour2026}
      & A failure independent of $\epsilon$, against the sparse direct solve deployed,
        where $\kappa$ does not cancel; the sampling exclusion, proven with its constant for the solution state;
        $r^{*}$ on each grid \\
    EM scattering~\cite{Clader2013}
      & Func\-tional (contour) & $1/4$, $1$, $0^{b}\mid1$ ($1.5$)
      & Fails; \textbf{passes} against nested dissection
      & ---
      & Oracle-dominated circuit, classical lead $2\times10^{15}$~\cite{Scherer2017}
      & The published crossover, $4\times10^{7}$ unknowns, is set by a CG comparator that
        pays for $\kappa$; the omitted repetitions raise the lead to ${\sim}10^{18}$ \\
    Poisson functional; FE Poisson~\cite{Montanaro2016}
      & Func\-tional & $2/d$, $0$, $0^{c}\mid1$
      & Fails/\allowbreak Marginal/\allowbreak\textbf{Passes} for $d=1/2/3$ (smooth solution
        for FE at $d>2$)
      & $d=3$: crossover at $7\times10^{5}$--$3\times10^{9}$ unknowns; $110$ at the largest solve
      & Advantage needs $d>2$~\cite{Montanaro2016}
      & The same critical dimension by the same mechanism, plus the size and price at which
        it pays; only for linear elements and a closed-form source \\
    Poisson field
      & Vector & $1+2/d$, $0$, $0\mid1$
      & Fails for every $d$
      & ---
      & ---
      & Rejects the field at every size while admitting the functional of the same problem \\
    Lattice Boltzmann~\cite{Jennings2026}
      & Func\-tional (drag) & in $\mathrm{Re}$
      & $\Queries$ binds, $\mathrm{Re}^{0.287}$
      & ---
      & Bounded advantage $\mathrm{Re}^{0.287}$ at $d=2$~\cite{Jennings2026}
      & The dimensional pattern and the surviving advantage, from the published exponents
        alone \\
    Elastic waves~\cite{Schade2024}
      & Field (receiver) & $1\,(0.5)$, $1/d$, ${\ge}0.5\mid1+1/d$
      & Fails (marginal)
      & ---
      & Exponential speedup claimed~\cite{Schade2024}
      & At most polynomial, and a failure when the wavefield is read \\
    Coupled oscillators~\cite{Babbush2023}
      & Func\-tional & $0$, $0$, $0\,(0.5)\mid1$
      & \textbf{Passes}
      & $10^{3}$ at $10^{9}$ oscillators; work price at
        $4\times10^{14}$, time price at $2\times10^{20}$
      & Exponential speedup proven~\cite{Babbush2023}
      & The size at which the speedup pays at each price, and what the wave equation lacks
        to inherit it \\
    FeMoco energy~\cite{Low2025,Zhai2026}
      & Func\-tional & $0^{d}$, $1.1$, $1.0\mid{}$open
      & \textbf{Condi\-tional}: passes if $g_{\mathrm{cl}}>2.1$--$3.4$
      & $1.1\times10^{10}$ ($4.6\times10^{9}$--$1.8\times10^{13}$): between the two prices
      & Disputed: resource estimate~\cite{Low2025} against classical solution~\cite{Zhai2026}
      & The comparison turns on the price of a logical gate; for larger spaces, a threshold
        on $g_{\mathrm{cl}}$ ($7$--$8$ at $404$ orbitals) \\
  \end{tabular}
  \end{ruledtabular}
  \caption{The criterion on every case of this paper, against the earlier verdict on
    each. Exponents of the readout, condition number, gates per query and classical
    cost (Sec.~\ref{sec:criterion}); in parentheses, an alternative deliverable,
    classical solver or data model. Stage~2 counts one logical gate per classical
    operation for the crossovers. $^{a}$Equilibrated; $2$ for the unequilibrated
    estimate of Ref.~\cite{Pareek2024}. $^{b}$Geometry computed rather than loaded.
    $^{c}$Optimal preconditioner, accuracy tied to the mesh, source and functional in
    closed form. $^{d}$For an initial-state overlap that does not decay with size.}
  \label{tab:cases}
\end{table*}

The lattice Boltzmann row is contemporaneous and independent:
Ref.~\cite{Jennings2026} establishes a bounded advantage for the
lattice Boltzmann equation through an end-to-end analysis with a
purpose-built algorithm. Its deliverable is a drag force rather than a
flow field, so the sampling floor is silent there and the cost sits in
the query factor $\Queries$, as that analysis finds; applied to its
exponents, the criterion then recovers both its dimensional pattern
and its surviving advantage.

We have also applied the criterion to make predictions for three
applications from the literature (Sec.~\ref{sec:atlas}). It rules out
a recent claim of an exponential speedup for elastic waves, admits the
coupled oscillators that claim was modeled on, and reduces the dispute
over FeMoco to the price of a logical gate.

We provide in Table~\ref{tab:cases} the exponents of every case we
have studied, and its break-even price wherever stage~2 applies. In
Fig.~\ref{fig:admissibility}, the results for stage~1 are presented
for every case in the plane of the exponent gate,
$(g_{\mathrm{cl}},g_{Q})$, with $g_{Q}$ the exponent of the quantum
cost of a functional of the solution, its readout included; a vector
deliverable whose components stay comparable adds $g_{R}=1$, which the
dotted line accounts for. We make an exception for the lattice
Boltzmann analysis, whose exponents are taken in the Reynolds
number. Power flow, whose verdict is given above, would appear to pass 
even as a vector against a dense factorization, $g_{\mathrm{cl}}=3$
(arrow, Sec.~\ref{sec:recipe}), but fails against the sparse direct
solve that practitioners actually use. The Poisson 
functional is judged against the diagonal and the field against the
vector line, both with an optimal preconditioner and the accuracy tied
to the mesh (Sec.~\ref{sec:generality}). Electromagnetic
scattering~\cite{Clader2013,Scherer2017} is a functional whose contour
readout adds $g_{R}=1/4$: it fails against an $\mathcal{O}(N)$ solver,
and nested dissection would move it to $g_{\mathrm{cl}}=1.5$, where it
passes. Elastic waves~\cite{Schade2024} are read as the wavefield, and
the coupled oscillators~\cite{Babbush2023} are a functional whose
spring constants are computed rather than loaded
(Sec.~\ref{sec:atlas}). Finally, the FeMoco energy, a functional with
$g_{Q}\approx2.1$ to $3.4$, passes only if its classical cost grows
faster than that along active spaces, an exponent not yet known
(arrow); the $6.6$ observed in occupied orbitals is not an estimate of
it.

In Fig.~\ref{fig:breakeven}, power flow at the $10^{-4}$~p.u.\
tolerance it requires in practice has $r^{*}\approx0.16$ on the
largest measured grid and $r^{*}<1$ on fourteen of the fifteen. Its
band, drawn from the fit of the classical count over the measured
angle spreads and granted $\kappa=1$, enters the orange band above
about $3.6\times10^{3}$ buses at the narrowest spread and reaches
$r^{*}\approx2.3$ at the largest public grid; it rises with size only
because $\kappa=1$ and one gate per solver call are granted, and power
flow fails stage~1 as well (Sec.~\ref{sec:pf_verdict}). The
three-dimensional Poisson functional, with an ideal preconditioner,
has $r^{*}\approx110$ at the largest size solved to date; it rises
polynomially and stays below the work price at every size solved. For
the FeMoco dispute, we get $r^{*}\approx10^{10}$, which lies in the
yellow band for every classical protocol priced
(Sec.~\ref{sec:atlas}). Elastic waves, which fail stage~1 on their
readout and data, are not shown.

\subsection{Boundaries of our results}

Our main contribution is the conversion of the three factors that
bind the cost of quantum linear solvers into a threshold in size and
precision that can be computed with classical resources alone, before
any circuit is built, together with evidence that this threshold sits
where independent analyses find it. Naming these cost factors is, on
the other hand, not new: Ref.~\cite{Aaronson2015} already stated that
vector readout can cost back the quantum speedup of the HHL algorithm,
and conditioning and data access are named, for example, in
Ref.~\cite{Jennings2026}. Using the criterion, however, helps us
sharpen the recent dispute on the FeMoco quantum advantage claim to
the price of a logical gate for the problem.

Implementing the Carleman lift for the power flow problem is also
a contribution of our work, and it resolves the documented obstacle of
the per-iteration readout. The object lifted is a natively discrete
fixed-point iteration rather than the usual time discretization of a
differential equation. However, we remind the reader that the
underlying idea of putting a whole trajectory into one solution vector
is not new in itself: it is the history-state encoding of the quantum
ODE solvers~\cite{Berry2014,LiuKolden2021,Krovi2023}, and consuming
rather than post-selecting that history is Liu and Lin's dense-output
construction~\cite{LiuLin2024}. Carleman embeddings of discrete
maps have been studied for gradient descent~\cite{LiuML2024} and for
general discrete dynamical systems~\cite{WuLi2026}.

\section{End-to-end cost and the admissibility criterion}
\label{sec:criterion}

In this section, we derive the sampling floor and the two-stage
criterion, and we present the practical steps to apply it to a given
problem. Nothing in it depends on a particular application. The problem
from which the criterion originates, power flow, is introduced in
Sec.~\ref{sec:pf}, and the criterion is applied to it in
Sec.~\ref{sec:pf_verdict}; its application to problems from the
literature, independent of our work, is presented in
Sec.~\ref{sec:beyond}.

\subsection{Solution cost as a product of three factors}
\label{sec:three_factors}

As stated in the introduction, resource analyses of quantum linear
solvers conventionally focus on the query complexity of the inversion
and only report this cost. However, that is one factor of three, and it
is not, in general, the largest. Indeed, producing a classical answer at
a target accuracy $\epsilon$ costs a total number of logical gates
\begin{equation}
  \label{eq:three_factors}
  \begin{split}
  \Gates_{\mathrm{tot}}
  \;=\;
  &\underbrace{\Shots}_{\substack{\text{repetitions to}\\ \text{read the answer}}}
  \times
  \underbrace{\Queries}_{\substack{\text{block-encoding}\\ \text{queries}}}\\
  &\times
  \underbrace{\Gates}_{\substack{\text{logical gates}\\ \text{per query}}} .
  \end{split}
\end{equation}
The second factor is what an optimized solver improves, and its worst-case
scaling is now settled: Reference~\cite{BravoPrieto2026} establishes
$\Queries = \Theta(\kappa\sqrt{s}\,\log(1/\epsilon))$ for preparing
the solution \emph{state}, in the standard sparse-access
model, with oracles returning the positions and values of the nonzero
entries of a matrix with at most $s$ per row and with a condition
number $\kappa$. The matching lower bound, obtained concurrently and
independently in Ref.~\cite{Patel2026}, holds in the same model and is
worst-case over that class of matrices. Within the model, no algorithm
can improve its worst-case scaling further. The third factor is set by the
oracle of the fault-tolerant quantum algorithm itself, and, for a
structured problem, it is the arithmetic cost of computing a matrix
entry. We are left with the first factor: the sampling cost, which is
not set by an algorithm and is the focus of our work.

The two sides of the comparison are counted in different units, and
the conversion between them must be stated. The classical cost
$\Ccl(n)$ is the total number of floating-point operations of the
classical solution for the given size $n$ of the problem and at
accuracy $\epsilon$ (a count, not a rate). The quantum cost is the total number
of logical gates, $\Gates_{\mathrm{tot}} = \Shots\,\Queries\,\Gates$ of
Eq.~\eqref{eq:three_factors}, at the same size and accuracy, counted as
two-qubit gates, or as Toffoli gates when the resource estimate of the
existing quantum algorithm reports a Toffoli count,
as for the FeMoco problem (Sec.~\ref{sec:atlas}). They are compared
through a price $r$, the number of classical operations one logical gate is worth:
the quantum route is the cheaper when $r\,\Gates_{\mathrm{tot}} < \Ccl$. Stage~1
of the criterion we present below compares growth exponents and does
not depend on $r$. Stage~2 of the criterion does, and rather than
fixing $r$, we report the value $r^{*}$ at which the two costs are
equal (Sec.~\ref{sec:two_stage}). Every logical gate is priced alike;
the reference prices of Sec.~\ref{sec:two_stage} are those of a logical
Toffoli gate, and charging them to every gate overcharges the quantum route.

The optimal solver pays $\log(1/\epsilon)$ to prepare the state; the
readout pays $1/\epsilon^{2}$ to find out what is in it, or $1/\epsilon$ with
the solver's inverse, and in both cases a factor of the vector's length on top.
Tightening a calculation from one percent to one part in $10^{4}$ costs the
solver a factor of about two and costs the measurement a factor of
$10^{4}$, or $10^{2}$ coherently. Most improvements in the quantum linear systems literature
of the past fifteen years have been to the query factor, which is now
the cheap one in $\epsilon$.

\subsection{The sampling floor}
\label{sec:floor}

The natural objection to any negative resource estimate is that better
constants would change it. We therefore take the argument to its limit: set
\emph{every} factor an algorithm can influence to its theoretical
best. This means: the condition number set to unity, $\kappa = 1$,
a block-encoding normalization set to $\alpha = 1$ (the encoded matrix
is $A/\alpha$), one two-qubit gate per query. We then ask what remains
of the quantum cost.

The first factor of Eq.~\eqref{eq:three_factors} remains, because it is not
algorithmic. The solution of a quantum linear solver is encoded in a quantum
state, and extracting the classical vector from it takes repetitions. To state
how many, we fix what an accuracy means for a vector $x$. In that
case, the deliverable has $D$ components $x_{j}$, each targeted to
within $\epsilon\lVert x\rVert_{\infty}$, so that $\epsilon$ is an
accuracy relative to the largest component. The state carries
$x/\lVert x\rVert_{2}$, on which that requirement is an
$\ell_{\infty}$ error $\epsilon/\sqrt{D_{\mathrm{eff}}}$, with
\begin{equation}
  \label{eq:deff}
  D_{\mathrm{eff}} \;=\; \frac{\lVert x\rVert_{2}^{2}}{\lVert x\rVert_{\infty}^{2}}
  \;\in\; [1, D]
\end{equation}
the effective length of the vector: the number of components that
carry comparable weight. Using amplitude encoding,
$\ket{v}=\sum_{j}v_{j}\ket{j}$ for a given unit vector $v$, a solver
run once delivers the normalized answer $\hat{x}=x/\lVert x\rVert_{2}$
in the state
\begin{equation}
  \label{eq:psi_x}
  \ket{\Psi_{x}} = \sqrt{q}\,\ket{1}\ket{\hat{x}} + \sqrt{1-q}\,\ket{0}\ket{\phi}.
\end{equation}
The states $\ket{1}\ket{j}$, $j=1,\dots,D$, span the wanted block, the
flagged part of the register that holds the answer when the run
succeeds. The state $\ket{0}\ket{\phi}$ collects everything else,
failed runs and the parts of a successful run that do not carry the
answer. The quantity $q=\psucc f$ is the success probability $\psucc$
times the fraction $f$ of the successful state's weight carried by the
wanted block. For any other vector $y\neq0$, $\ket{\Psi_{y}}$ denotes
the same state with $\hat{y}=y/\lVert y\rVert_{2}$ in place of
$\hat{x}$ and the same $q$ and $\ket{\phi}$. In the theorem below, we
hold $q$ and the rest of the register, $\ket{\phi}$, fixed, while the
vector $x$ is the variable.

\begin{theorem}[readout bounds; proof in Appendix~\ref{app:readout}]
  \label{thm:readout}
  Let $x\in\mathbb{R}^{D}$, $x\neq0$, with $D\ge2$, let $0<\epsilon\le
  1/10$ and $0\le\delta<1/2$. Let us also fix $q\in(0,1]$ and
  $\ket{\phi}$. Let $\mathcal{N}_{\epsilon}(x)$ be the set of vectors,
  $x$ included, obtained from $x$ by rotations, each of angle at most
  $7\epsilon$, in one or several disjoint planes of pairs of
  coordinate axes, and consider a procedure that, for every
  $y\in\mathcal{N}_{\epsilon}(x)$ and even when told $\lVert
  y\rVert_{2}$, returns $\tilde{y}$ with $\lVert\tilde{y}-y\rVert_{\infty}\le
  \epsilon\lVert y\rVert_{\infty}$ with probability at least $1-\delta$. Then,
  with $D_{\mathrm{eff}}$ that of $x$:\newline
  \emph{(a)} if it measures $k$ copies of $\ket{\Psi_{y}}$ ($k$ runs
  of the solver), jointly and adaptively in any way, then
  $k \ge \ln\bigl[1/\bigl(4\delta(1-\delta)\bigr)\bigr]\,
  D_{\mathrm{eff}}/(16\, q\epsilon^{2})$;\newline
  \emph{(b)} if it makes $k_{U}$ calls to a unitary preparing $\ket{\Psi_{y}}$, to
  its inverse, or to their controlled versions, and succeeds whichever such
  unitary it is given, then
  $k_{U} \ge [(1-2\delta)/4]\,\sqrt{D_{\mathrm{eff}}/q}\,/\epsilon$;\newline
  \emph{(c)} under the same conditions, if the number $D_{1/2}$ of components of $x$
  with modulus at least $\lVert x\rVert_{\infty}/2$ satisfies
  $D_{1/2}\ge2$, then
  $k_{U} \ge \bigl[1-2\sqrt{\delta(1-\delta)}\bigr]\lfloor D_{1/2}/2\rfloor/(7\epsilon)$.\newline
  The same bounds hold if $\tilde{y}$ is only required to satisfy
  $\min_{\sigma=\pm1}\lVert\tilde{y}-\sigma
  y\rVert_{\infty}\le\epsilon\lVert y\rVert_{\infty}$.
\end{theorem}

Conversely, the procedures of Ref.~\cite{vanApeldoorn2023} read $x$ from
$\widetilde{\mathcal{O}}(D_{\mathrm{eff}}/(q\epsilon^{2}))$ copies, up to a
global sign, and at $q=1$ from
$\widetilde{\mathcal{O}}(\sqrt{D D_{\mathrm{eff}}}/\epsilon)$ calls
to the unitary and its inverse; for $q<1$, given a lower bound on $q$ within a
constant factor, amplifying the flagged block first gives
$\widetilde{\mathcal{O}}(\sqrt{D D_{\mathrm{eff}}/q}/\epsilon)$
controlled calls, up to a global sign
(Appendix~\ref{app:readout}). These are the best known procedures for
a vector of given $D$ and $D_{\mathrm{eff}}$, in the worst case over
such vectors. They return $x/\lVert x\rVert_{2}$; returning $x$ itself
also needs $\lVert x\rVert_{2}$, which in a linear solver costs one
further amplitude estimation, of lower order, which we do not
count. Part~(c) is local in the same sense as~(a) and~(b): the
coherent route costs at least of order $D_{1/2}/\epsilon$, with
$D_{1/2}$ the number of components within a factor two of the
largest. Since each of them carries at least a quarter of the largest
weight, $D_{1/2}\le\min\{D,4D_{\mathrm{eff}}\}$; at $q=1$, (b) and (c)
lie within a factor $\min\{\sqrt{D},\sqrt{D
  D_{\mathrm{eff}}}/D_{1/2}\}$ of the best known procedure, up to
constants and logarithms. For a near-uniform vector, $D_{1/2}\simeq
D$, and (c) gives $\Omega(D/\epsilon)$ with an explicit constant, the
order of the worst case over $D$-dimensional states
(Appendix~\ref{app:readout}).

Part~(a) is the floor of our work. Since every copy costs at least one run of
the solver, a circuit containing at least one entangling gate,
\begin{equation}
  \label{eq:floor}
  \Shots \;\gtrsim\; \frac{D_{\mathrm{eff}}}{\psucc\, f\, \epsilon^{2}}
\end{equation}
is a floor on the total operation count, tight up to the constant of
Theorem~\ref{thm:readout}(a), $\ln[1/(4\delta(1-\delta))]/16 = 0.1$ at
$95\,\%$ confidence (that is, calculated for $\delta=0.05$), and up to
logarithmic factors; in stage~2, we drop the constant and price the
best known readout. It is a property of the deliverable, independent
of the matrix, the encoding, the solver, the condition number and the
hardware. All these factors can only influence the product $q=\psucc
f\le 1$, which, under realistic conditions, is likely $q<1$: it can
only raise the floor. The bound is local rather than a worst case: it
asks the procedure to be accurate only on $x$ and on vectors a
rotation of order $\epsilon$ away, so it depends on $x$ through
$D_{\mathrm{eff}}$ alone. When one component dominates,
$D_{\mathrm{eff}}\to1$ and Eq.~\eqref{eq:floor} reduces to the
$1/(\psucc f\epsilon^{2})$ familiar from estimating a single
amplitude; for a vector whose components are comparable, as the
voltages of a grid or the values of a smooth field are,
$D_{\mathrm{eff}}$ grows with the number of unknowns, and so does the
floor. Prior knowledge that excludes the nearby rotations, such as a
solution known to be a single Fourier mode, places $x$ outside the
hypothesis, and a readout that exploits it can be cheaper, as for
low-rank output states~\cite{PRR3043095}; the classical side can
exploit it too.

We stress that the floor is evaluated with $\kappa = 1$, and in an
inversion built on post-selection, $\psucc$ is governed by $\kappa$, so the
post-selection probability measured at a real operating point does not belong in
it. We therefore report two prefactors. The \emph{absolute floor} sets
$\psucc = f = 1$, which a single system solved once, with its whole register
wanted, attains. The \emph{floor for a given problem} keeps $\psucc = 1$ and
takes $f$ as the application imposes it, for instance when the answer is one
block of a larger register, as in the trajectory encoding of
Sec.~\ref{sec:lift}: $\psucc$ is set by the solver and belongs at its ideal,
while $f$ is set by the problem. If the rest of the register also depends on
$x$, as the earlier iterates of a trajectory do, the theorem does not cover that
state, and the floor for the problem is then the cost of the best known readout,
which reads the wanted block, rather than a proven bound. Three remarks complete
the picture.
\begin{enumerate}
\item \emph{A better solver reallocates the cost; it does not remove it.} The
  optimal algorithm of Ref.~\cite{BravoPrieto2026} returns the solution with a
  success flag of probability at least $1/2$, so $\psucc = \Theta(1)$ at any
  $\kappa$. Both floors above already grant $\psucc = 1$, so neither moves; and
  the constant $\psucc$ is bought with
  $\Theta(\kappa\sqrt{s}\log(1/\epsilon))$ queries, so the $\kappa$-dependence
  leaves $\Shots$ and reappears in $\Queries$. Only the product of the three
  factors is the full quantum cost of an answer.
\item \emph{Coherent readout also reallocates.} With the solver and its inverse,
  the readout costs
  \begin{equation}
    \label{eq:readout_min}
    \mathcal{R}(D,\epsilon) \;=\; \min\Bigl\{\frac{D_{\mathrm{eff}}}{\psucc f\,\epsilon^{2}},\;
    \frac{\sqrt{D\,D_{\mathrm{eff}}}}{\sqrt{\psucc f}\,\epsilon}\Bigr\}
  \end{equation}
  solver calls with the best known procedure, which
  Theorem~\ref{thm:readout}(b) and~(c) show to be tight at $\psucc f =
  1$ up to the factor $\min\{\sqrt{D},\sqrt{D
    D_{\mathrm{eff}}}/D_{1/2}\}$, constants, and logarithms, and up to
  constants and logarithms for near-uniform vectors; the second term
  is the smaller whenever $\epsilon<\sqrt{D_{\mathrm{eff}}/(\psucc f
    D)}$, which for the vectors of this paper is every accuracy of
  interest. The inverse is the price: in the worst case over
  state-preparation unitaries, by the reduction of
  Ref.~\cite{Isogai2026}, forward-only access is not stronger than
  access to copies, so a solver that post-selects by measurement, as
  the circuits of Appendix~\ref{sec:lift_convergence} do, is held to
  the first term, while a fault-tolerant solver implemented as a
  unitary can use the second. The coherent route turns the $1/\epsilon^{2}$ of $\Shots$ into
  $1/\epsilon$ coherent repetitions in $\Queries$, and keeps a factor of the
  vector's length; stage~2 below is computed with Eq.~\eqref{eq:readout_min}.
\item \emph{Iterative refinement trades accuracy for data access.} Solving to
  constant precision, reading the correction, and reloading the residual removes
  the $1/\epsilon^{2}$ factor~\cite{Dalzell2025}, but every round reads the whole
  vector, at a cost that grows with $D_{\mathrm{eff}}$, and reloads a classical
  right-hand side of length $n$. This needs either a quantum random access memory
  (QRAM), the bandwidth bottleneck of Ref.~\cite{Hoefler2023}, or a circuit of
  $\Theta(n)$ gates. A round costs at least of order $n\kappa$, $\Theta(n)$
  gates for each of the $\Omega(\kappa)$ loads of the right-hand side
  in the worst case, so the exponent gate of our criterion, see
  Sec.~\ref{sec:two_stage} below, is not relaxed; beyond that, our
  criterion does not price this route. There are three obstructions: the cost of
  error-corrected gates~\cite{Babbush2021}, the bandwidth of the
  quantum--classical interface~\cite{Hoefler2023}, and readout; they
  are all distinct, and relieving one tends to invoke another.
\end{enumerate}

\subsection{The two-stage test}
\label{sec:two_stage}

The analysis of the sampling floor leads us to the two-stage criterion
we present in this subsection. Equation~\eqref{eq:readout_min} separates the
question into two, and the separation is the useful part because the
stages fail for different reasons and are repaired by different
things. We present the two stages, then make a remark about stage~1
within the sparse-access model behind the optimal query bound of
Refs.~\cite{BravoPrieto2026,Patel2026}, and finally state the branch
rule.

\paragraph{Stage 1: the exponent gate.} Writing the classical cost as
a function of the system size $n$ as $\Ccl \sim n^{g_{\mathrm{cl}}}$,
defining the condition-number exponent $g_{\kappa}$ such that $\kappa
\sim n^{g_{\kappa}}$, the readout exponent $g_{R}$ such that the
readout of Eq.~\eqref{eq:readout_min} grows as $n^{g_{R}}$, and the
gate exponent $g_{G}$ such that the gates per query grow as $n^{g_{G}}$, the
quantum cost can fall below the classical one as $n$ grows only if
\begin{equation}
  \label{eq:stage1}
  g_{R} + g_{\kappa} + g_{G} \;<\; g_{\mathrm{cl}} .
\end{equation}
The gate exponent $g_{G}$ is $g_{G}=0$ for an operator computed arithmetically, such as a
stencil, and at least $1/2$ when the matrix carries data that must be loaded by a
circuit, without a quantum random-access memory, in an amount growing as $n$,
such as the branch parameters of a grid (Appendix~\ref{sec:lift_encoding}). The
value $1/2$ is reached in non-Clifford gates, the unit of the reference prices
below; in all two-qubit gates, loading costs $g_{G}\ge1$. The readout
exponent is fixed by the deliverable. For a functional, or a
vector whose weight stays on a bounded number of components, $g_{R} = 0$ and
the gate is $g_{\kappa}\,+\,g_{G} < g_{\mathrm{cl}}$. For a vector whose components remain
comparable as the problem grows, $D_{1/2}\propto D\propto n$, hence
$D_{\mathrm{eff}}\propto n$, and
$g_{R} = 1$ on either route of Eq.~\eqref{eq:readout_min}, so the gate becomes
$g_{\kappa} + g_{G} < g_{\mathrm{cl}} - 1$: against a near-linear classical
solver, no such deliverable passes unless its condition number barely grows and
its data cost nothing to load. The gate is decided by exponents and involves no
constant and no hardware, and no accuracy target either, unless the application
ties the accuracy to the size, as a discretization error does; $1/\epsilon$ then
enters $g_{R}$ with an exponent of its own (Sec.~\ref{sec:generality}). We call
the gate marginal when its two sides agree within the uncertainty of the fitted
exponents, in which case the constants decide. It is a hard gate in the
asymptotic sense: an application failing it cannot be rescued by better
engineering at large sizes, and any advantage it has lies below a reverse
crossover that only the constants of stage~2 can locate.

\paragraph{Stage 2: the constants.} For problem classes clearing
stage~1, the crossover sits where $\Ccl(n)$ first exceeds the readout
bound of Eq.~\eqref{eq:readout_min} times the cost of a solver
call. Clearing stage~1 is therefore necessary and not sufficient, and
stage~2 is where some applications that pass the first gate are in
practice lost. The driver of stage 2 is the accuracy
$\epsilon$ rather than the size $n$. A classical solver returns its
answer to machine precision at a cost that grows at most
logarithmically in $1/\epsilon$, while the readout grows as $1/\epsilon$
coherently and $1/\epsilon^{2}$ by sampling, so the crossover size $n^{*}$ grows
at least as $\epsilon^{-p/(g_{\mathrm{cl}}-g_{R}-g_{\kappa}-g_{G})}$, with $p=1$ or
$2$ for the two routes. When the exponents nearly cancel, as for a vector
against a near-linear solver, $n^{*}$ is extremely sensitive to them, and the
ratio of the two costs at the largest instance of interest is the robust number
to report (Sec.~\ref{sec:pf_verdict}). For a target of fixed size, stage~2 thus
reduces to one number, the break-even price
\begin{equation}
  \label{eq:rstar}
  r^{*} \;=\; \Ccl(n)\,/\,\Gates_{\mathrm{tot}}(n),
\end{equation}
which is the number of classical operations a logical gate may cost
for the quantum route, with $\Gates_{\mathrm{tot}}$ logical gates,
to break even: the quantum route is the cheaper at any price
$r<r^{*}$.

We read $r^{*}$ against three prices, which are three
assumptions about what one logical gate costs. The first, $r=1$,
prices it as a single classical operation: error correction is free,
the most generous assumption for the quantum route. The other two
count the full error-correction overhead, and are computed from one
fault-tolerant resource estimate, that of Ref.~\cite{Low2025} for the
$76$-orbital FeMoco model~\cite{Li2019}: $9.99\times10^{8}$ logical
Toffoli gates executed in $8.6$~h on $4.5\times10^{6}$ physical
qubits, with a surface-code cycle of $1~\mu$s and a reaction time of
$10~\mu$s. Both prices divide that run by its Toffoli count, so each
logical Toffoli gate carries its share of everything else the run
spends: the Clifford gates, the magic-state factories and the waits for
reactions. The \emph{work price} counts the overhead as operations: the
run occupies $4.5\times10^{6}$ qubits for
$8.6~\mathrm{h}/1~\mu\mathrm{s} = 3.1\times10^{10}$ cycles, that is
$1.4\times10^{8}$ physical qubit-cycles per logical Toffoli gate, its
space-time volume, which we price at one classical operation per
qubit-cycle. While the machine waits on a reaction, its qubits keep
running error-correction cycles, so these idle cycles count as occupied,
as they should in a space-time volume. The \emph{time price} counts the
same overhead as time: the run executes one logical Toffoli gate every
$8.6~\mathrm{h}/9.99\times10^{8} \approx 31~\mu$s on average, the waits
included, during which an exascale machine, at the $1.1\times10^{18}$
floating-point operations per second of Frontier, performs
$3.4\times10^{13}$ operations~\cite{Zhai2026,Zenodo}. Neither is an
exchange rate: the work price ignores the classical control and decoding
each cycle needs, and the time price sets one quantum processor, on
hardware Ref.~\cite{Low2025} projects rather than hardware that exists,
against an exascale machine at its benchmark rate. Nor are they fixed:
Ref.~\cite{Low2025} notes that its error-correction model predates
magic-state cultivation~\cite{Gidney2024} and that its run time may
therefore be a substantial overestimate; a shorter run lowers both
prices, which moves the boundaries of the bands below in favor of the
quantum route.

Both overhead prices are per logical Toffoli gate, and we charge them to
every gate of $\Gates_{\mathrm{tot}}$. This overcharges the quantum
route: each price already includes the Clifford gates of the run it comes
from, a Clifford gate costs far less than a Toffoli gate in a surface
code, and a Toffoli gate needs at least five two-qubit
gates~\cite{Yu2013}, so a count of two-qubit gates exceeds the Toffoli
count of the same circuit. The exception is an arbitrary-angle rotation
counted as one gate, which costs tens of $\mathrm{T}$ gates once synthesized. The
counts we price are dominated by oracle arithmetic (Poisson, the coupled
oscillators) or are Toffoli counts (FeMoco); for power flow, one gate per
query is granted as a lower bound.

The three prices divide the
values of $r^{*}$ into four bands (Fig.~\ref{fig:breakeven}):
\begin{description}
\item[Red, $\bm{r^{*}<1}$] The quantum route loses even with overhead-free gates: it
  needs more logical gates than the classical route needs operations.
\item[Orange, $\bm{1<r^{*}<1.4\times10^{8}}$] It needs fewer logical gates than the
  classical route needs operations, but more operations once each gate is
  counted at the work price; it wins only if error correction becomes cheaper
  than current fault-tolerant estimates imply.
\item[Yellow, $\bm{1.4\times10^{8}<r^{*}<3.4\times10^{13}}$] It needs fewer
  operations even with the qubit-level overhead counted, but is still slower than an exascale
  machine.
\item[Green, $\bm{r^{*}>3.4\times10^{13}}$] It is faster in wall-clock time as well,
  on the projected hardware and against an exascale machine at that rate;
  whether that hardware is built, and what its estimate leaves out, lie outside
  the criterion.
\end{description}
None of the bands presumes an exponential speedup; they compare constant factors
at one size. Across sizes, where both costs follow power laws, $r^{*}$ grows as
$n^{g_{\mathrm{cl}}-g_{R}-g_{\kappa}-g_{G}}$, so the stage-1 margin sets how fast a
case climbs through the bands, and at fixed prices any positive margin eventually
carries $r^{*}$ into the green band; Sec.~\ref{sec:atlas} turns this into a
threshold for the FeMoco problem. Because $r^{*}$ itself assumes no hardware, any other
estimate of what a logical gate costs can be set against it. The
stage-2 crossovers quoted in this paper with a logical gate priced as one
classical operation, or as $10^{3}$, are those at $r=1$ and $r=10^{3}$: the
red--orange boundary and a price in the lower part of the orange band.

\paragraph{Remark on Stage~1: what the optimal query bound implies.} The gate
compares the growth of $\kappa$ against the growth of the classical cost, and
until recently one could object that it presumes a particular solver's
$\kappa$-dependence. With $\Queries = \Theta(\kappa\sqrt{s}\log(1/\epsilon))$
proven optimal in the sparse-access model~\cite{BravoPrieto2026,Patel2026}, the
query cost is \emph{known} to be linear in $\kappa$ there in the worst case,
so $g_{\kappa}$ is the
exponent of the worst-case-optimal algorithm and not of a chosen one: the gate is a
statement about what that algorithm pays, for every algorithm
that uses the solver to prepare the solution state and then reads it, as all
those considered here do; the product of a tomography bound and a query bound
does not cover an algorithm that never prepares that state. The lower bound is
worst-case over all $s$-sparse matrices with condition number $\kappa$, so it
does not cover a solver that exploits structure the model does not
expose, for example, a block encoding built for the specific operator
or a preconditioner applied before encoding. Such structure shows up
as a smaller effective $\kappa$, which is why Step~1 of the procedure
below, describing the practical steps of the criterion, measures
$\kappa$ \emph{after} whatever preconditioning a practitioner would
apply.

For structured positive-definite classes, the query cost can be
$\sqrt{\kappa}$~\cite{OrsucciDunjko2021}, which halves $g_{\kappa}$; at constant
error the lower bound $\Omega(\kappa\sqrt{s})$ is also proven
independently~\cite{Mori2026}. The readout exponent $g_{R}$, by contrast, is fixed
by the deliverable through Theorem~\ref{thm:readout}, and is the same on both
routes of Eq.~\eqref{eq:readout_min} for a vector whose components remain
comparable. The four exponents therefore have different standing:
\begin{itemize}
\item $g_{R}$ is the exponent of the best known readout; the lower
  bound proven here, local to the solution, has the same exponent by
  sampling and, for a vector with $D_{1/2}\propto n$, coherently;
\item $g_{\kappa}$ is tight in the worst case over the sparse-access
  class;
\item $g_{G}\,=1/2$ is optimal in non-Clifford gates for arbitrary
  data loaded by a circuit~\cite{Low2024};
\item $g_{\mathrm{cl}}$ is the cost of the best classical method in
  use, an upper bound.
\end{itemize}
The product of the three factors is a lower bound for algorithms that
run the solver as a black box to prepare the solution state and then
read it, each copy or call costing at least one solver run, with the
query factor taken at its worst case over the class; it does not
compose into a bound for an algorithm that interleaves the two, or
exploits the structure of a particular matrix family. A failed gate is
thus an impossibility for prepare-then-read algorithms that use these
access models as black boxes when it fails at $g_{\kappa}=0$. A
failure driven by $g_{\kappa}$ is a statement about algorithms whose
cost depends on the matrix only through $\kappa$ and $s$, which a
solver exploiting the structure of a particular family may beat, and a
statement about known algorithms beyond them.

\paragraph{The branch rule.} Which factor binds is fixed by what the
application needs back. If the deliverable is a \emph{functional} of the
solution, for example a scalar observable, a cross section, or a drag
force, it is recovered by amplitude estimation: Eq.~\eqref{eq:readout_min}
with $D = D_{\mathrm{eff}} = 1$, at an accuracy cost $1/\epsilon$ inside the
circuit rather than $1/\epsilon^{2}$ in shots, so the sampling floor is
silent, provided the solver can be run backward; one that post-selects by
measurement still pays $1/(\psucc f_{c}\epsilon^{2})$ by sampling. The fraction
of the amplitude the functional sees, its squared overlap $f_{c}$ with the
solution state, then enters only as $1/\sqrt{f_{c}}$, and
$\Queries$ or $\Gates$ must bind. However, if $f_{c}$ shrinks as the problem
grows, as it does for an observable supported on a boundary, then it
is $1/\sqrt{f_{c}}$ which enters stage~1 as a readout exponent
(Sec.~\ref{sec:validation}). If the deliverable is the solution vector, as it
is whenever an operator acts on the components themselves, the floor applies in
full, with its factor $D_{\mathrm{eff}}$.

\subsection{The criterion as a procedure}
\label{sec:recipe}

We present in this subsection a procedure to apply the criterion in
practice. It takes four exponents, the deliverable and the accuracy
target as inputs, and no quantum reasoning until the final step. This
procedure makes the criterion a tool rather than just an observation.

\paragraph{Step 0: name the deliverable.} Decide what the calculation must
return to its caller. If the calculation returns a \emph{functional}
(a scalar observable, a cross section, an aggregate, etc.), the result
is recovered by amplitude estimation, accuracy costs $1/\epsilon$ inside
the circuit, and the sampling floor is silent if the solver can be run backward;
the procedure below still applies, with $D = D_{\mathrm{eff}} = 1$ and the
overlap $f_{c}$ in place of $f$. If instead the calculation returns a \emph{solution vector}, then the
sampling floor applies in full, with its factor $D_{\mathrm{eff}}$. This is the
case whenever a downstream operator acts on the components themselves. Getting this wrong invalidates
everything after it, and it is the step most often left implicit in
the literature.

\paragraph{Step 1: measure the exponents.} Over a family of
instances of increasing size $n$, fit
\begin{equation}
  \label{eq:recipe_exponents}
  \kappa \sim n^{g_{\kappa}},
  \qquad
  \mathcal{C}_{\mathrm{cl}} \sim n^{g_{\mathrm{cl}}} ,
\end{equation}
to get the exponent factors $g_{\kappa}$ and $g_{\mathrm{cl}}$, where
$\kappa$ is the condition number of the $n\times n$ matrix of the
linear problem. For a vector deliverable, measure also the effective length
$D_{\mathrm{eff}}$ of Eq.~\eqref{eq:deff} on the same instances, which fixes the
readout exponent $g_{R}$, and count how the data the oracle must load grow with
$n$, which fixes $g_{G}$.
All are classical measurements on classical objects; no circuit is built.
$g_{\kappa}$ is of the matrix the solver would actually be handed, after
whatever preconditioning or equilibration a practitioner would apply
(noting that block encoding can itself inflate the effective condition
number~\cite{Lapworth2025}), since an unequilibrated condition number
reports the scaling of the rows rather than the difficulty of the
problem.

\emph{The classical exponent is where this procedure is most easily misapplied,
usually inadvertently.} It must be the exponent of the method a practitioner would
actually use on that family --- a sparse direct solve, a multigrid cycle, a
preconditioned iteration --- and \emph{not} of a generic dense factorization. The gap
is not marginal: for the sparse problems of this work, the measured classical
exponent lies between $1$ and $1.27$ where the dense intuition suggests $3$
(Secs.~\ref{sec:pf_verdict} and~\ref{sec:generality}), and substituting one
for the other moves the verdict by orders of magnitude. If a
comparison is to be made against unpreconditioned conjugate gradients,
which asks whether a quantum solver beats a $\kappa$-sensitive Krylov
method rather than the best classical method, that must be stated,
because it is not the same question as whether to build the machine.

\paragraph{Step 2: the exponent gate.} The quantum cost can fall below the
classical one as the problem grows only if
\begin{equation}
  \label{eq:recipe_stage1}
  g_{R} + g_{\kappa} + g_{G} \;<\; g_{\mathrm{cl}} .
\end{equation}
If it fails, no advantage that grows with size exists: no improvement in
constants, hardware, or encoding creates a
crossover at large size, because the quantum cost grows faster than the thing it
is competing with; any advantage is confined below a reverse crossover, which
Step~3 locates when applied to the failing class. This step is decided by four exponents and involves no quantum reasoning
whatsoever. It applies to any \emph{fault-tolerant} quantum linear solver; for a
variational method, $\kappa$ acts through the difficulty of the optimization
rather than through a query count, and $g_{\kappa}$ would have to be re-derived
against whatever governs convergence there before the gate could be applied.

\paragraph{Step 3: the constant-factor crossover.} For a class that
clears the gate of stage~1, find the size $n^{*}$ at which the
classical cost first exceeds the cheapest readout; for one that fails
it, the same equation locates the reverse crossover,
\begin{equation}
  \label{eq:recipe_stage2}
  \mathcal{C}_{\mathrm{cl}}(n^{*}) \;=\; \mathcal{R}(D,\epsilon),
\end{equation}
with $\mathcal{R}$ the bound of Eq.~\eqref{eq:readout_min}, granted one gate per
solver call, $D$ the number of solution components the deliverable needs, and
$\epsilon$ the accuracy the application actually requires, not a
conventional value, since the readout depends on it as a power. Use the smaller of
the two terms for a solver that can be run backward, and the sampling term
otherwise.
Report $n^{*}$ at two
prefactors: the \emph{absolute} floor, $\psucc = f = 1$, which no
sampling readout of a vector can beat by more than the constant of
Theorem~\ref{thm:readout}(a), which is the best known cost for the
coherent route, and which is the operative bound for any method
without a post-selection ancilla; and the floor the application imposes, with
$f\le1$ as the problem's own readout fraction. When the exponents nearly cancel,
report also the ratio $\mathcal{R}/\Ccl$ at the largest instance anyone cares
about, which is robust where $n^{*}$ is not. If $n^{*}$ at the two prefactors
brackets that instance, the answer is that the question is open and the
constants decide it. If both lie above it, the answer is no: no quantum
linear solver reaches an advantage at the sizes of interest, a proof for the
sampling route and a statement about the best known procedure for the coherent one.
If both lie below it, stage~2 is cleared at that size, and the question passes to a
full resource analysis.

Finally, convert the comparison into the break-even price of
Eq.~\eqref{eq:rstar} at the size of interest $n$. Count the quantum route in
logical gates, $\Gates_{\mathrm{tot}} = \Shots\,\Queries\,\Gates$: the readout
$\mathcal{R}$ of Eq.~\eqref{eq:readout_min} in solver calls, times the logical gates
of one call, at least one, or $\Queries\,\Gates$ once the solver is costed. Count
the classical route in floating-point operations, $\Ccl(n)$ at the same accuracy.
Report $r^{*} = \Ccl(n)/\Gates_{\mathrm{tot}}(n)$ and place it against the
reference prices of Sec.~\ref{sec:two_stage}, or against the price of the hardware
under consideration: the quantum route can break even only on hardware whose
logical gate costs fewer than $r^{*}$ classical operations; it fails stage~2 at
price $r$ if $r^{*}<r$, and at any price if $r^{*}<1$.

\paragraph{Step 4: read the verdict with its scope.} Clearing both stages does
\emph{not} establish advantage. It establishes that the obstruction priced here
does not bind, leaving the gate and query factors to be costed by the methods of
Refs.~\cite{Babbush2021,Scherer2017,Dalzell2025}. Failing either stage
does rule out an advantage within the scope stated above: one that
grows with size for stage~1, one at the sizes and price of interest
for stage~2, and that asymmetry is the whole of what the criterion claims.

\paragraph{Cost of running the procedure.} Steps 1--3 require a sparse classical solver,
a condition-number estimate over a size sweep, the effective length of the
solutions it returns, and the application's accuracy target. For the problems in this paper, each took hours, not weeks, and none
required a circuit to be designed, a compiler to be invoked, or a
quantum device to be accessed. That is the point of placing the test
before the engineering rather than after it: the cost of asking is
small enough that there is no reason not to ask first.

\subsection{Where the criterion comes from}
\label{sec:bridge}

The two-stage criterion stated in this section is not bound to any
particular problem and can be applied in general. The only inputs it
needs are a deliverable, four exponents, and an accuracy target. It can
be run before anything quantum is designed.

How we arrived at the criterion, however, is linked to a particular
problem: power flow. This real-world use case is a model of
electric grids, for which the main obstacle for a quantum linear
solver is the per-iteration readout, as stated explicitly in the
literature~\cite{soevarsson2022}. Our study of the problem has led us
to (i) remove that obstacle, with a Carleman lift; (ii) build every
layer of the resulting solver; and (iii) find that the application
still offers no quantum advantage once the full cost of
Eq.~\eqref{eq:three_factors} is counted, and for a reason that lies in
none of the layers. We present that path in Sec.~\ref{sec:pf},
introducing the details of the power flow problem in
Sec.~\ref{sec:pf_fdlf} and the quantum approaches in
Sec.~\ref{sec:pf_soa}, before summarizing the Carleman lift removing
the outer loop in Sec.~\ref{sec:lift}. We then apply the criterion to
the problem, step by step, in Sec.~\ref{sec:pf_verdict}.

\section{The criterion on the power flow problem}
\label{sec:pf}

We now turn to the background problem which led us to the
criterion: the power flow. We present the definition of the problem,
fix the notation we will use from Sec.~\ref{sec:lift} onward, and
state precisely what the existing quantum solutions in the literature
propose, and what they do not settle.

\subsection{The power flow problem and the fast-decoupled load flow}
\label{sec:pf_fdlf}

A power grid is a graph whose nodes are \emph{buses}, where power is
injected or drawn, and whose edges are transmission lines of complex
impedance $z = R + \mathrm{j}X$. The real part of $z$, $R$, is the
resistance and the imaginary part, $X$, is the reactance. For the line
between buses $i$ and $j$, we write $z_{ij} = R_{ij} +
\mathrm{j}X_{ij}$. Each bus carries a voltage magnitude $V$, a phase
angle $\theta$, and active and reactive powers $P$ and $Q$; which two
are known fixes the bus type. A \emph{slack} bus fixes $V$ and
$\theta$ and balances the network, a \emph{PV} bus fixes $P$ and $V$,
a \emph{PQ} bus fixes $P$ and $Q$.

The power flow problem is to recover the unknown angles and voltage
magnitudes at every bus from the known injections and the line
impedances. The network enters through the bus admittance matrix $Y$, with
$Y_{ii} = y_{i} + \sum_{k\ne i} y_{ik}$ and $Y_{ik} = -y_{ik}$ for $i\ne k$,
where $y_{ik}=1/z_{ik}$ is a line admittance and $y_{i} = 1/z_i$ is a
shunt, $z_i$ being the shunt impedance at bus $i$. We work in
per unit (p.u.), so that all quantities are dimensionless, with a base power of
$100$~MVA defining 1~p.u.\ for all power quantities. The slack bus
fixes the reference angle, $\theta = 0$, and holds its voltage
magnitude at a specified value ($1.03$~p.u.\ on the two- and three-bus
systems below).

Kirchhoff's current law $I_{\mathrm{current},i}=\sum_{k}Y_{ik} V_k
e^{\mathrm{j}\theta_k}$ at each bus $i$, where $I_{\mathrm{current},i}$ is the
injected current at bus $i$, gives the power flow equations
\begin{equation}
  \label{eq:pf_equations}
  \begin{aligned}
    P_{i} &= V_{i}\sum_{k} V_{k}
      \bigl[\Re Y_{ik}\cos\theta_{ik} + \Im Y_{ik}\sin\theta_{ik}\bigr], \\
    Q_{i} &= V_{i}\sum_{k} V_{k}
      \bigl[\Re Y_{ik}\sin\theta_{ik} - \Im Y_{ik}\cos\theta_{ik}\bigr],
  \end{aligned}
\end{equation}
with $\theta_{ik} = \theta_{i} - \theta_{k}$. For the construction of
Sec.~\ref{sec:lift} below and its test systems, the network is taken
lossless, $\Re Y = 0$: the map we construct uses the 
susceptances ($\Im Y$ on each line) alone, and keeps every
nonlinearity the lift has to handle. The susceptances are
those of the actual branches, $-X/(R^{2}+X^{2})$ for a series impedance
$R + \mathrm{j}X$. Note that the lossless case is precisely the one
from the three-bus system in the literature~\cite{soevarsson2022}. We
will also study a two-bus system as well as standard IEEE bus
networks, for which the injections are recomputed from the converged
voltages so that the operating point is an exact fixed point of the
lossless map. When we apply the criterion on the power flow problem,
see Sec.~\ref{sec:pf_verdict}, we use the full grid models,
resistances included.

Equations~\eqref{eq:pf_equations} are nonlinear in $(\theta, V)$ and are solved
iteratively. At each iterate, the mismatches
$\Delta P_{i} = P_{i}^{\mathrm{sp}} - P_{i}(\theta, V)$ and
$\Delta Q_{i} = Q_{i}^{\mathrm{sp}} - Q_{i}(\theta, V)$ measure, bus by bus, by
how much the powers implied by the current $(\theta, V)$ fail to match the
specified injections $P^{\mathrm{sp}}$ and $Q^{\mathrm{sp}}$; the solution is
where they vanish. Newton--Raphson's method~\cite{TinneyHart1967} solves the
nonlinear mismatch equations by linearizing them at each iterate, which means
forming and factorizing the full Jacobian every time.
Fast-decoupled load flow (FDLF)~\cite{StottAlsac1974} is a simplified
method which exploits two features of transmission networks: (i) that
$P$ is controlled largely by $\theta$ and $Q$ largely by $V$; and (ii)
that line reactance dominates resistance. These two properties allow the
Jacobian to be replaced by two \emph{constant} real matrices $B$ and
$B'$ built \emph{once} from $\Im Y$\footnote{For the classical count
  when using the two-stage criterion in Sec.~\ref{sec:pf_verdict}, the
standard XB variant is used, where $B$ is built from the series
reactance alone, see Appendix~\ref{app:testsys} for more details.},
with the mismatches divided bus by bus by
$V_{i}$~\cite{StottAlsac1974}. Each iteration $k$ is then the pair of
solves
\begin{equation}
  \label{eq:fdlf}
  \begin{aligned}
    B\,\Delta\theta^{(k)} &= -\,\Delta P\bigl(\theta^{(k)}, V^{(k)}\bigr)/V^{(k)},\\
    B'\,\Delta V^{(k)} &= -\,\Delta Q\bigl(\theta^{(k+1/2)}, V^{(k)}\bigr)/V^{(k)},
  \end{aligned}
\end{equation}
applied in sequence, the divisions being componentwise and
$\theta^{(k+1/2)}=\theta^{(k)}+\Delta\theta^{(k)}$ the angles after
the first solve, with the mismatches $\Delta P$ and $\Delta Q$ the only
nonlinear objects, each of dimension $m$. We stack the phase angles and the
voltage magnitudes of the $m$ non-slack buses in a single state vector,
\begin{equation}
  \label{eq:state}
  x \;=\; \bigl(\theta,\; V - \mathbf{1}_{m}\bigr) \in \Rea^{n_{x}},
  \qquad n_{x} = 2m,
\end{equation}
where $\mathbf{1}_{m}$ is the vector of $m$ ones: subtracting the flat start
$V=1$~p.u.\ places the starting point of the iteration at $x=0$. One full pass
of Eq.~\eqref{eq:fdlf} is then a fixed-point map,
\begin{equation}
  \label{eq:map}
  x^{(k+1)} \;=\; G\bigl(x^{(k)}\bigr) ,
\end{equation}
and it is Eq.~\eqref{eq:map}, not Eq.~\eqref{eq:fdlf}, that Sec.~\ref{sec:lift}
lifts. The power-flow solution is the fixed point $x^{*}=G(x^{*})$. Whether the
iteration reaches it is decided by the \emph{contraction factor}
\begin{equation}
  \label{eq:rho}
  \rho \;=\; \rho\bigl(DG(x^{*})\bigr),
\end{equation}
the spectral radius of the Jacobian of the exact map at its fixed point: the
iteration converges from any start close enough to $x^{*}$ when $\rho<1$, at a
rate set by $\rho$ (Ostrowski's local-convergence theorem for
fixed-point iterations, Theorem~10.1.3 in
Ref.~\cite{OrtegaRheinboldt2000}, gives the convergence, and
Theorem~10.1.4 there the rate), and is not stable at $x^{*}$ when
$\rho>1$: some starts arbitrarily close to $x^{*}$ leave a fixed
neighborhood of it (Theorem~4.38 in Ref.~\cite{Elaydi2005}). This is
the classical fast-decoupled convergence condition.

For the construction of Sec.~\ref{sec:lift}, generator (PV) buses are treated
as PQ buses with their reactive injection held at its value at the solution, the
\emph{all-PQ iteration}, whose fixed point is the operating point
(Appendix~\ref{app:testsys}); it does not enter the criterion, whose classical
cost is that of the textbook iteration. As seen earlier, the condition
number of the matrix of the problem is a key element for the
criterion. We will use the condition number $\kappa(B') =
\sigma_{\max}(B')/\sigma_{\min}(B')$ in the spectral norm, with $B'$
\emph{equilibrated} by Ruiz scaling. This is a diagonal
transformation whose $2m$ scale factors add data of the same order as
the branch data already counted, and that any practitioner in power
flow would apply first. Its column scaling changes the solution
vector, and with it the readout fraction $f$ of Sec.~\ref{sec:floor};
the $f$ we report is that of the unscaled trajectory, and a scaling
that raised it could raise it at most to the $f = 1$ value that the
absolute floor already grants. Another important point is about the
contraction factor $\rho$ of Eq.~\eqref{eq:rho}, of the \emph{exact}
map, which we distinguish throughout from $\rho(J_{N})$, the
contraction of the degree-$N$ truncation used by the lift we will
introduce later. The two agree closely on every system here except
one, and that exception is informative, see
Appendix~\ref{sec:lift_conditioning}.

\subsection{Quantum approaches to power flow}
\label{sec:pf_soa}

The first hardware study of the quantum power flow using a linear
solver can be found in Ref.~\cite{soevarsson2022}. The authors solved
Eq.~\eqref{eq:fdlf} on a superconducting device with a quantum linear
solver in place of the classical one. The conclusion they reach is the
starting point of our journey to the two-stage criterion: with the
solver placed \emph{inside} the Newton-type outer loop, the state must
be measured and re-prepared on every pass, and the resulting
tomography, paid once per iteration, is an obstacle to quantum
advantage in power flow. In the outlook discussion of that work in
2022, the authors raised the question whether the iteration could be
avoided altogether.

Of the AC quantum power-flow schemes we are aware of, all but one
retain the loop: Newton--Raphson with an HHL
core~\cite{ElKhatib2024}, hybrid load flow~\cite{Neufeld2024}, and two
of the three algorithms of Ref.~\cite{Liu2022qpf} place the solver
inside the outer iteration and pay its readout once per pass. Only the
third algorithm of Ref.~\cite{Liu2022qpf} uses a different strategy to
precisely avoid this outer iteration, by running a variational quantum
power flow algorithm, introduced ``to avoid repeatedly uploading and
downloading from quantum devices''; this is exactly our motivation to
introduce a lift that replaces the outer loop with a single
linear solve on a larger matrix. We thus share the
diagnosis highlighted in Ref.~\cite{Liu2022qpf}, but we
differ in the remedy, for the reasons explained by its
authors themselves: the variational route escapes the
loop by leaving the linear-solver class, and the price to pay is that
``we lose the connection between existing classical algorithms'', and
``there is no theoretical argument to guarantee the computational
advantage''. Note that the DC variant of power flow, which is a
simplification of the AC power flow problem, was solved by a quantum
linear algorithm in Ref.~\cite{Eskandarpour2020}, in a single solve
and with no loop to remove.

Hence, while we are not the first proposing a solution to the known
obstacle in quantum power flow, we still are in the context of quantum
linear solvers and the construction we present in 
Sec.~\ref{sec:lift} stays inside the linear solver class: the object
solved is still a linear system, with a condition number, a block
encoding and a query count. Our criterion cannot price the variational
optimization itself, for which no cost model exists, and that is a
limitation of the criterion as much as an argument for the
construction. It does price what the route must still do at the end:
read out its final state, which Ref.~\cite{Liu2022qpf} costs as at
most proportional to the number of buses, a count that leaves out the
accuracy. At the tolerance the application requires, that readout
alone, read coherently, already costs more than the classical solve on
fourteen of our fifteen grids, and more than fifty times as much when
sampled, see Sec.~\ref{sec:pf_verdict}.

On the analytical front, Ref.~\cite{Pareek2024} and then recently
Refs.~\cite{Pareek2026,Khanpour2026} derived limits on fault-tolerant
quantum linear solvers for power flow. Our work agrees with these
three references from a different direction: the compatible conclusion
we reach is obtained constructively. We indeed build the solver,
remove the per-iteration readout of the earlier constructions in the
lift we present in Section~\ref{sec:lift}, and eventually find that
the application is still inadmissible. This shows the limit is not an
artifact of the construction one happens to assume. The construction
removes the per-iteration readout but keeps the truncation error of
the lift: at $N\le2$ its answer does not reach the tolerance from a
flat start (Appendix~\ref{sec:lift_convergence}), and the verdict does
not depend on the construction. Note that Ref.~\cite{Zheng2025} states
the gap for quantum advantage most explicitly: it identifies both data
loading, which ``severely damages the potential quantum speedup'', and
the efficiency of reading $\ket{x}$, which ``could be a potential
threat to quantum speedup''. That analysis, in line with its scope,
does not quantify the gap and calculates the cost of a single circuit
execution rather than the repetitions the answer
requires. Reference~\cite{Pareek2026} comes closest to closing it for
AC power flow, pricing the readout against Newton's method with
conjugate gradients rather than the solver actually deployed
(Sec.~\ref{sec:pf_verdict}).

Finally, there exists another alternative approach to the power flow
problem: reformulating it as a discrete optimization problem for an
annealer or Ising machine. This has been done from four- to
fourteen-bus systems~\cite{Kaseb2024anneal} and then to $118$- and
$1354$-bus cases~\cite{Kaseb2025comb}, and a related line trains
quantum neural networks as power-flow
surrogates~\cite{KasebQNN2024}. Our work does not compare against
these results, because the two-stage criterion of
Sec.~\ref{sec:criterion} prices the cost of \emph{sampling an
  amplitude-encoded solution}, and an annealer returns a bitstring
while a surrogate returns a regression, so neither pays that cost and
neither is addressed by our test.

We conclude this section by summarizing the gap we
close with our work. Indeed, two things are missing from all the
references we have studied so far. The first missing element is
constructive: the per-iteration readout was named as the binding
constraint and, inside the linear-solver class, never removed, so it
has never been possible to ask what a quantum linear solver for power
flow costs \emph{without} it. Our construction in
Section~\ref{sec:lift} removes it. The second missing element is
quantitative: the readout cost that everyone names has never been
priced against the classical algorithm actually deployed, so
``threatens the speedup'' has never been converted into a size and a
precision. Section~\ref{sec:criterion} converts it, and the conversion
turns out to need nothing from power flow: this is precisely why the
criterion is not bound to the first use case we have studied.

\subsection{Quantum power flow without the per-iteration readout}
\label{sec:lift}

\begin{figure*}[t!]
  \centering
  \includegraphics[width=\textwidth]{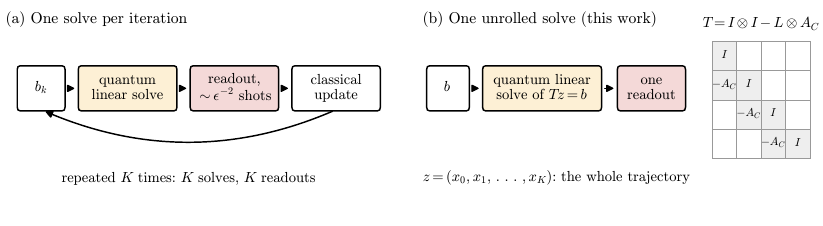}
  \caption{The quantum power flow with linear solvers. (a)~The
    construction of Ref.~\cite{soevarsson2022} and of the schemes that
    kept its loop (Sec.~\ref{sec:pf_soa}): a quantum linear solve with
    a full readout at each of $K$ iterations. (b)~Our construction: a
    Carleman lift unrolled over $K$ steps, with one solve of the
    trajectory system $Tz=b$ (Eq.~\eqref{eq:explicit}) and one
    readout. $T$ is block lower-bidiagonal and is here illustrated
    for $K=3$, with $L$ the lower shift on the step register and
    $A_{C}$ the Carleman matrix.}
  \label{fig:loop_vs_lift}
\end{figure*}

To remove the main obstacle identified in the quantum power-flow
scheme (inside the linear-solver class), which is the per-iteration
readout outlined above, we have
adopted a Carleman linearization, which adjoins the monomials of the
state up to total degree $N$ as new variables, in which a polynomial
map becomes linear~\cite{Carleman1932}. Applied to the degree-$N$
truncation of the fast-decoupled map of Eq.~\eqref{eq:map}, deflated
of its constant monomial and unrolled over $K$ steps, it turns the
whole iteration into one sparse linear system $Tz=b$, with $T =
I\otimes I - L\otimes A_{C}$ for $L$ the shift on the step register
and $A_{C}$ the deflated Carleman matrix, as illustrated in
Fig.~\ref{fig:loop_vs_lift}. Its solution carries the trajectory, so
one readout replaces $K$.

To our knowledge, this is the first construction that removes the
per-iteration readout of quantum power flow while staying inside the
linear-solver class, with a condition number, a block encoding and a
query count; it instantiates, for a discrete fixed-point map, the
history-state encoding of the quantum ODE
solvers~\cite{Berry2014,LiuKolden2021,Krovi2023}, as
Refs.~\cite{LiuML2024,WuLi2026} do for gradient descent and for
general discrete dynamical systems. We give in
Appendix~\ref{app:lift} the construction in detail, we prove its
convergence, and we check it numerically. We provide in this section a
summary of the main properties of our construction:
\begin{enumerate}
\item
  \emph{It is always solvable and, from a start close enough to the solution,
    converges whenever the iteration it lifts is locally contracting.}
  $T$ is unipotent, $\det T = 1$, so the system is solvable even when
  the iteration diverges. For the explicit form of the lift (not the
  descriptor form that is block-encoded, see
  Appendix~\ref{sec:carleman}), and for starts within a radius
  of the solution (we do not evaluate this radius), the answer
  converges wherever the iteration it lifts is locally contracting,
  $\rho(DG(x^{*}))<1$, with an error relative to the exact iteration
  bounded uniformly in the depth $K$. The error tends to a floor
  $\Delta_{N}$, also bounded by a constant times $\lVert
  x_{0}-x^{*}\rVert^{N+1}$ (see
  Proposition~\ref{prop:lift_convergence} in the appendix). The radius
  and the constant depend on $N$. On IEEE~118 in the all-PQ iteration,
  where the iteration is locally expansive, the lifted answer is
  observed not to converge either
  (Appendix~\ref{sec:lift_convergence}); no general converse is
  claimed. From a flat start the floor is not small: on IEEE case9 to
  case57 it lies between $5\times10^{-4}$ and $3\times10^{-2}$ at
  $N\le2$, above the $10^{-4}$ tolerance of
  Sec.~\ref{sec:pf_verdict}.
\item
  \emph{It reproduces the published benchmark on a three-bus network.}
  On the three-bus system of Ref.~\cite{soevarsson2022}, one lifted
  solve at $N=3$, $K=3$ lands $3.5\times10^{-6}$ from the converged
  load flow, against $5.5\times10^{-6}$ for the published classical
  iteration and $9.2\times10^{-6}$ for the published quantum
  route. Noiseless simulations of the emitted HHL circuit approach the
  exact lifted solve as the eigenvalue register grows.
\item
  \emph{Its cost is mild, except for the data.} Unrolling costs
  conditioning mildly, a factor of $3$ to $4$ at $N=1$ and of $11$ to
  $14$ at $N=2$ on IEEE case9 to case57. Deflation raises the readout
  fraction from $0.002$--$0.03$ to $0.23$--$0.33$. The block encoding
  is exact and a sparse-access oracle computes the structure of the
  lift arithmetically, so that only the branch data of the grid are
  loaded, at a cost of at least $m^{1/2}$ gates per query.
\end{enumerate}

Despite the success of the construction in removing the per-iteration
readout, this does not restore quantum advantage. We will now apply
the two-stage criterion following the procedure of
Sec.~\ref{sec:recipe}, which shows why the verdict does not move, and
also why this actually does not depend on the construction: Steps~0
to~3 below use nothing from the construction but its readout fraction
and the data its oracle loads. This is precisely why the criterion is
a general finding, applicable beyond power flow, see
Sec.~\ref{sec:beyond}.

\subsection{The criterion applied to the power flow problem}
\label{sec:pf_verdict}

We now run the procedure of Sec.~\ref{sec:recipe} on power flow, step
by step. Every number below that is measured on a grid, and every fit
to such numbers, is produced by the scripts of Ref.~\cite{Zenodo}.

\paragraph{Step 0: the deliverable.} A load flow returns the voltage angle and
magnitude at every bus. The deliverable is therefore a vector with $D
= 2m$ components, where $m$ is the number of non-slack buses, and the readout
floor applies in full. The construction encodes $x = (\theta, V -
\mathbf{1}_{m})$ of Eq.~\eqref{eq:state}, the deviations from the flat
start, and each component is calculated to the ${\sim}10^{-4}$~p.u.\
tolerance at which fast-decoupled load flow is conventionally
run (in rad for the angles). That tolerance $\epsilon_{\mathrm{abs}}$ is absolute, so
$\epsilon = \epsilon_{\mathrm{abs}}/\lVert x\rVert_{\infty}$ and
Eq.~\eqref{eq:readout_min} reads $\min\{\lVert x\rVert_{2}^{2}/(\psucc
f\epsilon_{\mathrm{abs}}^{2}),\, \sqrt{D}\,\lVert
x\rVert_{2}/(\sqrt{\psucc f}\,\epsilon_{\mathrm{abs}})\}$: the readout
is set by the size of the vector the solver returns.

The conventional
tolerance is one on the power mismatch, and we apply the same figure
to the deliverable, which is the state $x$. To first order, a mismatch
$\tau$ moves the state by at most $\lVert B^{-1}\rVert\,\tau$, and on
the fifteen systems of our study, $\lVert B^{-1}\rVert_{2}$ ranges
from $1.1$ to $2\times10^{2}$~p.u.\ for the angle matrix and from
$1.3$ to $10^{3}$~p.u. for $B'$; holding the state itself to
$10^{-4}$ is therefore the stricter reading, and Table~\ref{tab:floor}
shows how stage~2 of the criterion moves at $10^{-3}$ and
$10^{-2}$. We hold both routes to it: the classical count of Step~1
runs until the state is within $10^{-4}$ of the solution, which takes
up to $2.3$ times the operations of a stop at a $10^{-4}$ mismatch. A
representation relative to a prior estimate would shrink $\lVert
x\rVert_{2}$, and a previous solution would shorten the classical
iteration as well; the numbers below are computed from the flat start,
and the verdict of Step~4 does not depend on them. Whether some
quantity a grid operator needs is a functional instead is taken up in
Sec.~\ref{sec:discussion}.

\paragraph{Step 1: the exponents.} For the classical solver, we count
every operation of the fast-decoupled solve: the numerical
factorization of each of the two fast-decoupled matrices, from the
multiply-adds of its \textsc{SuperLU} factors under the cheaper of two
standard orderings, and, for each iteration from a flat start until
the state is within $10^{-4}$ of the solution, one forward and one
backward solve with each matrix and two evaluations of the
mismatches. We fit the classical cost on the fifteen systems of
our study: the six IEEE cases and the nine PEGASE, RTE 
and Polish models distributed with
\texttt{pandapower}~\cite{Thurner2018,Josz2016}, spanning $m = 8$ to
$9{,}240$ non-slack buses. We obtain
\begin{equation}
  \label{eq:classical_fit}
  \bm{\Ccl \;\approx\; 185\, m^{1.27}},
\end{equation}
with exponent $1.27\pm0.08$ and every grid within a factor $3.1$ of
the fit; the six IEEE cases alone give $264\,m^{1.18}$, which predicts
the count on the $9{,}241$-bus system to within $32\,\%$. The exponent
stays close to one because sparse grid factorizations are rather fast,
so that each iteration costs nearly $\mathcal{O}(m)$ and the
factorization is $0.8$ to $14\,\%$ of the count. The excess over
one comes from the iteration count, largest on the RTE models.

The scatter about Eq.~\eqref{eq:classical_fit} comes from the
iteration count, which follows the grid model rather than its size:
$3$ to $8$ iterations on the IEEE, PEGASE and Polish models, and $15$
to $49$ on the five RTE models. With three iterations on every grid,
the fit is $326\,m^{1.03}$, and $m^{1.12\pm0.03}$ on the
nine grids above a thousand buses, against $m^{1.63\pm0.50}$ for the
actual count on those grids. Stopping at a
$10^{-4}$~p.u.\ mismatch instead, as fast-decoupled load flow
conventionally does, gives $143\,m^{1.26}$, and leaves the state up to
$2\times10^{-3}$ from the solution on the RTE models.

We now turn to the exponents of the quantum cost, starting with the
condition number. Since the query cost grows linearly with $\kappa$
(Sec.~\ref{sec:two_stage}), $g_{\kappa}$ is the exponent with which
$\kappa$ grows with $m$. The literature gives this growth in two ways,
one measured and one proven. Reference~\cite{Pareek2024} measures it:
across $66$ PGLib grids of up to $78{,}484$ buses, the $1$-norm
estimate of the unequilibrated condition number grows as $m^{2}$, so
$g_{\kappa}\approx2$. Reference~\cite{Khanpour2026} proves a lower bound
from the grid topology: the growth is at least linear wherever a
bounded set of buses separates the grid, and quadratic along long
corridors, so $g_{\kappa}\ge1$, rising to $2$ on corridor-like grids.
The criterion, however, asks for the condition number of the matrix
the solver would actually be handed (Sec.~\ref{sec:recipe}), so we
measure it after the Ruiz equilibration of Sec.~\ref{sec:pf_fdlf}. On
our fifteen systems, $\kappa(B')$ grows as $m^{1.15}$, from $63$ on
case9, the smallest system, to $1.7\times10^{5}$ on the
$9{,}241$-bus system, the largest (with a maximum of
$3.7\times10^{5}$ on case300), and barely grows above a thousand
buses, where it stays between $3.7\times10^{4}$ and
$1.7\times10^{5}$. Equilibration thus removes part
of the growth: we take $\bm{g_{\kappa}=1.15}$, and keep
$g_{\kappa}=2$ as the external estimate (Table~\ref{tab:cases}). The
Carleman lift of Sec.~\ref{sec:lift} raises it only slightly. It
multiplies $\kappa$ by $3$ to $4$ at $N=1$, with no growth in $m$, and
by $11$ to $14$ at $N=2$, a factor growing as $m^{0.114}$
(Appendix~\ref{sec:lift_conditioning}). None of these values actually
decides the verdict on the fit over our fifteen grids:
Step~2 below shows that stage~1 fails there even at
$g_{\kappa}=0$, \emph{before} the condition number is counted.

We now set the readout exponent $g_{R}$, which measures how the number
of solver calls needed to read $x$ to the absolute
tolerance $\epsilon_{\mathrm{abs}}$ of Step~0 grows with $m$. The
best known coherent readout costs $\sqrt{D}\,\lVert
x\rVert_{2}/\epsilon_{\mathrm{abs}} =
2x_{\mathrm{rms}}m/\epsilon_{\mathrm{abs}}$ calls, with
$x_{\mathrm{rms}} = \lVert x\rVert_{2}/\sqrt{2m}$ the rms component of
$x$, so it grows at least as $m$ unless the components shrink as the
grid grows. This is not what happens: on the nine grids above a
thousand buses, $x_{\mathrm{rms}}$ lies between $0.087$ and $0.47$,
and $D_{\mathrm{eff}}$ between $0.08\,m$ and $0.24\,m$. The bus angles
spread across the grid, so the readout must resolve a number of
components proportional to $m$. Over the fifteen grids,
$x_{\mathrm{rms}}$ even grows as $m^{0.2}$, so that the coherent
readout grows as $m^{1.2}$.

These exponents do not rest on the best known procedure
alone. Theorem~\ref{thm:readout} bounds the readout from below on each
grid, on both routes, and we fit the exponents across grids to these
instance bounds. The theorem is stated for a tolerance relative to the
largest component, and it holds for the absolute one with $\epsilon =
\epsilon_{\mathrm{abs}}/\lVert x\rVert_{\infty}$, since the
disjointness conditions of Appendix~\ref{app:readout} then become only
weaker. By sampling, Theorem~\ref{thm:readout}(a) gives a constant
times $\lVert x\rVert_{2}^{2}/\epsilon_{\mathrm{abs}}^{2}$, which
grows as $m^{1.41}$ on the fifteen grids. Coherently,
Theorem~\ref{thm:readout}(c) gives $\lfloor D_{1/2}/2\rfloor\lVert
x\rVert_{\infty}/(7\epsilon_{\mathrm{abs}})$ up to the
failure-probability factor, with $D_{1/2}$ the number of components
within a factor two of the largest. This grows as $m^{1.06}$ on the
fourteen grids with $D_{1/2}\ge2$, within a factor $1.3$ to $6.3$ of
the best known coherent readout, up to constants. Every
readout exponent, proven or achieved, is therefore at least about one,
and we take $\bm{g_{R}=1}$, the value most favorable to the quantum
route that the bounds allow: if power flow fails the gate at this
value, it fails it by a wider margin at any other.

Finally, the gates per query grow at least as $m^{1/2}$ in
non-Clifford gates, from the branch data the oracle must load by a
circuit, see Appendix~\ref{sec:lift_encoding}. We therefore have
$\bm{g_{G}\ge1/2}$.

\paragraph{Step 2: the exponent gate.} With $g_{R} = 1$ and
$g_{G}\ge1/2$ against $g_{\mathrm{cl}} = 1.27$, power flow fails the
gate before its condition number is counted: $g_{R} + g_{\kappa} +
g_{G} \ge 1.5 > 1.27$, even at $g_{\kappa} = 0$, that is, even granted
a perfect preconditioner, on the fit over the fifteen grids of our
study. Above a thousand buses, where the iteration counts scatter, the
restricted fit gives $g_{\mathrm{cl}} = 1.63\pm0.50$, which does not
resolve that margin. With the condition number as measured, the
quantum exponent is $2.65$ on our systems and $3.5$ with the external
estimate, well above either fit.

It is important to note that the failure is $\epsilon$-independent:
no precision target and no improvement in constants can create a
crossover. Iterative refinement, see Sec.~\ref{sec:floor}, faces the
same gate. Only for a hypothetical grid whose data cost nothing to
load, for instance through a quantum random-access memory of
polylogarithmic cost per query, would the gate at $\kappa = 1$ read $1
< 1.27$ and pass, with a factor $m^{0.27}$ to spare. However, with the
condition number as actually measured, it fails either way.

\begin{figure}[t]
  \centering
  \includegraphics[width=\columnwidth]{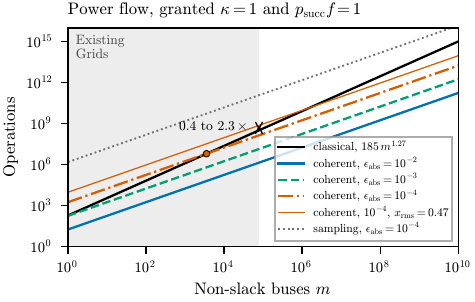}
  \caption{Stage~2 with a logical gate priced as one classical
    operation (ideal overhead-free scenario for the quantum route),
    for the power flow problem: the classical count of
    Eq.~\eqref{eq:classical_fit} (solid black line) against both the
    coherent readout of Eq.~\eqref{eq:readout_min} at $\psucc f=1$ and
    $\kappa=1$ (at three tolerances for the narrowest measured spread,
    $x_{\mathrm{rms}} = 0.087$, with solid blue, dashed green, and
    dash-dotted orange lines for $10^{-2}$, $10^{-3}$, and $10^{-4}$,
    respectively; and at $10^{-4}$ for the widest spread, $0.47$, thin
    solid orange line), and the sampling readout at $10^{-4}$ (dotted
    gray line). The shaded region covers the sizes of existing power
    grids. The label ``$0.4$ to $2.3\times$'' gives the spread of the
    cost at the largest existing public grid, and the dot marks the
    crossover.}
  \label{fig:crossover}
\end{figure}

\paragraph{Step 3: the crossover, granting $\kappa=1$.} Stage~2 asks
whether the readout alone already rules the problem out, granting the
quantum route $\kappa = \alpha = 1$ and one gate per solver call. This
is an ideal setup in which we set aside the data access of
Step~1. Table~\ref{tab:floor} and Fig.~\ref{fig:crossover} compare
Eq.~\eqref{eq:readout_min} against Eq.~\eqref{eq:classical_fit}, with
$D = 2m$ and $\lVert x\rVert_{2} = x_{\mathrm{rms}}\sqrt{2m}$ over the
range of $x_{\mathrm{rms}}$ on the large grids. We perform the
comparison at the two prefactors of Sec.~\ref{sec:floor}: the absolute
floor, $\psucc f=1$, and the actual floor for this problem, $\psucc=1$
with $f\approx0.33$, the largest readout fraction that the deflated
lift delivers on the systems where it was measured. Note that this
value is optimistic for large grids: at $N\ge2$, the higher-degree
blocks of an unscaled trajectory grow as powers of $\lVert x\rVert$,
which is between about $7$ and $50$ there, so $f$ is likely smaller
unless the state is rescaled, and the problem-floor ratios
correspondingly larger.

On the largest system measured, case9241pegase with $9{,}241$ buses,
no extrapolation is needed: for a target
$\epsilon_{\mathrm{abs}}=10^{-4}$, the coherent readout alone, for the
absolute floor, costs $6.4$ times the measured classical solve, and
the sampling readout $2.2\times10^{4}$ times. On the fifteen grids,
the coherent readout costs $0.8$ to $12$ times the classical solve;
case1888rte is actually the only grid for which the cost is below the
classical solve ($0.8$ times it). On the fit, the readout at the
narrowest spread would match the classical count near
$3.6\times10^{3}$ buses, and at the largest public grid it costs $0.4$
to $2.3$ times the classical count over the measured spreads
(Fig.~\ref{fig:crossover}). If we loosen the tolerance (which is not
realistic for a practical application of power flow), the coherent
readout is the cheaper at every size at
$\epsilon_{\mathrm{abs}}=10^{-2}$, and at
$\epsilon_{\mathrm{abs}}=10^{-3}$ at every size at the narrowest
spread and above about $370$ buses at the widest.
By sampling, the corresponding ratios at $10^{-4}$ are
$3.7\times10^{2}$ to $1.1\times10^{4}$ at the absolute floor and
$1.1\times10^{3}$ to $3.2\times10^{4}$ at the problem
floor. Because readout and classical cost differ in
exponent by only $0.27$, and the classical count scatters by up to a
factor $3.1$ between grids, $m^{*}$ is sensitive to the classical fit,
while the ratios measured on the grids themselves are not. The
problem-floor columns in Table~\ref{tab:floor} use amplitude
amplification for the dilution, the best known route rather than a
proven bound, and the readout fraction measured on small systems,
which is optimistic for large grids at $N\ge2$, so they understate the
quantum cost. Our own operating point on IEEE case14, at $N=2$ and
$K=3$, gives $\psucc f = 0.0056$, dominated by post-selection loss,
$\psucc = 0.024$ at $\kappa \approx 760$; importing it into a $\kappa
= 1$ calculation would multiply the sampling cost by $180$ and the
coherent one by $13$: Table~\ref{tab:floor} excludes it.

\begin{table}[t]
  \centering
  \begin{ruledtabular}
  \begin{tabular}{lcccc}
    & \multicolumn{2}{c}{Absolute, $\psucc f = 1$}
    & \multicolumn{2}{c}{This problem, $\psucc f = 0.33$} \\
    $\epsilon_{\mathrm{abs}}$ & $\mathcal{R}/\Ccl$ & $m^{*}$ & $\mathcal{R}/\Ccl$ & $m^{*}$ \\
    \colrule
    $10^{-2}$ & $0.0043$--$0.023$ & $<1$
              & $0.0074$--$0.040$ & $<1$ \\
    $10^{-3}$ & $0.043$--$0.23$ & $<1$
              & $0.074$--$0.40$ & $6$ \\
    $\bm{10^{-4}}$ & $\bm{0.43}$--$\bm{2.3}$ & $\bm{3.6\times10^{3}}$
              & $\bm{0.74}$--$\bm{4.0}$ & $\bm{2.7\times10^{4}}$ \\
    $10^{-5}$ & $4.3$--$23$ & $1.6\times10^{7}$
              & $7.4$--$40$ & $1.2\times10^{8}$ \\
  \end{tabular}
  \end{ruledtabular}
  \caption{The coherent readout $\mathcal{R}$ of
    Eq.~\eqref{eq:readout_min} against the classical cost of
    Eq.~\eqref{eq:classical_fit}, granted $\kappa = \alpha = 1$ and
    one gate per solver call, each priced as one classical operation
    ($r=1$ in Eq.~\eqref{eq:rstar}), at absolute tolerance
    $\epsilon_{\mathrm{abs}}$. $\mathcal{R}/\Ccl$ is evaluated at
    $78{,}484$ buses, the largest public grid model~\cite{Pareek2024},
    over the rms component $x_{\mathrm{rms}} = 0.087$ to $0.47$
    measured on the nine grids above a thousand buses; $m^{*}$, the
    size at which the classical cost overtakes the readout, is given
    at the narrowest spread, and $<1$ means the readout is the cheaper
    at every size. The bold row is the ${\sim}10^{-4}$~p.u.\ tolerance
    at which fast-decoupled load flow is conventionally run. Computed
    with the unrounded fit of Eq.~\eqref{eq:classical_fit},
    $184.8\,m^{1.274}$.}
  \label{tab:floor}
\end{table}

Stage~2 thus excludes a solver using sampling and is indicative for
the coherent route (one run with its
inverse). Theorem~\ref{thm:readout}(a) makes the sampling floor
rigorous, with a constant equal to $0.1$ at $95\,\%$ confidence: a
solver that post-selects by measurement is excluded at $10^{-4}$ on
the $9{,}241$-bus system by a factor of more than $2\times10^{3}$, and
by more than $50$ on every grid measured, even at $\kappa = 1$ when
conditioning is not taken into account. This is proven for a
solver that returns the solution state itself; the lifted state of
Sec.~\ref{sec:lift} also carries blocks that depend on $x$, which the
theorem does not cover (see Sec.~\ref{sec:floor}), and for it the exclusion
is an estimate, with these margins. The coherent readout is the
cost of the best known procedure, matched, up to the factor
$\min\{\sqrt{D},\sqrt{D D_{\mathrm{eff}}}/D_{1/2}\}$ ($1.3$ to $6.3$
on these grids), a constant and logarithms, by a lower bound at this
vector for procedures that call the solver as a black box
(Theorem~\ref{thm:readout}(b) and~(c)). Its factor of $6.4$ is
a statement about cost, not an impossibility, and it shrinks at looser
tolerance, below one at $10^{-3}$. It also shrinks with the size of
the grid, since the classical count grows faster than the readout; a
warm start shrinks the readout, but it also shortens the classical
iteration.

In the terms of Eq.~\eqref{eq:rstar}, $r^{*}\approx0.16$ on this
system and $0.09$ to $1.2$ over the fifteen grids, counting one gate
per solver call: the coherent route with the best known readout loses
on fourteen of the fifteen grids measured.  On the largest grid, there
is no quantum advantage even if a logical gate cost a sixth of a
classical operation. The exception, case1888rte, at $r^{*}\approx1.2$,
combines a slowly converging fast-decoupled iteration, $45$
iterations to the tolerance, with a narrower angle spread than the three
$6{,}500$-bus RTE grids, which converge as slowly. The verdict rests
on stage~1, which needs neither $\kappa = 1$ nor a tolerance.

\paragraph{Step 4: the final verdict.} Power flow is inadmissible at
any accuracy by stage~1, as the grid grows, on our own data:
on the fit over our fifteen grids even before its condition number is
counted, and on every fit, including the one restricted to grids above
a thousand buses, once it is. Stage~2 adds that, at the tolerance the
application requires and granting every possible idealization
($\kappa=\alpha=1$, $\psucc f=1$, one gate per solver call, and a gate
priced as one classical operation), a solver held to sampling is
excluded outright, provably for one that returns the solution state
itself. In addition, a solver run with its inverse, using
the best known coherent readout, pays more for the readout alone than
the classical solve costs, on fourteen of the fifteen grids
measured. Steps~0 to~3 used nothing from the construction but its
readout fraction and the data its oracle loads; the verdict was
available before any of it was built. For a quantum linear solver that
prepares the solution and reads it out, with the grid data loaded by a
circuit, quantum advantage for power flow is thus excluded.

\paragraph{Relation to an existing advantage condition.}
Reference~\cite{Pareek2024} gives an advantage condition for power
flow, in our notation $D\kappa^{3/2} \ll m/s$ for a readout of $D$
components on $m$ buses with row sparsity $s$, and reaches the same
verdict on the same problem. We are thus not the first to reach it,
and both analyses carry the length of the readout. Three things,
however, separate the test used here. First, the condition in
Ref.~\cite{Pareek2024} is a single inequality that carries the
accuracy implicitly, through $D$, while our work measures the readout
length as $D_{\mathrm{eff}}$ and splits an exponent gate that never
sees $\epsilon$ from a crossover that does. The split is what keeps
the verdict stable when the accuracy required is in dispute, since
loosening it moves stage~2 and leaves stage~1 unchanged. Second, their
classical reference is the conjugate-gradient method, whose own
cost grows with $\kappa$, while ours is the sparse direct solve actually
deployed; Sec.~\ref{sec:validation} shows how much that choice can decide on
its own. Third, their condition is derived for DC and fast-decoupled power
flow, while the test here needs only a measured classical exponent and the type
of the deliverable, and Sec.~\ref{sec:beyond} applies it beyond power flow.

The same group's analysis of AC power flow~\cite{Pareek2026} is closer
still, and we state the overlap precisely. It separates the quantum
cost into state preparation, propagation and tomography, takes the
tomography from  Ref.~\cite{vanApeldoorn2023} at $\Theta(m/\epsilon)$
for $m$ buses, multiplies it by a solve linear in $\kappa$, and
obtains the end-to-end lower bound $\Omega(m\kappa/\epsilon)$. Our
coherent readout for power flow, $\sqrt{D}\,\lVert
x\rVert_{2}/\epsilon_{\mathrm{abs}}$ of order
$m/\epsilon_{\mathrm{abs}}$, is of the same form. What differs is
again the comparator and what the test separates. Against
Newton--Raphson with conjugate gradients on the normal equations,
whose cost carries $\kappa$ as well, $\kappa$ cancels and the
quantum-to-classical ratio is set by $\epsilon$ alone. Against the
sparse direct solve, it does not cancel, and the exponent gate fails
before the tolerance enters. The two-stage split, the sampling route
and its $D_{\mathrm{eff}}$, the functional branch, and the application
beyond power flow are not in that analysis.

Finally, Ref.~\cite{Khanpour2026}, published while this work was
in progress, proves that grid topology forces the pseudo-condition
number of the DC susceptance matrix to grow polynomially with the
network size and, combining this with query and tomography lower
bounds, precludes end-to-end advantage for DC power flow at every
readout level. Our verdict is reached by a different route and does
not use that result. For the vector deliverable, stage~1 fails at
$\kappa = 1$, from the readout bounds of Theorem~\ref{thm:readout},
the data-loading bound of Ref.~\cite{Low2024} and the measured
classical exponent; for a functional, it fails at the condition-number
growth we measure. The DC subproblem, the $P$--$\theta$ half-step of
Eq.~\eqref{eq:fdlf}, behaves the same way on our fifteen grids: its
sparse solve grows as $m^{1.18}$, counting the multiply-adds of its
factorization, the coherent lower bound of
Theorem~\ref{thm:readout}(c) for the angle vector as $m^{1.07}$, and
the equilibrated condition number of its matrix as $m^{1.32}$, so the
gate fails for the angles at $\kappa = 1$ once the data are loaded,
and for any functional at the measured $\kappa$. The two analyses are
complementary: theirs proves the conditioning obstruction from
topology for DC power flow, with formally verified proofs, and argues
that it persists for AC power flow, while ours prices the readout and
the data access against the solver actually deployed, on AC grid
models.

\section{The criterion beyond power flow}
\label{sec:beyond}

We now apply the two-stage criterion to other classes of problems,
demonstrating its generality and that it is not bound to the power
flow problem, where our analysis originated. We first check its
consistency with three published analyses that are independent of our
work. We comment on classical shadows and variational solvers, showing
that neither escapes the readout floor where it applies. We then
analyze the Poisson problem, the use case most often cited to motivate
quantum linear solvers, and then we conclude with our most valuable
contributions: three applications for which we provide quantitative
predictions, in particular for the disputed claim of quantum advantage
in the analysis of the FeMo-cofactor (FeMoco) of nitrogenase.

\subsection{Consistency with independent analyses}
\label{sec:validation}

In each case below, the criterion's verdict is computed from the
deliverable and the published exponents alone, and only then compared
with the published conclusion. Table~\ref{tab:cases} collects the
results. We will show that the criterion's verdict is consistent with
each of the published analyses, while providing additional results as
well.

\subsubsection{Electromagnetic scattering} The radar cross section of a
target measures how strongly it scatters an incident radar wave in a
given direction; it characterizes how detectable an object is by radar
and drives the design of low-observable objects~\cite{Clader2013}. The
computation discretizes Maxwell's equations around the target by
finite elements, and the cross section is then a single inner product
with the solution of the resulting sparse linear
system. Reference~\cite{Clader2013} proposes a preconditioned quantum
linear solver for it, with an exponential speedup claimed, and
Ref.~\cite{Scherer2017} later built and counted the circuit for a
two-dimensional instance of $N = 332{,}020{,}680$ unknowns, at
$\epsilon = 10^{-2}$ and an assumed condition number $\kappa =
10^{4}$.

The deliverable is a scalar, so by the branch rule of
Sec.~\ref{sec:two_stage} the sampling floor is silent, and the readout
enters only through the overlap $f_{c}$ of the cross section with the
solution. We charge the cross section as an observable read on a
contour around the target, the treatment we give the boundary
observable of the lattice Boltzmann case below. Then, in two
dimensions, it overlaps a fraction $f_{c}\sim N^{-1/2}$ of the
solution, so amplitude estimation pays $1/\sqrt{f_{c}}\sim N^{1/4}$,
and $g_{R}=1/4$. The condition number of a finite-element matrix on a
regular mesh grows as $N^{2/d}$ in $d$ dimensions~\cite{Scherer2017},
so $g_{\kappa} = 1$ here. The oracle is arithmetic, $g_{G} = 0$, if
the geometry of the target is computed rather than loaded as data;
loading it would give $g_{G}\ge1/2$. We take the first option, so the
quantum exponent is $g_{R} + g_{\kappa} + g_{G} = 5/4$.

The stage~1 verdict turns on the classical comparator. Both
Refs.~\cite{Clader2013,Scherer2017} compare against conjugate
gradients, whose count $\mathcal{O}(Ns\kappa\log(1/\epsilon))$ carries
$\kappa$ and therefore grows as $N^{2}$: against $g_{\mathrm{cl}} =
2$, stage~1 passes comfortably, with a crossover estimated at $N
\approx 4\times10^{7}$~\cite{Scherer2017}, which is what motivated
building the circuit. Against a solver that does not pay for $\kappa$,
the verdict changes. The Maxwell system is indefinite, so an
$\mathcal{O}(N)$ solver is not guaranteed; if one is available,
stage~1 \emph{fails}, $5/4$
against $1$, and the published crossover is an artifact of the
comparator. Nested dissection, the robust choice in two dimensions,
costs $N^{1.5}$, and against it stage~1 \emph{passes}; if the sparse
approximate inverse preconditioner of Ref.~\cite{Clader2013} bounds
$\kappa$, as it is designed to, it passes against either. We take
throughout the solver a practitioner would use, which asks whether to
build the machine rather than whether a quantum solver beats a
$\kappa$-sensitive Krylov method (Sec.~\ref{sec:recipe}). Stage~1
thus rules this application out against an $\mathcal{O}(N)$ solver, if
one exists, but not against nested dissection, and there the binding
cost must sit in the query and gate factors $\Queries\Gates$, which
stage~2 prices.

The published circuit in Ref.~\cite{Scherer2017} indeed confirms our
conclusion: the query and gate factors bind. Its count is ``to a large extent
dominated by the numerous oracle A queries''. A Trotter splitting into
$2.5\times10^{12}$ slices, with the oracle circuits multiplying the
depth by about $5\times10^{3}$, gives $2.37\times10^{29}$ gates and a
depth of $1.8\times10^{29}$, some $6\times10^{12}$ years at one
nanosecond per gate. The conjugate-gradient count it benchmarks
against, with $s = 7$ nonzeros per row, comes to $1.07\times10^{14}$
operations, so the classical route leads by $2\times10^{15}$. That
count prices a single run, as the analysis states, and three
corrections it raises itself price the repetitions and sampling an
accurate and reliable result requires. Its guarantee is an error
$3\epsilon\sigma$ at confidence $(1-\epsilon)^{4}\approx1-4\epsilon$,
and an error $\epsilon\sigma$ needs each amplitude estimated to
$\epsilon/4$, a $16\times$ longer estimation ladder in their
construction, whose register grows as $1/\epsilon^{2}$. Its footnote
on the estimation register suggests instead
$\mathcal{O}(\kappa/\epsilon)$ steps, $61\times$ the number used; and
lowering the failure probability from $4\times10^{-2}$ to $10^{-6}$
takes some $30$ repetitions. The first two are alternatives: with
the $30$ repetitions, they raise the count by $5\times10^{2}$ and
$2\times10^{3}$, respectively, to about $10^{32}$ gates, and the
classical lead to ${\sim}10^{18}$~\cite{Zenodo}. The published figure
is thus a lower bound, and what it omits is what $\Shots$ and the
accuracy dependence of $\Queries$ in Eq.~\eqref{eq:three_factors}
price.

The case also tests the criterion's scope, not only its verdict. The
sampling floor is silent here, correctly, because the deliverable is a
functional; the readout enters only through the overlap, and the
criterion still reaches the verdict through the other factors: an
application that escapes the floor by the expectation-value route and
is stopped anyway by its query and gate counts is the clearest
illustration we know that the three factors bind independently.

\subsubsection{Finite-element Poisson} Finite elements are the
standard discretization of elliptic boundary-value problems on
irregular domains, the Poisson problem of Sec.~\ref{sec:generality},
discussed below, among them. Reference~\cite{Montanaro2016} analyzes a
quantum finite-element method end to end and finds quantum advantage 
contingent on dimension: with optimal preconditioning, a speedup
requires $d > 2$. Similarly to Ref.~\cite{Clader2013}, it computes a
linear functional of the solution rather than the solution itself, so
the readout floor is silent and the comparison concerns stage~1
alone.

One methodological point in Ref.~\cite{Montanaro2016} needs
a translation: the size $N$ and the accuracy $\epsilon$ are formally
related through the discretization, so it expresses every complexity
in $\epsilon$ alone. This translation into our variables is direct. For 
linear elements, $\epsilon \sim h^{2}$ with mesh width $h \sim
N^{-1/d}$, so $N \sim \epsilon^{-d/2}$ and $\kappa \sim h^{-2} \sim
N^{2/d}$. This leads to $g_{\kappa} = 2/d$ without preconditioning,
the value Sec.~\ref{sec:generality} below gives for that case; with
optimal preconditioning, $g_{\kappa}=0$ and the $2/d$ enters $g_{R}$
instead. Up to norms of the solution, their classical cost without
preconditioning, $\widetilde{\mathcal{O}}(\epsilon^{-(d+1)/2})$, is
then exactly $N\sqrt{\kappa}$, the cost of conjugate gradients on a
symmetric positive-definite system, $\mathcal{O}(Ns\sqrt{\kappa})$,
that is $g_{\mathrm{cl}} = 1 + g_{\kappa}/2$. With optimal
preconditioning, their classical cost,
$\widetilde{\mathcal{O}}(\epsilon^{-d/2})$, is exactly
$\mathcal{O}(N)$, our $g_{\mathrm{cl}} = 1$.

Their quantum cost under optimal preconditioning,
$\widetilde{\mathcal{O}}(1/\epsilon)$, does not depend on $d$, so a
speedup exists if and only if $d > 2$. In our terms, $1/\epsilon \sim
N^{2/d}$ is the exponent a functional pays when its accuracy is tied
to the mesh, and stage~1 passes if and only if $2/d < 1$: we get the
same critical dimension, by the same mechanism (see also
Sec.~\ref{sec:generality}). Both analyses rest on the same
finite-element approximation theory, so our analysis is indeed a
consistency check, not a prediction of its own.

\subsubsection{The lattice Boltzmann equation} The lattice Boltzmann
method simulates a fluid by evolving particle distribution functions
on a regular lattice, which recovers the Navier--Stokes equations at
large scales, and it is a standard tool of computational fluid
dynamics. Reference~\cite{Jennings2026} targets the drag force on a
body immersed in an incompressible flow, the quantity aerodynamic
design seeks to reduce, as a function of the Reynolds number
$\mathrm{Re}$.

Resolving the flow down to the Kolmogorov microscale takes $N_{x} \sim
\mathrm{Re}^{\beta}$ lattice sites per dimension, with $\beta = 3/4$,
which is what makes turbulent flow expensive. This check is the
sharpest of the three we present in this subsection, because it is
contemporaneous and independent of our framework:
Ref.~\cite{Jennings2026} is an end-to-end analysis with a
purpose-built algorithm, carried out without our criterion, and
published while this work was in progress. It is also the closest to
this work in method: it lifts the nonlinearity by a Carleman
embedding, and it names Carleman convergence, condition-number scaling
and data extraction among the obstacles to advantage.

The deliverable is a scalar, so by the branch rule the floor is
silent; their accounting accordingly contains no shot-noise term, and
its cost is carried by the query count and by an extraction overhead
$q_{M} = \mathcal{O}(\mathrm{Re}^{\beta/2})$. That overhead is the
$1/\sqrt{f_{c}}$ of the branch rule: a boundary observable overlaps
only $\mathcal{O}(N_{x}^{d-1})$ of the $\mathcal{O}(N_{x}^{d})$
amplitudes, a fraction $f_{c}\sim1/N_{x}\sim\mathrm{Re}^{-\beta}$, and
its square root is a readout exponent $\beta/2$ that the criterion
places in stage~1. The substantive test is the exponent gate: applied
to their complexities, it should reproduce their dimensional
verdict. In $d$ spatial dimensions (their $D$), their classical cost
is $\mathcal{O}(\mathrm{Re}^{\beta(d+1)})$, and their end-to-end
quantum cost is lower by $\mathrm{Re}^{\beta(d-1)/2}$ once $q_{M}$ is
included. This provides  a gain exponent of $0$, $0.375$ and $0.75$ in
one, two and three dimensions. The last replaces $\mathrm{Re}^{3}$ by
$\mathrm{Re}^{2.25}$, and the first is no gain, which is what they
report.

With the condition numbers they measured in place of the
bound, available in one dimension at Carleman orders $N_{C} = 1$ to
$4$ (our $N$) and in two at $N_{C} = 1$ and $2$, subtracting the same
$q_{M}$ leaves exactly one survivor, $d = 2$ at $N_{C} = 1$ with
$\mathrm{Re}^{0.287}$. This is their own figure, Eqs.~(185) and~(186)
of Ref.~\cite{Jennings2026}, which we recover from their
exponents~\cite{Zenodo}.

We stress that we re-use the exponents of Ref.~\cite{Jennings2026}
rather than re-derive them, so this is not an independent check of
our arithmetic. What is independent is the verdict and the
identification of which factor binds, neither of which we supplied to
the criterion evaluation. What the comparison does show is the case
for a cheap gate applied early: establishing this verdict took a
purpose-built algorithm, and the two-stage test reaches it from the
published exponents and the type of the deliverable. It is no
substitute for that careful analysis when an application clears the
gate.

\subsection{Can the readout floor be avoided?}
\label{sec:beyond_floor}

Classical shadows~\cite{Huang2020} are the best-known method for
reducing how many measurements a quantum task needs. However,
Theorem~1 of Ref.~\cite{Huang2020} leaves the $1/\epsilon^{2}$ scaling
untouched: what shadows buy is the cost of \emph{many} observables,
$\log M$ in place of $M$, never the cost of accuracy. Their Theorem~2,
a matching lower bound for single-copy measurements, is consistent
with Theorem~\ref{thm:readout}(a), which also covers joint
measurements on many copies.

Applied to a solution vector they land \emph{above} the floor, and we
explain why. Reading component $j$ means the observable $\lvert
j\rangle\langle j\rvert$, whose shadow norm is $\mathcal{O}(1)$, so
Theorem~1 appears to give $\mathcal{O}(\log 2m/\epsilon^{2})$, which
is logarithmic in system size. But that $\epsilon$ is an
\emph{additive} error on $\lvert x_{j}\rvert^{2}$ while ours is a
\emph{relative} accuracy on $x$; for a solution spread over $2m$
components, the conversion costs a factor $m^{2}\log 2m$, from
$1.8\times10^{2}$ at $m=8$ to $5.7\times10^{5}$ at $m=299$. What
survives the conversion is the cost of amplitude spread, which is
precisely what the quantity $D_{\mathrm{eff}}$ measures: a factor $m$
of it is the effective length the floor of Eq.~\eqref{eq:floor}
already carries, and shadows land above that floor by a factor
$m\log 2m$. Two routes lie outside their Theorem~2: collective
measurements on several copies, which need $k$ copies and so $k$
solves, and coherent tomography with the solver run forward and
backward. The second is the relevant one, and Sec.~\ref{sec:floor}
prices it. It trades the $1/\epsilon^{2}$ for $1/\epsilon$ at a cost
$\sqrt{D D_{\mathrm{eff}}}$, and Eq.~\eqref{eq:readout_min} already
includes it.

A second approach based on variational solvers avoids phase estimation
altogether~\cite{HuangBhartiRebentrost2021,Ghisoni2026}. However,
these solvers do not escape the floor either, and the reason is
structural: Eq.~\eqref{eq:floor} prices the \emph{deliverable}, not
the solver. Reference~\cite{Ghisoni2026} describes its output as the
state in which the solution is
encoded. Reference~\cite{HuangBhartiRebentrost2021} returns classical
coefficients over quantum states, so recovering the vector still needs
their amplitudes, and its provable variant costs
$\mathcal{O}(m^{5}B^{4}K_{A}^{2}\kappa^{2}/\epsilon^{5})$
measurements. It is the absolute-floor columns of
Table~\ref{tab:floor} that govern them: with no eigenvalue-inversion
ancilla there is no $\kappa$-driven post-selection, so $\psucc = 1$
exactly rather than as an idealization, and the absolute floor is the
operative bound for this family rather than a hypothetical best case.

These methods also state our trade in their own voice.
Reference~\cite{HuangBhartiRebentrost2021} tabulates gate count
$\mathcal{O}(m) \to \mathcal{O}(1)$ against measurements
$\mathcal{O}(1) \to \mathcal{O}(m^{2})$, and concedes that ``while the
overall gate count would increase'', the shorter per-repetition
circuit may still suit a near-term device. The benefit claimed is
circuit depth, and the product is acknowledged to rise. That is the
three-factor accounting from the near-term side; at the fault-tolerant
end, Ref.~\cite{Babbush2021} makes the corresponding point on the cost
of error-corrected gates.

\subsection{The Poisson problem}
\label{sec:generality}

The Poisson equation relates a potential to its source through the
Laplacian. It has applications in numerous fields: to calculate the
electrostatic potential of a charge distribution, the steady
temperature in a conducting body, or the pressure correction in
incompressible-flow solvers, just to name a few. The Poisson equation is
thus the elliptic kernel of much of scientific computing and the model
problem on which multigrid attains its optimal $\mathcal{O}(n)$ cost
for $n$ unknowns.

If the criterion admits anything, it should admit Poisson, which is
the most favorable case a quantum linear solver has: it has a fixed
stencil (or template), so the sparse-access oracle is pure arithmetic
with no data at all; the matrix of the problem has constant row
sparsity $2d+1$; no lift is needed, so $f = 1$ and $\psucc =
\Theta(1)$; and $\kappa \sim n^{2/d}$, which for $d = 3$ grows more
slowly than the classical cost. It is also where the deliverable
decides the verdict, which is what makes it the useful test case. Its
accuracy is tied to its size, which the analysis must respect: the
discretization error of linear elements is $\epsilon\sim h^{2}\sim
n^{-2/d}$, so asking for a smaller solver error than the mesh allows
wastes the solve, and an application that wants the answer as
accurately as the mesh allows pays $1/\epsilon\sim n^{2/d}$ on the
quantum side~\cite{Montanaro2016}. We therefore set $\epsilon =
n^{-2/d}$ throughout, and take the condition number after an optimal
preconditioner, which bounds it by a constant $\kappa_{B}$ independent
of the mesh~\cite{Deiml2025}, as Step~1 of the procedure requires.

Reference~\cite{Deiml2025} reports a quantum advantage already in two
dimensions. It does not assume a smooth solution, and, for a solution
of low regularity, linear elements converge more slowly, which raises
the classical cost at a given accuracy. We assume a smooth solution,
$\epsilon\sim h^{2}$, for which two dimensions are marginal. In the
terms of stage~1 (Table~\ref{tab:cases}), $g_{\kappa}=0$; $g_{G}=0$,
since the stencil carries no data, and $g_{\mathrm{cl}}=1$,
multigrid's optimal $\Theta(n)$.

\begin{figure}[t]
  \centering
  \includegraphics[width=\columnwidth]{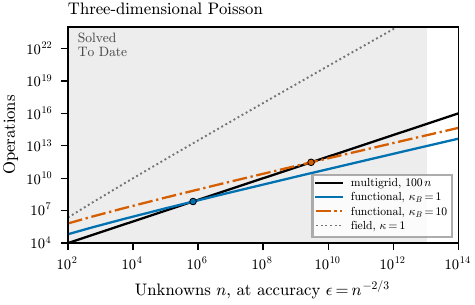}
  \caption{Same as Fig.~{\ref{fig:crossover}} (with $\psucc = 1/2$),
    for the three-dimensional Poisson problem against multigrid at
    $100$ operations per unknown $n$ (solid black line), with a target
    accuracy $\epsilon=n^{-2/3}$: the functional at $\kappa_{B}=1$
    (solid blue line) and $10$ (dash-dotted orange line), and the
    field at $\kappa=1$ (dotted gray line). The shaded region covers
    the sizes solved to date. Dots mark crossovers.}
  \label{fig:poisson_crossover}
\end{figure}

For a field deliverable, the problem fails stage~1 in every
dimension, see Table~\ref{tab:cases}. Read as a vector, the solution
of a smooth problem spreads its weight over the grid: for the
fundamental mode, $D_{\mathrm{eff}} = n/2^{d}$, so reading every
component to the accuracy of the mesh costs $\sqrt{D
  D_{\mathrm{eff}}}/\epsilon \sim n^{1+2/d}$ coherently, and more by
sampling, against multigrid's $n$, that is $g_{R}=3$, $2$ and $5/3$ in
one, two and three dimensions. The gate fails by $2/d$ in every
dimension, with the condition number already at its best, and no
constant enters. In three dimensions, the readout grows as $n^{5/3}$
and never meets multigrid, as illustrated in
Fig.~\ref{fig:poisson_crossover}. Iterative refinement faces the same
gate.

When the deliverable of the Poisson problem is a functional, the
criterion discriminates by the dimension, see Table~\ref{tab:cases}. A
scalar output, such as the energy of a field, the flux through a
boundary, in its equivalent volume form, or the potential averaged
over a region, is recovered by amplitude estimation, so the readout
costs only the $1/\epsilon \sim 
n^{2/d}$ of the accuracy. Hence, the gate is $2/d < 1$, so that it
fails in one dimension, $g_{R}=2$, it is marginal in two, $g_{R}=1$,
and it passes in three, $g_{R}=2/3$. The critical dimension is $d >
2$, which agrees with the conclusion of Ref.~\cite{Montanaro2016},
reached with the finite-element method we discussed in
Sec.~\ref{sec:validation} above. This assumes a source and a
functional given in closed form, as for a point charge or a uniform
load, so that both are prepared with polylogarithmically many gates. A
source that must be loaded from $n$ data costs $\Theta(n)$ gates, as
the right-hand side of iterative refinement does (see
Sec.~\ref{sec:floor}), and fails the gate in every dimension.

The preconditioner matters: with the unpreconditioned Laplacian,
$\kappa\sim n^{2/d}$ adds the same exponent again, the gate becomes
$4/d<1$, and three dimensions fail too. So does the element order:
with degree-$p$ elements and a smooth solution, the error of a
functional falls as $h^{2p}$, so $1/\epsilon \sim n^{2p/d}$ and the
gate becomes $2p/d < 1$. Three dimensions pass for linear elements
only, as Ref.~\cite{Montanaro2016} also finds.

We now apply stage~2 to the functional, which passes stage~1 in three
dimensions and is marginal in two. Stage~2 needs constants, and we
take each one in favor of the quantum side, so that the crossover we
find is the smallest size at which an advantage could appear. The
quantum cost of the functional is
$[1/(\sqrt{\psucc}\,\epsilon)]\,\alpha\kappa_{B}\ln(1/\epsilon)\,\Gates$.
We take $\psucc = 1/2$, since an optimal solver keeps the success
probability constant at any $\kappa$~\cite{BravoPrieto2026}, and $f =
1$, since no lift is needed. We assume an overlap of order one between
the functional and the solution, set $\alpha = 2d+1$, the row sparsity
of the stencil, and use $\Gates = 100$ two-qubit gates per query of
the arithmetic stencil oracle. This last figure is generous to the
quantum route: the multilevel BPX encoding of the preconditioned
operator in Ref.~\cite{Deiml2025} is not a seven-point stencil, and
its gates per query and normalization are likely larger. The classical
cost is full multigrid at $100$ operations per unknown in three
dimensions and $60$ in two~\cite{Zenodo}.

In three dimensions, the functional crosses over at $7.0\times10^{5}$
unknowns ($89$ grid points per side, accuracy $1.3\times10^{-4}$) with
$\kappa_{B} = 1$, and at $3.0\times10^{9}$ unknowns ($1{,}440$ per
side, $4.8\times10^{-7}$) with $\kappa_{B} = 10$; beyond a crossover,
the quantum cost grows as $n^{2/3}$, up to a logarithm, against
multigrid's $n$. Both crossovers lie well within the sizes solved
today, the largest multigrid solve reported being a Stokes system with
$1.1\times10^{13}$ unknowns~\cite{Gmeiner2016}, but only because a
logical two-qubit gate is priced as one classical operation. At a cost
ratio of $10^{3}$, still far below the reference prices of
Sec.~\ref{sec:two_stage}, they move to $1.5\times10^{16}$ and
$2.6\times10^{19}$ unknowns, beyond every size
solved~\cite{Zenodo}. At $1.1\times10^{13}$ unknowns, the break-even
price of Eq.~\eqref{eq:rstar} is $r^{*}\approx110$ for
$\kappa_{B}=1$. Hence, once a logical gate costs more than about $110$
classical operations (six orders of magnitude below the work price),
the crossover moves beyond the largest system solved so far. Stage~2
thus places the crossover at a size of practical interest only for
nearly overhead-free gates, see Fig.~\ref{fig:poisson_crossover} and
Table~\ref{tab:cases}.

The two-dimensional functional has no crossover: its quantum cost
exceeds multigrid's by a factor that grows slowly with $n$, from
$1.1\times10^{2}$ at $n=10^{4}$ to $3.3\times10^{2}$ at
$10^{12}$~\cite{Zenodo}.

As Step~4 of Sec.~\ref{sec:recipe} states, clearing both stages does
not establish an advantage: it leaves the preconditioner, the
right-hand side and error correction to be costed by a full resource
analysis. For the closely related heat equation, such an analysis
finds the linear-solver route never faster than the best classical
algorithm~\cite{Linden2022}, which is the asymmetry of a necessary
condition at work.

To summarize the analysis, the two-stage structure is what makes the
verdict useful. Stage~1 is a hard gate, decided by exponents, that the
Poisson field fails (as does power flow, as seen in
Sec.~\ref{sec:pf_verdict} above), while the three-dimensional Poisson
functional passes. For that functional, stage~2 places the crossover
within the sizes solved today only for nearly overhead-free
gates. Which stage a problem fails, and with  which deliverable,
indicates whether to look for a better algorithm, a different question
of the same physics, or a different problem. The Poisson problem thus
establishes that the criterion does discriminate  instead of rejecting
all problems: it admits at stage~1 a functional of the case most
favorable to quantum linear solvers, which stage~2 then confines to
nearly overhead-free gates, and it rejects the field of the same
problem at every size.

\subsection{Predictions for three use cases}
\label{sec:atlas}

The analyses of Sec.~\ref{sec:validation} are consistency cross-checks
of the criterion, not new predictions, since their verdicts on quantum
advantage were already reached before we applied the criterion. We
now present three applications for which the criterion gives
predictions. Two form a pair that tests what a necessary condition
must do: a recently published claim of an exponential speedup for
elastic waves, which it should reject, and the coupled-oscillator
algorithm that claim builds on, whose exponential speedup is proven,
which it should admit. The third is an advantage claim openly disputed
in the literature, the ground-state energy of
FeMoco. Table~\ref{tab:cases} collects the exponents, with $n$ the
number of grid points or oscillators, $N$ that of active orbitals, and
$d$ the spatial dimension. The data behind all our numbers can be
found in Ref.~\cite{Zenodo}.

\subsubsection{Elastic waves} Reference~\cite{Schade2024} maps the
finite-difference elastic wave equation in a heterogeneous medium onto
a Schr\"odinger equation, runs it on a quantum processor at small
size, and concludes that error-corrected machines may run wavefield
simulations exponentially faster than classical ones, by analogy with
the coupled oscillators below.

The argument rests on the query count of Hamiltonian simulation,
linear in the evolution time and in the largest entry $\lVert
H\rVert_{\max}$ of the Hamiltonian, which it takes to be
$\max\sqrt{\mu/\rho}$, independent of the number $n$ of grid
points. We apply the criterion and find that the exponential speedup
does not hold, for two separate reasons.

First, the finite-difference operator, from which $H$ is built,
carries a factor $1/\Delta x$, so on a fixed domain $\lVert
H\rVert_{\max}$ grows as $n^{1/d}$, as $n$ itself in the
one-dimensional case treated there. It is the Courant factor, which
also sets the number of classical time steps, so it adds $1/d$ to both
sides: $g_{\kappa} = 1/d$ and, for explicit time stepping,
$g_{\mathrm{cl}} = 1+1/d$. This alone makes the speedup at most
polynomial, as the scaling of Ref.~\cite{Costa2019wave}, linear in the
inverse lattice spacing against a classical cost linear in the number
of sites, already implied for the wave equation at fixed dimension.

Second, the gate then decides on the readout and the data. The medium
is data, so $g_{G}\ge1/2$, and the deliverable read there is the
wavefield, so $g_{R} = 1$. The authors of Ref.~\cite{Schade2024} note
that full tomography would cancel the speedup. The gate then reads
$g_{R}+g_{\kappa}+g_{G}= 1+1/d+1/2$ against $g_{\mathrm{cl}} = 1+1/d$,
which thus fails by $1/2$ in every dimension. The misfit readout
proposed there as the remedy does not restore an exponential speedup:
the trace at a receiver is an amplitude of order $n^{-1/2}$, so $g_{R}
= 1/2$ coherently and the gate is marginal. However, a global
functional of the field, $g_{R} = 0$, would pass the gate, by a
polynomial margin of $1/2$.

\subsubsection{Coupled classical oscillators} For coupled classical
oscillators, the situation is different and we obtain a genuine
positive result. Reference~\cite{Babbush2023} proves an exponential
speedup in the query model for simulating $n$ coupled classical
oscillators, and BQP-completeness of the problem. The kinetic energy
of a subset, as a fraction of the total, is estimated to additive
accuracy $\epsilon$ with $\mathcal{O}(1/\epsilon)$ uses of a state
preparation that costs $\mathcal{O}(\tau+\log(1/\epsilon))$ queries,
where $\tau = t\sqrt{\aleph s}$ for $s$ springs per oscillator and
$\aleph$ the largest spring constant over the smallest mass; a
classical algorithm needs at least $n^{\Omega(1)}$ queries,
polynomially many in $n$ and exponentially many in the $\log n$ bits
that name an oscillator.

The criterion reads $g_{R} = 0$, a fixed-accuracy fraction of the
energy; $g_{\kappa} = 0$, since $\tau$ grows only polylogarithmically
in $n$ on the hard family; and $g_{G} = 0$, the spring constants being
computed by a circuit of size polynomial in $\log n$. Against direct
integration of the equations of motion, $g_{\mathrm{cl}} = 1$, the
gate of stage~1 passes with margin $1$, against a classical method of
linear cost rather than an exponential one. Comparing to the elastic
waves problem, the exponents show what the speedup needs and what the
wave equation lacks: (i) couplings computed rather than loaded, since
loaded springs, $g_{G}=1/2$, halve the margin; (ii) an evolution time
that does not grow with $n$, since in a geometrically local medium the
light cone makes it grow and the speedup becomes polynomial,
``super-quadratic'' in the estimate of Ref.~\cite{Babbush2023}; and
(iii) a global observable rather than a field.

For stage~2, we take $t = 100$, $\epsilon = 10^{-2}$, four springs per
oscillator, $\aleph = 4$, $10\log_{2}^{2}n$ gates per query for the
spring oracle, and $1/\epsilon^{2}$ runs by sampling, against
velocity-Verlet integration at twelve operations per oscillator per
step, with a step of $0.2/\omega_{\max}$ that is generous for $1\,\%$
accuracy at $t=100$ and so understates the classical cost. The
crossover lies near $5\times10^{5}$ oscillators when a logical gate is
priced like a classical operation, and near $10^{9}$ at a cost ratio
of $10^{3}$ ($8\times10^{3}$ and $3\times10^{7}$ with amplitude
estimation), beyond which the classical cost grows as $n$ and the
quantum cost as $\log^{2}n$~\cite{Zenodo}.

The criterion thus admits this application, as it must for a problem
with a proven speedup, and with the three-dimensional Poisson
functional of Sec.~\ref{sec:generality}, it is one of the two cases in
this paper that clear both stages. The caveat to this verdict is the
one Ref.~\cite{Babbush2023} states: the hard instances are not
geometrically local. In the terms of Eq.~\eqref{eq:rstar}, the
break-even price grows as $n/\log^{2}n$: about $10^{3}$ at $10^{9}$
oscillators, reaching the work price near $4\times10^{14}$ and the
time price only near $2\times10^{20}$.

\subsubsection{The FeMo-cofactor of nitrogenase}
We finally present the main prediction we reach with the
criterion. The ground-state energy of the FeMo-cofactor (FeMoco) is a
widely cited target for a quantum advantage in
chemistry~\cite{Reiher2017}, and the prospects are disputed in
print. Resource estimates for phase estimation have fallen from
$5\times10^{13}$ Toffoli gates in the first estimate, for a
$54$-orbital model~\cite{Reiher2017}, as tabulated in
Ref.~\cite{Low2025}, to $3.4\times10^{8}$ for the same model and
$1.0\times10^{9}$ for the $76$-orbital model, with spectral
amplification and an overlap of the initial state assumed of order
one~\cite{Low2025}. Matrix-product-state preparations have been
proposed to supply that
overlap~\cite{Berry2025}. Reference~\cite{Lee2023} concluded that
evidence for an exponential advantage across chemical space has yet to
be found, which leaves polynomial speedups such as these open, and
Ref.~\cite{Zhai2026} has now estimated, by extrapolation, the
ground-state energy of the same $76$-orbital model to within an
estimated chemical accuracy, from a broken-symmetry determinant whose
amplitude in their largest DMRG state, interpreted there as the
overlap with the manifold within chemical accuracy, is $0.45$. The
criterion of our work locates where the comparison turns.

It does not turn in stage~1. Phase estimation costs a number of
queries proportional to the effective normalization
$\lambda_{\mathrm{eff}}$ of the spectrally amplified block encoding,
which plays the role of the condition number $\kappa$ here, and each
query costs about $N^{0.96}$ Toffoli gates. Over the eight systems of
Ref.~\cite{Low2025}, $\lambda_{\mathrm{eff}}$ grows as $N^{1.14}$ in
the number $N$ of active orbitals, so $g_{\kappa}+g_{G}\approx2.1$
($2.3$ over the four iron--sulfur systems alone, and up to $3.4$
between the two FeMoco models, see the discussion below). This should
be compared against an observed $N_{\mathrm{occ}}^{6.6}$ for the
high-order coupled cluster of Ref.~\cite{Zhai2026}, measured in
occupied orbitals inside the $76$-orbital space and therefore not the
classical exponent along active spaces. The gate passes if
that exponent exceeds $g_{Q} = 2.1$ to $3.4$ and the overlap does not
decay with size, which is precisely what is in dispute, and which the
natural iron--sulfur clusters, ending at FeMoco, cannot settle
asymptotically.

It turns in stage~2, at the one size that matters. With the $0.45$
overlap costing $1/0.45^{2}\approx5$ repetitions in expectation (about
$14$ for $95\,\%$ confidence of at least one success, which lowers
$r^{*}$ to about $4\times10^{9}$, still between the two prices), phase
estimation needs $1.0\times10^{9}$ Toffoli gates per
run~\cite{Low2025}, $5.0\times10^{9}$ in all, while preparing the
determinant costs little. The classical estimate needs
$5.3\times10^{19}$ floating-point operations for its two most
expensive steps~\cite{Zhai2026}. The break-even price of
Eq.~\eqref{eq:rstar} is then $r^{*}_{76}\approx1.1\times10^{10}$,
between the two reference prices.

Reference~\cite{Zhai2026} costs two other classical protocols on the
same ideal machine, the estimated full-space UCCSDTQ calculation in
$21.0$~s and two sweeps of a variational UDMRG calculation in
$22.9$~h, against $48$~s for the two steps above. They give
$r^{*}\approx4.6\times10^{9}$ and $1.8\times10^{13}$, so the
comparison stays between the two prices whichever protocol is
priced, and we keep $r^{*}_{76}\approx1.1\times10^{10}$ as our anchored
price for 76 orbitals. At the work price, one classical operation per
physical qubit-cycle, the quantum route needs about $76$ times fewer
operations, a margin that about $75$ classical operations of decoding
per physical qubit-cycle would close. At the time price, it is about
$3\times10^{3}$ times slower, which is the wall-clock comparison of
Ref.~\cite{Zhai2026}, $8.6$~h per run against $48$~s, once the five
repetitions are included~\cite{Zenodo}.

Equivalently, the quantum route would be faster than any classical
machine sustaining less than
$\Ccl/(\Gates_{\mathrm{tot}}\times31~\mu\mathrm{s})\approx3\times10^{14}$
floating-point operations per second. The matrix-product-state route
of Ref.~\cite{Berry2025}, with a squared overlap near $0.9$ and a
preparation of about $10^{9}$ Toffoli gates~\cite{Low2025}, gives
$r^{*}\approx2\times10^{10}$, before the classical calculation that
builds the state. At the size of the $76$-orbital model, granting the
classical cost and the overlap, the comparison therefore turns neither
on exponents nor on overlaps but on what a logical gate will cost, and
\emph{the criterion reduces it to that one number, which hardware roadmaps
can be held against}. The caveats are those of the inputs: the
extrapolation behind the classical energy, whether this model is the
right target, and costs on both sides that are, in
Ref.~\cite{Zhai2026}'s words, a snapshot in time.

\begin{figure}[t]
  \centering
  \includegraphics[width=\columnwidth]{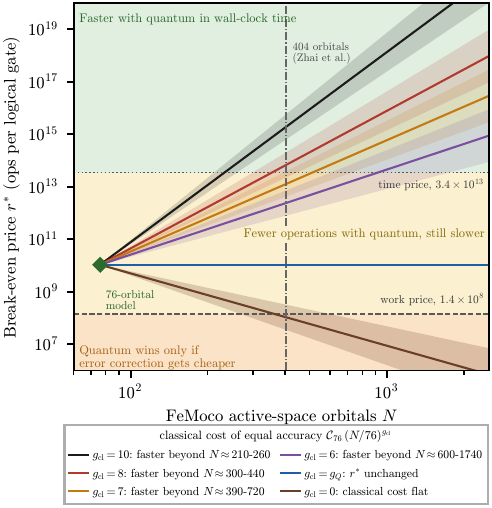}
  \caption{FeMoco beyond the $76$-orbital model, on the bands of
    Fig.~\ref{fig:breakeven}: the break-even price
    $r^{*}(N)=r^{*}_{76}(N/76)^{g_{\mathrm{cl}}-g_{Q}}$ from the
    $76$-orbital model (diamond), for the classical exponents
    $g_{\mathrm{cl}}$ of the legend, along the active spaces of
    Ref.~\cite{Zhai2026}. Each fan spans $g_{Q}=2.1$ to $3.4$ with its
    midpoint, $g_{Q}\approx2.8$, drawn as a solid line. The legend
    gives the orbital size at which it enters the green
    band. Dash-dotted: the largest space of Ref.~\cite{Zhai2026}
    treated by coupled cluster.}
  \label{fig:femoco_threshold}
\end{figure}

Enlarging the active space, as Ref.~\cite{Zhai2026} does at lower
accuracy, turns the comparison into a threshold that names no
classical method and which is displayed in
Fig.~\ref{fig:femoco_threshold}. We make three assumptions. First, the
Toffoli count grows as $N^{g_{Q}}$, with $g_{Q}=g_{\kappa}+g_{G}=2.1$
to $3.4$ from Ref.~\cite{Low2025} (the upper end between its two
FeMoco models in the alternative estimates of its Table~XI),
extrapolated beyond $N=150$. Its Table~V counts, which we use to
produce $r^{*}_{76}$, give $g_{Q}= 3.1$. Second, the overlap holds,
which favors the quantum route, since dynamic correlation usually
lowers the weight of a single determinant as the space grows. A
squared overlap falling as $N^{-h}$ would set $g_{R}=h$, replacing
$g_{Q}$ by $g_{Q}+h$ below. Third, both reference prices stay fixed,
that is, the code distance and the time per Toffoli gate of the
$76$-orbital run. Note that this last assumption is a simplification,
since a larger computation needs a larger distance, which raises the
work price. We can write the classical cost of equal accuracy along
the active spaces of Ref.~\cite{Zhai2026} as
$\mathcal{C}_{76}(N/76)^{g_{\mathrm{cl}}}$, from the
$\mathcal{C}_{76}=5.3\times10^{19}$ operations of the $76$-orbital
calculation. Electrons grow more slowly than orbitals along these
spaces ($113$ at $76$ orbitals, $277$ at $404$), so a method's nominal
order is not its $g_{\mathrm{cl}}$. Then we get 
$r^{*}(N)=r^{*}_{76}(N/76)^{g_{\mathrm{cl}}-g_{Q}}$, with
$r^{*}_{76}\approx1.1\times10^{10}$, and the quantum route is the
cheaper at a price $r$ at $N$ orbitals, $N>76$, \emph{if and only if}
\begin{equation}
  \label{eq:femoco_threshold}
  g_{\mathrm{cl}} \;>\; g_{Q} + \frac{\ln\left(r/r^{*}_{76}\right)}{\ln(N/76)} .
\end{equation}

At the time price, the $g_{\mathrm{cl}}$  threshold is about $11$ to
$13$ at $180$ orbitals, $7$ to $8$ at $404$ and $5$ to $7$ at $994$,
and it tends to the stage-1 condition $g_{\mathrm{cl}}>g_{Q}$ as $N$
grows. With a classical cost growing as $(N/76)^{7}$
($g_{\mathrm{cl}}=7$ fixed), quantum advantage in wall-clock time is
possible beyond about $390$ to $720$ orbitals, and beyond $300$ to
$440$ orbitals with a classical cost growing as $(N/76)^{8}$
($g_{\mathrm{cl}}=8$). At $404$ orbitals the quantum route, five runs
in expectation, takes $60$ to $540$ days on the projected hardware for
$g_{Q}=2.10$ to $3.42$ (about $340$ with the Table~V exponent,
$3.14$).

At the work price the threshold is below $2$ at all these sizes (below
$3$ if the work price grows with the logical-qubit count). With a flat
classical cost, $r^{*}$ falls to the work price at $270$ to $600$
orbitals, see Fig.~\ref{fig:femoco_threshold}. If an additive
correction on the $76$-orbital core suffices, both routes add it and
$r^{*}$ stays at $r^{*}_{76}$. Reference~\cite{Goings2022} compared
classical and quantum run times against active-space size for
cytochrome P450 on chosen hardware, and found phase estimation over a
whole space of about $500$ orbitals unlikely to be feasible.

Using stage~2 of the criterion, we thus predict break-even prices as a
function of how the classical cost grows with the number of
orbitals~\cite{Zenodo}. These prices make the crossover
hardware-portable and can be compared to vendors' roadmaps.

\section{Discussion and conclusions}
\label{sec:discussion}

Starting from power flow, we removed the per-iteration readout that
had been identified as what defeats a quantum linear solver placed
inside the outer loop, and found the application still
inadmissible. The reason is not specific to power flow. The cost of an
answer is a product of three factors, the literature reports one, and
the first, reading out the state, is set by the deliverable rather
than by the algorithm. Comparing that readout against a measured
classical cost turns a well-known caveat into a threshold in size and
precision, computable in hours before any circuit is designed: the
two-stage admissibility criterion. For power flow, on fifteen grids of
up to $9{,}241$ buses ($m=9{,}240$ non-slack buses), the classical
cost grows as $m^{1.27}$, while its readout grows at least as $m$ and
the data its oracle loads add at least $m^{1/2}$ per query. The
readout alone would grow more slowly than the classical cost, but with
the data access the quantum cost grows at least as fast, before the
condition number is counted; with it, the quantum cost grows as
$m^{2.65}$. Stage~2 adds that, at the $10^{-4}$~p.u.\ tolerance the
application requires, a solver held to sampling is excluded outright
even at a unit condition number, and one run with its inverse pays,
with the best known coherent readout, $6.4$ times the classical solve
for the readout alone on the $9{,}241$-bus system: the break-even
price is $r^{*}\approx0.16$ there, and $r^{*}<1$ on fourteen of the
fifteen grids measured.

Failing stage~1 rules out a quantum advantage that grows as the
problem grows, and failing stage~2 at a price $r$ rules it out at the
required precision for every size of interest on hardware of that
price. Clearing both stages does \emph{not} establish an advantage: it
means only that the obstruction priced here does not bind, leaving the
gate and query factors to be costed by the methods of
Refs.~\cite{Babbush2021,Scherer2017,Dalzell2025}. The criterion is
thus a necessary but not sufficient condition, and it
discriminates. Applied to make predictions on three use cases
(Sec.~\ref{sec:atlas}), it rules out a recent claim of an exponential
speedup for elastic waves, which is at most polynomial once a norm the
claim held fixed grows with the grid, and fails on its readout and
data; and it admits the coupled oscillators that claim was modeled on,
against a linear-time integrator, making explicit the conditions their
proven speedup needs. The oscillators and the three-dimensional
Poisson functional are the two cases in this paper that clear both
stages. For the FeMo-cofactor, an advantage claim disputed in the
literature, the criterion passes stage~1 if the classical exponent
along active spaces exceeds $2.1$ to $3.4$, and reduces stage~2 to the
break-even price of a logical gate, $r^{*}\approx 1.1\times 10^{10}$,
between the work and time prices of Sec.~\ref{sec:two_stage}. Beyond
the $76$-orbital model, and granted that the initial state's overlap
with the ground state does not shrink as the active space grows, it
states the growth the classical cost of chemical accuracy must exceed
for the quantum route to be faster in wall-clock time: about the
seventh to eighth power of the number of orbitals at $N=404$. That is
the use we intend for the criterion: to separate applications worth a
full resource analysis from those that are not, before the analysis is
paid for.

The main contribution of this work is the criterion: the conversion of
a known caveat~\cite{Aaronson2015,Babbush2021,Hoefler2023,Dalzell2025,Jennings2026}
into a computable threshold, by \emph{measuring} the quantities that
statements in the literature leave generic, $\psucc$, $f$ and
$D_{\mathrm{eff}}$, and setting them against a measured classical
exponent. A secondary contribution, reached in the study of power
flow, is the Carleman lift of a natively discrete fixed-point map in
the one problem where the per-iteration readout had been identified as
the binding constraint~\cite{soevarsson2022}: an instantiation of the
history-state encoding of the quantum ODE
solvers~\cite{Berry2014,LiuKolden2021,Krovi2023} (as done before for
other discrete maps~\cite{LiuML2024,WuLi2026}), that consumes the
whole history, as proposed by Liu and Lin~\cite{LiuLin2024}. It shares
with Ref.~\cite{Akiba2025}, for Arrhenius rates in reactive flow, the
Taylor expansion of a transcendental nonlinearity before Carleman
lifting, and the same trade-off between truncation order and numerical
stiffness. Carleman linearization had been applied to power systems
before, to the swing equation, but only classically and for filtering
rather than for solving~\cite{Medewar2023}. The lift and the criterion
do not depend on each other: the lift removes a documented obstacle
whatever the verdict on admissibility, and the criterion applies to
quantum linear solvers in general, as its application to three
published analyses, to the Poisson family and to three use cases
shows.

There is one important remark that generalizes the
results of this paper: \emph{nothing in the derivation of Eqs.~\eqref{eq:floor}
  and~\eqref{eq:readout_min} uses the fact that the state comes from a
  linear solve.} They price the readout of a vector encoded in the
amplitudes of a state, and they bind any quantum algorithm whose
deliverable is such a vector, read out by sampling or coherently,
whatever prepared the state: a quantum differential-equation solver
returning the field rather than an observable of it, a variational
solver returning its optimized state, or any other route that ends in
a state whose components are the answer. The branch rule is equally
general: a functional moves the problem to amplitude estimation and
silences the floor, which is why applications built on expectation
values are where advantage is usually sought, as in
Ref.~\cite{tsemo2026quantumlinearsolversquantum} for quantum
chemistry, where ``the need to read the full solution vector is
avoided by appending a quantum circuit at the end of the HHL circuit
to extract correlation energies''. Two things do not carry over
unchanged. First, the floor is silent when the answer is encoded in
the computational basis, as for a factor, a marked item, or a
candidate bitstring proposed by an annealer: a single sample is the
answer, it can be checked classically, and no amplitude is
estimated. Second, stage~1 needs the growth with $n$ of the quantum
cost per shot. For quantum linear solvers, that growth is carried by
$\kappa$. The query complexity $\Theta(\kappa\sqrt{s}\log(1/\epsilon))$
of Refs.~\cite{BravoPrieto2026,Patel2026} is optimal over all
matrices of given $\kappa$ and $s$ in the sparse-access model, so the
gate applies to every algorithm whose cost depends on the matrix only
through $\kappa$ and $s$; a solver that exploits further structure of
a particular family is not covered. For
another family, the gate must be re-derived from that family's own
complexity, and its verdict rules out the problem class only where
that complexity is a lower bound; built on an upper bound alone, it
rules out only the algorithm that attains it. For variational methods,
where $\kappa$ acts through the difficulty of the optimization rather
than through a query count, that extension of stage~1 is an open
question. Stage~2 at the absolute floor needs neither: it asks only
that each shot cost at least one entangling gate, and applies to every
such route as it stands, variational or fault-tolerant.

What would change the verdict for power flow? Nothing in the
construction. The readout bound is evaluated with every quantum factor
at its theoretical best, $\kappa = \alpha = 1$, ideal post-selection,
one entangling gate per query, and the solver's inverse, and the
readout alone still costs more than the classical solve at the
accuracy the application requires: provably by sampling for a solver
that returns the solution state itself, and, on fourteen of the
fifteen grids measured, with the best known procedure coherently. With
the data access, stage~1 fails even at $\kappa=1$, and, once the
condition number is counted, by a wide margin. A better encoding,
solver, or preconditioner does not move a bound that none of them
enters. Loosening the tolerance does not help either: stage~1 fails at
any tolerance, and only the idealized stage-2 comparison, which grants
$\kappa=1$, is sensitive to it, with a margin of $0.8$ to $12$ at
$10^{-4}$~p.u.\ on the grids measured, which has closed on one grid
and may close on the largest public grids (see
Sec.~\ref{sec:pf_verdict}). Nor do the routes around the readout, for
power flow or any other problem. A variational optimization that reads
only its final state, as in the quantum power flow of
Ref.~\cite{Liu2022qpf}, has no cost model the criterion could price
and, as its authors state, no proven advantage; its final download
alone already costs more than the classical solve on fourteen of our
fifteen grids when read coherently, and more than fifty times as much
when sampled, before any optimization is paid for. Coherent tomography
and iterative refinement soften the $1/\epsilon^{2}$ factor but keep
the factor of the vector's length: the first is included in every
verdict reported here, and the second reloads a classical right-hand
side at every round, reinstating the QRAM that our arithmetic oracle
avoids, and faces the same exponent gate
(Sec.~\ref{sec:floor}). Classical shadows and variational linear
solvers do not escape the floor either (Sec.~\ref{sec:beyond_floor}),
while annealers and regression surrogates, which return classical
objects, are outside the criterion's scope. Finally, better quantum
hardware is not the solution either: a fault-tolerant solver opens the
coherent route, which the bound already includes, and the boundary is
otherwise set by readout, data access and conditioning,
properties of the problem rather than of the device.

What would change the verdict, for any problem where a
quantum linear solver is used, is a different question asked of the
same physics: a functional of the solution rather than the solution
itself moves the problem to the other branch of the rule in
Sec.~\ref{sec:two_stage}, where the floor is silent and the accuracy
cost is $1/\epsilon$ inside the circuit. Whether any quantity a grid
operator actually needs has that form is a question for power systems
engineering rather than for this paper, and we think it is the right
question to take from it. A last direction, for every application at
once, is to raise the factor $\psucc f$ where the problem's own floor
binds but the absolute floor does not, or to shrink $\lVert
x\rVert_{2}$ by asking the solver for a correction to a cheap estimate
rather than for the state itself. The route we know, amplitude
amplification, trades the factor $1/(\psucc f)$ in shots for
$1/\sqrt{\psucc f}$ coherent repetitions and needs the solver's inverse
to do so; it gains at most quadratically in $\psucc f$, and never
below the absolute floor.

Our construction for power flow also taught a methodological
lesson. Three quantities take misleading values on the three-bus
system (Fig.~\ref{fig:test_systems}), all in the same direction: the
unrolling depth at which the truncation error saturates is shallower;
the product $\psucc f$ is higher, by a factor of $23$ relative to the
larger networks; and the conditioning is nearly insensitive to the
ordering of candidate rows under a positional selection rule, changing
by $0.4\,\%$ against $26\,\%$ on IEEE case9, which is why
Appendix~\ref{sec:carleman} uses an order-invariant rule. The cause is
common to all three: with two unknown buses, the contraction, the
condition number and the number of redundant constraint groups are all
atypically small. A resource estimate calibrated on the smallest
instance that fits a device is therefore biased toward advantage, and
every number that enters a verdict in this work is taken from the
larger networks. A loose accuracy target biases the same way: on the
three-bus system, the saving that eigenvalue-sparse phase estimation
brings to the controlled evolutions of the eigenvalue register is
$34\times$ at $30\,\%$ accuracy and only $2.0\times$ at $1\,\%$ and
below~\cite{Zenodo}, so a saving should be quoted with the accuracy at
which it holds.

A natural next application is the framework of
Ref.~\cite{ChenChan2026} for correlated electronic structure, which
seeks polynomial speedups in a correlation length rather than in
system size. Applying the criterion there requires settling the
classical comparator, since local correlation methods of the DLPNO and
LNO families are what practitioners use in that regime, and how the
readout normalization scales with the interaction range. To conclude,
the criterion is cheap enough to apply early, with modest classical
resources, and Sec.~\ref{sec:recipe} gives the procedure to apply it to
any problem. We hope to see it applied to applications we have not
considered, and admitting some of them: that would point to use cases
worth pursuing with quantum linear solvers.

\paragraph*{Note added.} After this work was substantially complete we
became aware of Refs.~\cite{BravoPrieto2026,Patel2026}, which together
settle the query complexity of the quantum linear systems problem in
the sparse-access model at
$\Theta(\kappa\sqrt{s}\log(1/\epsilon))$. Their results have been
incorporated into the paper because they strengthen our conclusions in
three ways: (i) they close the middle factor of
Eq.~\eqref{eq:three_factors}, so that the obstruction priced here can
no longer be deferred to a better algorithm within that model; (ii)
they make stage~1 an exponent comparison against that model's optimum;
and (iii), by obtaining constant success probability at a query cost
linear in $\kappa$, they furnish an independent demonstration that
$\kappa$ moves between $\Shots$ and $\Queries$ rather than leaving the
product. A result that settles the cost of preparing the solution
state is, for our paper dealing with the cost of reading it, the most
useful kind of neighboring work.

\begin{acknowledgments}
  The author thanks Andrew Sutcliffe and Oriol Ball\'o Gimbernat for
  discussions. The results of this paper were obtained through
  extensive exchanges with Claude Opus v5.0 and v5.5, providing the
  majority of the coding refinements and of the technical approach
  leading to the criterion. The initial prompts were motivated by
  generalizing the code baseline written by us, which already included
  the Carleman lift for the power flow problem. Claude Opus 5.0 was
  also fed with our ideas of enhancing the HHL core of our code with
  adaptive Bayesian / iterative QPE. The various conversations gave us
  the idea to perform a thorough literature search on quantum linear
  solvers beyond the power flow problem, unlocking the path leading to
  the formulation of the two-stage criterion, our central
  contribution. Claude produced in passing analytical observations
  which helped formulating the criterion, and was then prompted to
  numerically check the proof. Further interactions helped producing
  various cross-checks, using the code baseline, against problems
  beyond power flow. The manuscript was written manually, informed by
  AI-generated notes, and the proofs were carefully re-derived out of
  the notes produced by Claude. The paper was also checked for
  correctness and clarity after the first draft, to revise the paper
  after we found some technical issues. The author takes sole
  responsibility for correctness of the final work.
\end{acknowledgments}

\section*{Data availability}
The data that support the findings of this article are openly
available~\cite{Zenodo}.

\appendix

\section{\texorpdfstring{Proof of Theorem~\ref{thm:readout}}{Proof of the readout bounds}}
\label{app:readout}

We recall here the assumptions and notations of the theorem: $D\ge2$,
$x\in\mathbb{R}^{D}$, $0<\epsilon\le 1/10$, and
$0\le\delta<1/2$. $\mathcal{N}_{\epsilon}(x)$ is the set of vectors,
$x$ included, obtained from $x$ by rotations, each of angle at most
$7\epsilon$, in one or several disjoint planes of pairs of coordinate
axes.

We write $a =\lVert\hat{x}\rVert_{\infty} =
1/\sqrt{D_{\mathrm{eff}}}$, and we use the standard rotation matrix
for a two-component vector,
\[R(\theta)=\left(\begin{matrix}\cos\theta & -\sin\theta\\
  \sin\theta & \cos\theta\end{matrix}\right).\]
An output $\tilde{y}$ is \emph{acceptable} for $y$ if
$\lVert\tilde{y}-y\rVert_{\infty}\le\epsilon\lVert y\rVert_{\infty}$, or, for the
sign-insensitive task, if this holds for $\tilde{y}$ or $-\tilde{y}$. Parts~(a)
and~(b) compare two inputs, part~(c) a family of them. As $q$ and
$\ket{\phi}$ are common to the inputs, only the wanted block differs.

We provide here a clarification on the \emph{query model.} In (b)
and~(c), the procedure interleaves input-independent unitaries with
calls to $U$, $U^{\dagger}$ or their controlled versions, possibly
chosen according to earlier outcomes, and must succeed whichever
unitary $U$ preparing the input's state it is given; this black-box
model does not cover procedures that exploit a particular solver
circuit. With measurements deferred, the procedure ends in a pure
state, and an adaptively chosen call becomes one call
$\sum_{m}\ket{m}\!\bra{m}\otimes V_{m}$, each $V_{m}$ one of the four
types.

\subsection{Parts (a) and (b)}

\emph{Distinguishing two inputs.} Let us define a deviation of the
solution $x$, which will help us for the proof of parts (a) and
(b). We take two indices $j\neq j'$ (as $D\ge 2$, this is possible),
such that $\lvert\hat{x}_{j}\rvert = a$ and $\beta =
\lvert\hat{x}_{j'}\rvert\le a$. We define the vector $x' = Rx$, with
$R$ a linear transformation acting as $R(\pm\theta)$, $\theta =
5\epsilon/2$, on the coordinates $(j,j')$ and as the identity
elsewhere, the sign chosen so that
$\lvert\hat{x}'_{j'}-\hat{x}_{j'}\rvert = a\sin\theta +
\beta(1-\cos\theta)$. Then $x'\in\mathcal{N}_{\epsilon}(x)$, $\lVert
x'\rVert_{2} = \lVert x\rVert_{2}$, and $\lVert x - x'\rVert_{\infty}
\ge \lVert x\rVert_{\infty}\sin\theta$. The two components that change
have modulus at most $\lVert
x\rVert_{2}\,a(\cos\theta+\sin\theta)\le(1+\theta)\lVert
x\rVert_{\infty}$, so $\lVert x'\rVert_{\infty}\le(1+\theta)\lVert
x\rVert_{\infty}$, and an output acceptable for both inputs would put
them within $\epsilon(2+\theta)\lVert x\rVert_{\infty}$ of each
other. Their acceptable outputs are therefore disjoint as soon as
\begin{equation}
  \label{eq:twopoint_theta}
  \sin\theta \;>\; \epsilon\,(2+\theta),
\end{equation}
which holds at $\theta = 5\epsilon/2$ for every $\epsilon\le1/10$: the
difference $\sin(5\epsilon/2)-2\epsilon-5\epsilon^{2}/2$ is concave,
vanishes at $\epsilon=0$, and is positive at $\epsilon=1/10$
($\sin\tfrac14\approx0.2474>0.225$). For the sign-insensitive task,
$x$ and $-x'$ have disjoint acceptable outputs too, since $\lvert
x_{j}+x'_{j}\rvert\ge(1+\cos\theta-\sin\theta)\lVert x\rVert_{\infty}
>\lVert x\rVert_{\infty}>\epsilon(2+\theta)\lVert x\rVert_{\infty}$.

\emph{How close the two states are.} The rotation turns the in-plane
part of $\hat{x}$, of squared norm $a^{2}+\beta^{2}$, by $\theta$ and
leaves the rest unchanged, so, $q$ and $\ket{\phi}$ being common to
both inputs, 
\begin{equation}
  \label{eq:twopoint_gamma}
  \begin{split}
  \langle\Psi_{x}\vert\Psi_{x'}\rangle &= 1-\gamma,\\
  \gamma &= q(1-\cos\theta)(a^{2}+\beta^{2}) \le q\,a^{2}\theta^{2}\\
  &= \frac{25\,q\,\epsilon^{2}}{4D_{\mathrm{eff}}} \le \frac{1}{16},
  \end{split}
\end{equation}
using $\beta\le a$, $1-\cos\theta\le\theta^{2}/2$, $\epsilon\le1/10$,
$q\le1$ and $D_{\mathrm{eff}}\ge1$.

\emph{Part (a).} A procedure that succeeds with probability at least
$1-\delta$ on both inputs, using $k$ copies, induces a test between
$\ket{\Psi_{x}}^{\otimes k}$ and $\ket{\Psi_{x'}}^{\otimes k}$,
whatever joint, adaptive measurement it performs: declare $x$ when the
output is acceptable for $x$. The error of this test is associated to
a probability at most $\delta$ on $x$, and on $x'$ too, since by
disjointness no output is acceptable for both. By the Helstrom bound
the two errors sum to at least $1-\tau$, with
$\tau=\tfrac12\lVert\rho-\rho'\rVert_{1}$ the trace distance of the
two states, so $\tau\ge1-2\delta>0$, which is where $\delta<1/2$
enters. For pure states, $\tau =
[1-\lvert\langle\Psi_{x}\vert\Psi_{x'}\rangle\rvert^{2k}]^{1/2}$,
hence $(1-\gamma)^{2k}\le1-(1-2\delta)^{2}=4\delta(1-\delta)$. With
$\ln[1/(1-\gamma)]\le\gamma/(1-\gamma)$, and $1-\gamma\ge15/16$ and
$1/(2\gamma)\ge(2/25)\,D_{\mathrm{eff}}/(q\epsilon^{2})$ from
Eq.~\eqref{eq:twopoint_gamma}, we get
\begin{equation*}
  \begin{split}
  k &\ge \frac{1-\gamma}{2\gamma}\,\ln\frac{1}{4\delta(1-\delta)}\\
    &\ge \frac{3}{40}\,\frac{D_{\mathrm{eff}}}{q\epsilon^{2}}\,
       \ln\frac{1}{4\delta(1-\delta)} ,
  \end{split}
\end{equation*}
which we round down to $1/16$, as given in the theorem; at $\delta=0$,
no finite $k$ suffices.

\emph{Part (b).} Let us define the unitary $U$ such that
$U\ket{0}=\ket{\Psi_{x}}$. The overlap $1-\gamma$ is real and
positive, so the two states make an angle $\mu$, $\cos\mu=1-\gamma$,
in the plane they span; we define $W$ such that it rotates
$\ket{\Psi_{x}}$ to $\ket{\Psi_{x'}}$ in that plane, and it is the
identity elsewhere. Then, with $U' = WU$, we can prepare
$\ket{\Psi_{x'}} = U'\ket{0}$, so the procedure must succeed with $U'$
as with $U$, and $\lVert U'-U\rVert = \lVert W-I\rVert = 2\sin(\mu/2)
= \sqrt{2\gamma}$. The same bound holds for the inverses, for the
controlled versions, and, block by block, for an adaptively chosen
call, as
$\lVert\sum_{m}\ket{m}\!\bra{m}\otimes(V'_{m}-V_{m})\rVert=\max_{m}\lVert
V'_{m}-V_{m}\rVert$, with $V'_{m}$ the call $V_{m}$ made with $U'$. By
the hybrid argument, replacing the $k_{U}$ calls one at a time, the
final pure states on the two inputs are within $k_{U}\sqrt{2\gamma}$
of each other. A success of the procedure on both states again
requires a trace distance, at most that Euclidean distance, of at
least $1-2\delta$. With
$\sqrt{2\gamma}\le(5/\sqrt{2})\,\epsilon\sqrt{q/D_{\mathrm{eff}}}$,
\begin{equation*}
  \begin{split}
  k_{U} &\ge \frac{1-2\delta}{\sqrt{2\gamma}}\\
        &\ge \frac{\sqrt{2}}{5}\,(1-2\delta)\,\frac{\sqrt{D_{\mathrm{eff}}/q}}{\epsilon},
  \end{split}
\end{equation*}
which we round down to $1/4$ ($\sqrt{2}/5\approx0.283$), as given in
the theorem.

\subsection{Part (c)}

Let $S=\{j:\lvert x_{j}\rvert\ge\lVert x\rVert_{\infty}/2\}$,
$D_{1/2}=\lvert S\rvert\ge2$ and $\ell=\lfloor D_{1/2}/2\rfloor$, and
split $2\ell$ elements of $S$ into disjoint pairs $(j_{p},j'_{p})$,
$p=1,\dots,\ell$. With $\theta=7\epsilon$, which sets the radius of
$\mathcal{N}_{\epsilon}(x)$, let $R_{b}$, for $b\in\{0,1\}^{\ell}$,
act as $R(\theta b_{p})$ on the coordinates $(j_{p},j'_{p})$ of each
pair and as the identity elsewhere, and let
$y_{b}=R_{b}x\in\mathcal{N}_{\epsilon}(x)$.

\emph{Disjointness.} The components of every $y_{b}$ have modulus at
most $(\cos\theta+\sin\theta)\lVert
x\rVert_{\infty}\le(1+\theta)\lVert x\rVert_{\infty}$. If $b$ and $b'$
differ in pair $p$, the restrictions of $y_{b}$ and $y_{b'}$ to that
pair differ by $\pm(R(\theta)-I)v$, with $v$ the pair of components of
$x$, of norm 
$2\sin(\theta/2)\lVert v\rVert\ge\sqrt{2}\sin(\theta/2)\lVert
x\rVert_{\infty}$; one of its components is at least
$\sin(\theta/2)\lVert x\rVert_{\infty}$, so, as for
Eq.~\eqref{eq:twopoint_theta}, the acceptable outputs of $y_{b}$ and
$y_{b'}$ are disjoint as soon as
$\sin(\theta/2)>2\epsilon(1+\theta)$. At $\theta=7\epsilon$ this holds
for every $\epsilon\le1/10$, by the same concavity argument
($\sin0.35\approx0.3429>0.34$). For the sign-insensitive task, $y_{b}$
and $-y_{b'}$ differ on that pair by $(R(\theta)+I)v$, of norm
$2\cos(\theta/2)\lVert v\rVert$, and
$\cos(\theta/2)>2\epsilon(1+\theta)$.

\emph{Oracles and progress measure.} For an orthogonal $D\times D$
matrix $R$, let $\widehat{C}(R)$ act as $R$ on the block and as the
identity on its orthogonal complement. If $U$ prepares
$\ket{\Psi_{x}}$, then $U_{b}=\widehat{C}(R_{b})U$ prepares
$\ket{\Psi_{y_{b}}}$, so the procedure succeeds with every $U_{b}$; it
may know $x$ and the construction. We adapt the progress-measure
argument of the adversary method~\cite{Ambainis2002}, with equal
weights, proving the bound on one call directly since these oracles
are not standard query oracles. Let $\ket{\psi^{b}_{t}}$ be the
procedure's state after $t$ calls when given $U_{b}$, and
$\Phi_{t}=\sum\lvert\langle\psi^{b}_{t}\vert\psi^{b'}_{t}\rangle\rvert$
over the $\ell\,2^{\ell}$ ordered pairs $(b,b')$ that differ in one
bit, so that $\Phi_{0}=\ell\,2^{\ell}$.

\emph{The end.} The final measurement accepts $y_{b}$'s outputs with
probability $p\ge1-\delta$ on $\ket{\psi^{b}_{k_{U}}}$ and, by
disjointness, $p'\le\delta$ on $\ket{\psi^{b'}_{k_{U}}}$. By the
Bhattacharyya bound their overlap is at most
$\sqrt{pp'}+\sqrt{(1-p)(1-p')}$, the cosine of the angle between
$(\sqrt{p},\sqrt{1-p})$ and $(\sqrt{p'},\sqrt{1-p'})$, largest at
$p=1-\delta$, $p'=\delta$ since $\delta<1/2$; so
$\Phi_{k_{U}}\le2\sqrt{\delta(1-\delta)}\,\ell\,2^{\ell}$.

\emph{One call.} Operations between calls leave every overlap unchanged. Let $(b,b')$
differ only in pair $p$. The $R_{b}$ commute, so $R_{b}^{\top}R_{b'}$ rotates plane $p$
alone, by $\pm\theta$; $\widehat{C}(R_{b}^{\top}R_{b'})^{\pm1}-I$ then has norm
$2\sin(\theta/2)$ and acts only on the range of the projector $\Pi_{p}$ onto
$\ket{1}\otimes\mathrm{span}(e_{j_{p}},e_{j'_{p}})$, tensored with the identity on the
other registers. Each type of call $V$ has
$V(U_{b})^{\dagger}V(U_{b'})=I+X^{\dagger}(\widehat{C}-I)X$ with $\lVert X\rVert\le1$
independent of $b$: $X=U$ and $\widehat{C}=\widehat{C}(R_{b}^{\top}R_{b'})$ for a call to
$U$; $X=I$ and $\widehat{C}=\widehat{C}(R_{b}^{\top}R_{b'})^{-1}$ for a call to
$U^{\dagger}$; and, for a controlled call, $X$ times the projector onto the set control.
A call, adaptively chosen or not, therefore changes $\langle\psi^{b}\vert\psi^{b'}\rangle$
by at most
$2\sin(\theta/2)\sum_{m}\lVert\Pi_{p}X_{m}\psi^{b}_{m}\rVert\,\lVert\Pi_{p}X_{m}\psi^{b'}_{m}\rVert$,
with $\psi_{m}$ the part of the state before the call in block $m$, and
$\sum_{m,p}\lVert\Pi_{p}X_{m}\psi^{b}_{m}\rVert^{2}\le1$ as the $\Pi_{p}$ are orthogonal.
With $2uv\le u^{2}+v^{2}$, summed over the ordered pairs, $\Phi$ drops by at most
$2\sin(\theta/2)\,2^{\ell}\le7\epsilon\,2^{\ell}$ per call. Hence
\begin{equation*}
  \begin{split}
  k_{U} &\ge \frac{\ell\bigl[1-2\sqrt{\delta(1-\delta)}\bigr]}{2\sin(\theta/2)}\\
        &\ge \bigl[1-2\sqrt{\delta(1-\delta)}\bigr]\,
             \frac{\lfloor D_{1/2}/2\rfloor}{7\epsilon}.
  \end{split}
\end{equation*}

\subsection{Random stopping, upper bounds, and tightness}

\emph{Random stopping.} If the number of copies or calls is decided as the procedure
goes, (a)--(c) bound its largest value.

\emph{The upper bounds.} We use Ref.~\cite{vanApeldoorn2023}, and
write $\eta=\epsilon/\sqrt{D_{\mathrm{eff}}}$ for the $\ell_{\infty}$
error on $\hat{x}$ that accuracy $\epsilon$ on $x$ requires
(Sec.~\ref{sec:floor}); every estimate is made to error $\eta/2$. From
copies, projecting onto the block leaves $\ket{\hat{x}}$ with
probability $q$, and Proposition~19 in Ref.~\cite{vanApeldoorn2023}
estimates $\hat{x}$ up to a global phase from $\mathcal{O}(\log
D\,\log(D/\delta)/\eta^{2})$ copies of it,
$\widetilde{\mathcal{O}}(D_{\mathrm{eff}}/(q\epsilon^{2}))$ in all. At
$q=1$, the amplitudes of $\ket{\Psi_{x}}$ are those of $\hat{x}$ on
the block and zero elsewhere, all real, and Proposition~24 in
Ref.~\cite{vanApeldoorn2023}, with the block as its index set $R$,
returns $\hat{x}$ with its sign from
$\widetilde{\mathcal{O}}(\sqrt{D}/\eta)=\widetilde{\mathcal{O}}(\sqrt{DD_{\mathrm{eff}}}/\epsilon)$
calls to $U$ and $U^{\dagger}$. For $q<1$, given a lower bound on $q$ within a constant
factor, fixed-point amplitude amplification~\cite{Yoder2014} first raises the weight of
the block to $1-P\ge1-\eta^{2}/16$ with $\mathcal{O}(\log(1/\eta)/\sqrt{q})$ calls, so
that no amplitude outside the block exceeds $\eta/4<\eta/2$, as Proposition~24 requires
of the indices outside $R$. The amplification leaves an unknown phase on the block, so
Proposition~24, which returns real parts, is applied to the amplified unitary and to $i$
times it, which needs controlled calls; at
$\widetilde{\mathcal{O}}(\sqrt{D}/\eta+\sqrt{P}/\eta^{2})=\widetilde{\mathcal{O}}(\sqrt{D}/\eta)$
calls to the amplified unitary, this makes
$\widetilde{\mathcal{O}}(\sqrt{DD_{\mathrm{eff}}/q}/\epsilon)$ controlled calls to $U$ and
$U^{\dagger}$. From copies and for $q<1$, the estimate is within $r$ of
$e^{i\chi}c\,\hat{x}$ in each entry, with $r=\eta/2$ and $\eta/\sqrt{2}$ respectively,
$\chi$ an unknown phase and $\sqrt{1-P}\le c\le1$. Aligning the phase of its largest entry
and keeping real parts leaves an error at most $r+a(1-c+\sin^{2}\lambda)$, with
$\sin\lambda\le r/(ca-2r)$ the error of that phase, below $0.8\,\eta$ for
$\epsilon\le1/10$, and gives $\hat{x}$ up to a global sign, the task of the theorem's last
sentence. These are the best known procedures for a vector of given $D$ and
$D_{\mathrm{eff}}$, in the worst case over such vectors.

\emph{How tight the bounds are.} At $q=1$, this coherent cost exceeds
the larger of (b) and~(c) by at most
$\min\{\sqrt{D},\sqrt{DD_{\mathrm{eff}}}/D_{1/2}\}$, up to constants
and logarithms. A vector flat on $s$ known coordinates and zero
elsewhere is read from $\widetilde{\mathcal{O}}(s/\epsilon)$ calls
(Proposition~24 in Ref.~\cite{vanApeldoorn2023} with $R$ that
support), which (c) matches up to logarithms, as
$D_{\mathrm{eff}}=D_{1/2}=s$. A near-uniform vector has $D_{1/2}\simeq
D$, and (c) gives $\Omega(D/\epsilon)$, the order of the worst case:
for the $\ell_{\infty}$ norm, Theorem~52 of
Ref.~\cite{vanApeldoorn2023}, proven from their Lemma~51, requires
$\widetilde{\Omega}(\min\{1/\eta^{2},\sqrt{D}/\eta\})$ applications of
a state-preparation unitary and its inverse to estimate
$\lvert\hat{x}\rvert$, hence $\hat{x}$, to error $\eta$, that is
$\widetilde{\Omega}(D/\epsilon)$ at $\eta=\epsilon/\sqrt{D}$, with no
explicit constant; (c) supplies one, at the given vector.

The two angle choices and the constants above are also checked
numerically in Ref.~\cite{Zenodo}.

\section{The Carleman lift for the power flow problem}
\label{app:lift}

This appendix gives the construction of Sec.~\ref{sec:lift}: the test
systems and the iteration that is lifted, the lift and its trajectory system, its
convergence (Proposition~\ref{prop:lift_convergence}), the benchmark, its
conditioning and its block encoding. The numbers quoted are reproduced by the
scripts of Ref.~\cite{Zenodo}.

\subsection{The iteration that is lifted, and the test systems}
\label{app:testsys}

The state vector $x$ of Eq.~\eqref{eq:state} carries a voltage magnitude for every
non-slack bus. We therefore treat generator (PV) buses as PQ buses whose
reactive injection is held at its value at the solution, instead of holding their
voltage at its set point as textbook fast-decoupled load
flow does~\cite{StottAlsac1974}. We call the resulting map the \emph{all-PQ
iteration}. It has the same fixed point as the textbook iteration, the operating
point, but not in general the same contraction factor; the test systems below
show where the difference matters. The all-PQ iteration takes one piece of the
solution, the generators' reactive output, as data, and together with the
injections recomputed from the converged voltages it makes the operating point a
fixed point of the map by construction. It is a convenience for testing the lift
against a known answer, not a solver for the generator-voltage problem, and we
state it as a limitation of the construction. It does not enter the criterion,
whose classical cost is that of the textbook iteration.

\begin{figure}[t]
  \centering
  \includegraphics[width=\columnwidth]{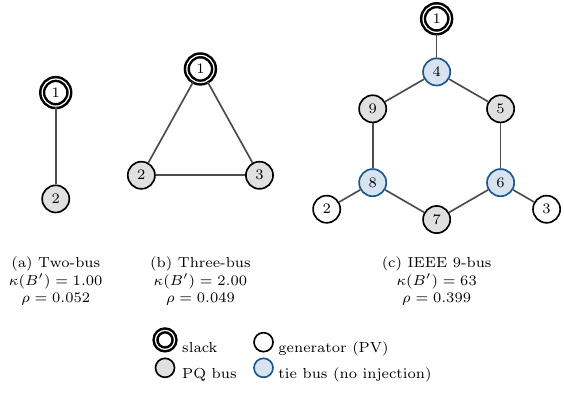}
  \caption{The systems small enough to draw, with the equilibrated
    condition number $\kappa(B')$ and the contraction factor $\rho$ of
    Eq.~\eqref{eq:rho}. (a)~The two-bus system. (b)~The three-bus system of
    Ref.~\cite{soevarsson2022}, in its bus numbering. (c)~IEEE 9-bus, XB variant. Bus
    roles are those of the network.}
  \label{fig:test_systems}
\end{figure}

We use a two-bus and a three-bus system
small enough to state in full, depicted in
Fig.~\ref{fig:test_systems}, the latter system being that of
Ref.~\cite{soevarsson2022} so that our numbers can be compared against
published ones. The figure gives, for each system, the two parameters of
Sec.~\ref{sec:pf_fdlf}: the equilibrated condition number of $B'$, which the
trajectory system inherits (Appendix~\ref{sec:lift_conditioning}), and $\rho$, which
sets the convergence rate of the iteration (Appendix~\ref{sec:lift_convergence}). The
two small systems sit at $\kappa(B')\le2$ and $\rho\approx0.05$; the nine-bus case is
$31$ times worse conditioned and contracts eight times more slowly, which is why no
number entering a verdict is taken from the small systems
(Sec.~\ref{sec:discussion}). We also use the IEEE $9$-, $14$-, $30$-, $57$- and
$118$-bus cases; the $300$-bus case enters only the classical cost fit of
Sec.~\ref{sec:pf_verdict}.

The test systems are run under three variants of the two matrices.
Each branch between two buses $i$ and $k$ enters $\Im Y$ through its
susceptance $-X_{ik}/(R_{ik}^2+X_{ik}^2)$, as described in
Sec.~\ref{sec:pf_fdlf}. Replacing this susceptance by $-1/X_{ik}$, its
value at $R_{ik}=0$, and leaving out shunts, line charging, and tap
ratios, gives minus the graph Laplacian of the grid network weighted by
$1/X_{ik}$, restricted to the non-slack buses. This discards line
resistances and is the standard remedy when the
resistance-to-reactance ratio, $R/X$, is high enough to degrade the
decoupling~\cite{StottAlsac1974}. Applied only to the $P$--$\theta$ matrix
$B$, it gives the \emph{XB variant}; applied only to the $Q$--$V$
matrix $B'$, it gives the \emph{BX variant}; and the primitive choice
$B = B' = \Im Y$ is the \emph{BB variant}. From IEEE case9 to case57,
the all-PQ and the textbook iterations both contract under either
variant, with $\rho$ below $0.7$ throughout. On IEEE~118, whose median
$R/X$ ratio is $0.26$, the variant and the treatment of generator
buses decide convergence together. With generator voltages held, as in
textbook fast-decoupled load flow, XB contracts at $\rho = 0.195$ and
converges from a flat start (as {\tt pandapower}'s own fast-decoupled
solver does: in five iterations to the $10^{-4}$ accuracy of
Sec.~\ref{sec:pf_verdict}, and about ten at its default tolerance),
while BB is expansive, $\rho = 2.00$, the familiar failure of the
primitive variant at high $R/X$. In the all-PQ iteration, both
variants are expansive, $\rho = 4.479$ under XB and $4.722$ under BB.

Case118 is therefore a non-convergent instance \emph{of our
  iteration} (divergent under BB, bounded but non-convergent under
XB), and it serves the paper as such, as the test of the locally
expansive case. It is not evidence that fast-decoupled load flow fails
on IEEE~118, which it solves. What XB
changes in our model is the conditioning of the $P$--$\theta$ matrix,
$\kappa(B)$, which falls from $1736$ to $601$; $\kappa(B') = 1736$ in
both variants, since XB leaves the $Q$--$V$ matrix untouched. All
$N=1$ results for case118 use XB, on the conditioning grounds of
Appendix~\ref{sec:lift_conditioning}.

\subsection{The lift and the trajectory system}
\label{sec:carleman}

Carleman linearization adjoins the monomials of the state up to total
degree $N$ as new variables, in which a polynomial map becomes
linear~\cite{Carleman1932} in infinitely many variables; truncation at
degree $N$ is approximate. Applied to the fast-decoupled map $G$ of
Eq.~\eqref{eq:map}, it gives
$\widetilde{\Phi}_{N}(x^{(k+1)}) =
\widetilde{A}_{C}\widetilde{\Phi}_{N}(x^{(k)})$ up to terms of degree above $N$,
with $\widetilde{A}_{C}$ the Carleman matrix; the all-PQ iteration gives every
non-slack bus the same pair of variables, hence the same family of monomials.
The constant monomial maps to itself and would pin the spectral radius at $1$
however strongly the map contracts, so we deflate it: writing
$\widetilde{\Phi}_{N}(x) = (1,\ \Phi_{N}(x))$,
\begin{equation}
  \label{eq:deflate}
  \widetilde{A}_{C} \;=\;
  \begin{pmatrix} 1 & 0 \\ a & A_{C} \end{pmatrix},
  \qquad
  \Phi_{N}(x^{(k+1)}) \;\mathrel{\approx}\; a + A_{C}\,\Phi_{N}(x^{(k)}),
\end{equation}
with $a\in\mathbb{R}^{d_{N}}$ the first column below the corner, moved
to the right-hand side. Deflation is exact and raises the readout fraction
from $0.002$--$0.03$ to $0.23$--$0.33$ on the systems where it was
measured.

We then unroll to remove the loop: stacking $K+1$ steps gives one
bigger linear system $Tz = b$ with
\begin{equation}
  \label{eq:explicit}
  T \;=\; I_{K+1}\otimes I_{d_{N}} \;-\; L\otimes A_{C},
\end{equation}
$L$ the lower shift on the step register and $b=(0,a,\dots,a)$, so that
block row $k$ reads $z_{k}=a+A_{C}z_{k-1}$ with $z_{0}=0$, the lift being expanded
at the start. Its solution contains the whole
trajectory, so one readout replaces $K$ (Fig.~\ref{fig:loop_vs_lift}). Since $L$
is nilpotent, $T$ is unipotent: $\det T = 1$ and $T^{-1}$ is a finite Neumann
series, so the system is solvable even when the iteration diverges, and
everything difficult about the construction is about conditioning.

\emph{The descriptor form.} The explicit Carleman matrix $A_{C}$ carries
$B^{-1}$ and $B'^{-1}$, which are structurally full, and is $61$ to $100\,\%$
dense on the systems tested. The form that is block-encoded is therefore the
descriptor form, which keeps $B$ and $B'$ un-inverted, adds correction
variables, and stays sparse: $3.4\times10^{-2}$ on the three-bus system and
$3.7\times10^{-3}$ on case9, at $N=2$ and $K=3$. Its constraint rows are redundant
by a number that can be counted, and exact only for linear constraints, so from
$N=2$ a square subsystem is selected, with an order-invariant rule: a positional
rule makes the conditioning depend on the ordering of the candidate rows, by up to
$26\,\%$ on case9. The descriptor form is a different polynomial model from the
explicit lift. At $N=1$ it is the simultaneous fast-decoupled step, whose answer
differs from the explicit lift's by $7\times10^{-3}$ on the three-bus system, and
from $N=2$ the two agree to between $3\times10^{-5}$ and
$9\times10^{-4}$. The convergence statements, the benchmark of
Table~\ref{tab:benchmark3} and the simulations below use the explicit
form; the conditioning and the block encoding describe the descriptor
form.

\begin{table*}[t]
  \centering
  \begin{ruledtabular}
  \begin{tabular}{lcrrrrr}
    Route & Solves & $\theta_{1}$ (rad) & $\theta_{2}$ (rad) & $V_{1}$ (p.u.)
      & $V_{2}$ (p.u.) & $\lVert x - x^{*}\rVert_{\infty}$ \\
    \colrule
    Fixed point $x^{*}$, FDLF iterated to convergence & --- & $+0.036804$ & $-0.087202$ & $1.012000$ & $0.984958$ & --- \\
    \colrule
    \multicolumn{7}{l}{\emph{Ref.~\cite{soevarsson2022}, iterative}} \\
    \quad Classical FDLF, tol.\ $10^{-5}$ & $5$ & $+0.036804$ & $-0.087202$ & $1.012002$ & $0.984964$ & $5.5\times10^{-6}$ \\
    \quad Quantum, \texttt{ibmq\_quito} & ${\sim}35$ & $+0.036809$ & $-0.087193$ & $1.012005$ & $0.984967$ & $9.2\times10^{-6}$ \\
    \multicolumn{7}{l}{\emph{This work, one solve}} \\
    \quad Exact, $N=1$, $K=1$ ($\mathrm{dim}(T)=8$) & $1$ & $+0.037500$ & $-0.087500$ & $1.012071$ & $0.985462$ & $7.0\times10^{-4}$ \\
    \quad Simulated, $N=1$, $K=1$, $n_{l}=6$ & $1$ & $+0.039564$ & $-0.086345$ & $1.013185$ & $0.985886$ & $2.8\times10^{-3}$ \\
    \quad Simulated, $N=3$, $K=3$, $n_{l}=6$ & $1$ & $+0.037483$ & $-0.086447$ & $1.012651$ & $0.985097$ & $7.5\times10^{-4}$ \\
    \quad Simulated, $N=3$, $K=3$, $n_{l}=16$ & $1$ & $+0.036806$ & $-0.087198$ & $1.012001$ & $0.984960$ & $4.3\times10^{-6}$ \\
    \quad Exact, $N=3$, $K=3$ ($\mathrm{dim}(T)=136$) & $1$ & $+0.036805$ & $-0.087198$ & $1.012000$ & $0.984960$ & $\bm{3.5\times10^{-6}}$ \\
  \end{tabular}
  \end{ruledtabular}
  \caption{The three-bus load flow of Ref.~\cite{soevarsson2022}: the bus
    angles and voltage magnitudes each route returns, and their distance to the
    converged fixed point $x^{*}$ in the $\infty$-norm. The first row is $x^{*}$, the
    fast-decoupled iteration run to convergence. The values of
    Ref.~\cite{soevarsson2022} are converted from degrees to radians and to our
    bus numbering, its buses $2$ and $3$ being our $1$ and $2$. ``Solves'' counts calls to a linear
    solver; each quantum call of Ref.~\cite{soevarsson2022} is followed by a
    readout. \emph{Exact} is a double-precision classical solve of $Tz=b$: the
    vector an error-free quantum linear solver would encode. \emph{Simulated}
    is the hybrid-HHL circuit described in the text, run without noise
    and with exact output probabilities, so its error is the algorithm's alone.
    The selection rule takes the cheapest circuit whose simulated state error
    meets $10\,\%$: for $N=1$, $n_{l}=6$ at pruning tolerance
    $3\times10^{-2}$ ($3{,}513$ two-qubit gates, simulated in Qiskit); for
    $N=3$, $K=3$, $n_{l}=6$ at $10^{-3}$, the passing tolerance with the fewest
    rotations ($16$ qubits). The nine-qubit controlled evolutions of the latter
    cannot be synthesized in practice, so that circuit is replayed operation by
    operation on a state vector. On the six instances Qiskit can build, with up
    to eight of the nine state qubits, the replay agrees with it to
    $5\times10^{-11}$. The $n_{l}=16$ row, without pruning,
    shows the convergence. No quantum row carries a
    sign of its own: Ref.~\cite{soevarsson2022} reads amplitudes as
    $\lVert\Delta P\rVert\sqrt{p}$, which is non-negative by construction, and
    the simulated rows take their signs, and their norm, from the classical solve;
    a Hadamard test against a reference component would recover the signs.}
  \label{tab:benchmark3}
\end{table*}

\subsection{Convergence}
\label{sec:lift_convergence}

The unrolled system solves exactly the truncated recursion
$z_{k}=a+A_{C}z_{k-1}$, $z_{0}=0$, whose degree-one block gives the answer
$x^{(N)}_{k}=x_{0}+[z_{k}]_{1}$; what must be shown is that it stays close to the
exact iteration $x_{k}=G^{k}(x_{0})$ however large $K$ is. We state the result for a
general start $x_{0}$, with the lift expanded at $x_{0}$ as the construction expands
it (here the flat start, $x_{0}=0$). Write $u=x-x_{0}$ and $\tilde{G}(u)=G(x_{0}+u)-x_{0}$,
and let $a$ and $A_{C}$ be the coefficients of the Taylor expansion of
$\Phi_{N}(\tilde{G}(u))$ at $u=0$ up to degree~$N$, so that
\begin{equation}
  \label{eq:lift_remainder}
  \Phi_{N}\bigl(\tilde{G}(u)\bigr) \;=\; a + A_{C}\,\Phi_{N}(u) + R(u),
\end{equation}
with $R(u):=\Phi_{N}(\tilde{G}(u))-a-A_{C}\Phi_{N}(u)$ the Taylor remainder of order
$N+1$; for $x_{0}=0$ these are the $a$ and $A_{C}$ of Eq.~\eqref{eq:deflate}.

\begin{proposition}[convergence of the explicit lift]
  \label{prop:lift_convergence}
  Let $G$ be of class $C^{N+1}$ near a fixed point $x^{*}$ with
  $\rho=\rho(DG(x^{*}))<1$ (the fast-decoupled map is real-analytic wherever $B$ and
  $B'$ are nonsingular and no voltage magnitude vanishes, so only $\rho<1$ restricts
  it). For every $N\ge1$, every $\bar{\rho}\in(\rho,1)$ and every norm on
  $\Rea^{n_{x}}$, there are $\xi_{0}>0$ and $C<\infty$, depending on $N$, $\bar{\rho}$
  and the norm but not on $x_{0}$ or $K$, such that every start with
  $\xi=\lVert x_{0}-x^{*}\rVert<\xi_{0}$ satisfies $x^{(N)}_{1}=x_{1}$ and, for every
  $K\ge1$,
  \begin{equation}
    \label{eq:lift_bound}
    \bigl\lVert x^{(N)}_{K}-x_{K}\bigr\rVert \;\le\; \frac{C\,\xi^{N+1}}{1-\bar{\rho}}.
  \end{equation}
  Moreover, as $K\to\infty$, $x^{(N)}_{K}-x_{K}$ converges geometrically to
  $\Delta_{N}=-\bigl[(I-A_{C})^{-1}R(x^{*}-x_{0})\bigr]_{1}$, which obeys the same
  bound, so that $x^{(N)}_{K}\to x^{*}+\Delta_{N}$.
\end{proposition}

\begin{proof}
  Three facts are used.\newline (a)~\emph{The exact orbit stays near $x^{*}$.} Choose a norm
  in which $\lVert DG(x^{*})\rVert\le(\rho+\bar{\rho})/2$. Since $DG$ is continuous,
  $\lVert G(x)-x^{*}\rVert\le\bar{\rho}\,\lVert x-x^{*}\rVert$ in that norm on a ball
  about $x^{*}$, which $G$ therefore maps into itself; for a start in a smaller ball
  and with $c\ge1$ a norm-equivalence constant,
  $\lVert x_{k}-x^{*}\rVert\le c\,\bar{\rho}^{\,k}\xi$ for every $k$
  (see the proof of Ostrowski's local-convergence theorem for
  fixed-point iterations, Theorem~10.1.3 in Ref.~\cite{OrtegaRheinboldt2000}). Hence $u_{k}=x_{k}-x_{0}$ obeys
  $\lVert u_{k}\rVert\le(c+1)\,\xi$.\par\smallskip
  (b)~\emph{The remainder is of order $\xi^{N+1}$.} The map $u\mapsto\Phi_{N}(\tilde{G}(u))$ is
  of class $C^{N+1}$, with derivatives bounded uniformly in $\lVert u\rVert\le(c+1)\xi_{0}$
  and in $x_{0}$, for $\xi_{0}$ small enough that the ball of radius $(c+2)\xi_{0}$ about
  $x^{*}$ lies where $G$ is of class $C^{N+1}$; $R$ is its Taylor remainder of order
  $N+1$ at $u=0$ (its degree-$N$ Taylor polynomial being $a+A_{C}\Phi_{N}(u)$
  by the definition of $a$ and $A_{C}$, since $\Phi_{N}(u)$ lists every monomial of
  degree $1$ to $N$), so Taylor's theorem with the integral remainder gives
  $\lVert R(u)\rVert\le c_{R}\lVert u\rVert^{N+1}$ there, with
  $c_{R}=\sup\lVert D^{N+1}(\Phi_{N}\circ\tilde{G})(v)\rVert/(N+1)!$ over
  $\lVert v\rVert\le(c+1)\xi_{0}$ and over $x_{0}$, finite since these derivatives are
  continuous on a compact set; and $R$ is Lipschitz there, with constant
  $L_{R}=\sup\lVert DR\rVert$, by the mean-value inequality.\par\smallskip
  (c)~\emph{The powers of $A_{C}$ decay geometrically.} Write
  $u^{\beta}=\prod_{i}u_{i}^{\beta_{i}}$ for a multi-index $\beta$, so that
  $\Phi_{N}(u)$ lists the monomials $u^{\beta}$ with $1\le|\beta|\le N$ and the row of
  $A_{C}$ indexed by $\beta$ holds the Taylor coefficients of degree $1$ to $N$ of
  $\tilde{G}(u)^{\beta}$. At $x_{0}=x^{*}$, $\tilde{G}(0)=0$, so each factor of
  $\tilde{G}(u)^{\beta}$ starts at degree one and the product has no term of degree
  below $|\beta|$: $A_{C}$ is block triangular
  in the degree, with degree-$j$ diagonal block $S_{j}(J)$, $J=DG(x^{*})$, defined by
  $\Phi_{j}(Ju)=S_{j}(J)\,\Phi_{j}(u)$ on the monomials $\Phi_{j}$ of degree $j$. The
  map $S_{j}$ is multiplicative, $S_{j}(MM')=S_{j}(M)S_{j}(M')$, and its entries are
  homogeneous polynomials of degree $j$ in those of its argument, so
  for every integer $p\ge1$,
  $\lVert S_{j}(J)^{p}\rVert=\lVert S_{j}(J^{p})\rVert\le c_{j}\lVert J^{p}\rVert^{j}$;
  taking $p$-th roots and letting $p\to\infty$, Gelfand's formula gives
  $\rho(S_{j}(J))\le\rho^{j}$. Since the spectrum of a block-triangular matrix is the
  union of those of its diagonal blocks, and the degree-one block is $J$ itself,
  $\rho(A_{C})=\rho$ at $x_{0}=x^{*}$. Choose a norm $\lVert\cdot\rVert_{\ast}$ on $\Rea^{d_{N}}$ in which
  $\lVert A_{C}\rVert_{\ast}\le(\rho+\bar{\rho})/2$ at
  $x_{0}=x^{*}$; such a norm exists by Lemma~5.6.10 in
  Ref.~\cite{HornJohnson2013}, with the matrix norm constructed being
  induced by a vector norm (the 1-norm after a similarity). The
  entries of $A_{C}$ are polynomials in
  $G(x_{0})-x_{0}$ and in the derivatives of $G$ at $x_{0}$ of order at most $N$,
  hence continuous in $x_{0}$, so $\lVert A_{C}\rVert_{\ast}\le\bar{\rho}$ for
  $x_{0}$ close enough to $x^{*}$.

  Let now $\xi_{0}$ be small enough for (a) to (c). Since $\Phi_{N}(0)=0$, the solution of
  $Tz=b$ has $z_{0}=0=\Phi_{N}(u_{0})$, and Eq.~\eqref{eq:lift_remainder} along the
  orbit, $u_{k}=\tilde{G}(u_{k-1})$, gives for $w_{k}=z_{k}-\Phi_{N}(u_{k})$ the recursion
  $w_{k}=A_{C}w_{k-1}-R(u_{k-1})$, $w_{0}=0$, so
  \begin{equation*}
    \begin{aligned}
    w_{K} =& -\sum_{j=0}^{K-1}A_{C}^{\,K-1-j}R(u_{j}),\\
    \lVert w_{K}\rVert_{\ast} \le& \sum_{j=0}^{K-1}\bar{\rho}^{\,K-1-j}\,c'\,\xi^{N+1}
    \le\frac{c'\,\xi^{N+1}}{1-\bar{\rho}},
    \end{aligned}
  \end{equation*}
  with $c'$ collecting $c_{R}(c+1)^{N+1}$ and a norm-equivalence constant. Since
  $[\Phi_{N}(u)]_{1}=u$, the degree-one block of $w_{K}$ is $x^{(N)}_{K}-x_{K}$, which
  gives Eq.~\eqref{eq:lift_bound}, with $C$ collecting $c'$ and the constant that
  bounds the degree-one block in $\lVert\cdot\rVert$ by $\lVert\cdot\rVert_{\ast}$; and
  $w_{1}=-R(0)=0$ gives $x^{(N)}_{1}=x_{1}$.
  Finally, $u_{j}\to u^{*}=x^{*}-x_{0}$ geometrically by~(a) and $R$ is Lipschitz,
  with constant $L_{R}$, so $\lVert R(u_{j})-R(u^{*})\rVert_{\ast}\le L_{R} c\,\bar{\rho}^{\,j}\xi$ up
  to a norm-equivalence constant; hence
  $\lVert w_{K}+\sum_{i<K}A_{C}^{\,i}R(u^{*})\rVert_{\ast}\le K L_{R} c\,\xi\,\bar{\rho}^{\,K-1}$,
  and the tail $\sum_{i\ge K}A_{C}^{\,i}R(u^{*})$ is at most
  $\bar{\rho}^{\,K}\lVert R(u^{*})\rVert_{\ast}/(1-\bar{\rho})$, so
  $w_{K}\to-(I-A_{C})^{-1}R(u^{*})$ at the rate $\mathcal{O}(K\bar{\rho}^{\,K})$; its
  degree-one block is $\Delta_{N}$, and $\lVert R(u^{*})\rVert\le c_{R}\,\xi^{N+1}$.
\end{proof}

The radius $\xi_{0}$ exists but is not evaluated, so whether the conclusion holds
from a given start is checked numerically: the explicit lift converges from the flat
start on the three-bus system and on IEEE case9 to case57, where the iteration
contracts, with an error that stays flat in $K$ near its floor: the lifted
answer at $K=30$ lies $1.5\times10^{-2}$ from $x^{*}$ at $N=1$ and $8.9\times10^{-4}$ at
$N=2$ on case9, $5.4\times10^{-3}$ and $5.1\times10^{-4}$ on case14, and
$4.6\times10^{-3}$ and $2.7\times10^{-2}$ at $N=1$ on case30 and case57, $5$ to $270$
times the tolerance of Sec.~\ref{sec:pf_verdict}; reaching that tolerance needs a
start closer to the solution, where the floor falls as
$\lVert x_{0}-x^{*}\rVert^{N+1}$, or a higher degree, which helped on case9 and
case14 but need not help in general. It does not
converge on IEEE case118 in the all-PQ iteration, where the iteration is
expansive. Close to $x^{*}$ the construction adds no condition beyond
$\rho<1$. From a given start, convergence in $K$ requires $\rho(A_{C})<1$ for the
matrix expanded at that start; the proposition guarantees it only for $\xi<\xi_{0}$, and
it can fail inside the basin of attraction of the iteration. Both $\xi_{0}$ and $C$
depend on $N$, and at a fixed start raising $N$ need not reduce the error and can
lose convergence. Bounds of this kind are known for truncated Carleman linearization
of differential equations~\cite{ForetsPouly2017,Amini2021,LiuKolden2021} and,
uniformly in the number of steps, for polynomial maps under contraction
assumptions~\cite{LiuML2024,WuLi2026};
Proposition~\ref{prop:lift_convergence} is the standard perturbation argument for
the analytic fast-decoupled map expanded at the start.

\emph{Against a published benchmark.} The three-bus system is the one on which
the first hardware study of quantum power flow was run~\cite{soevarsson2022},
which reports a converged load flow by a classical and by a quantum route; its
buses $2$ and $3$ are our $1$ and $2$. At $N=1$, $K=1$ our lifted solve
reproduces that work's first fast-decoupled iteration in the angles to
$5\times10^{-11}$; the voltages differ by $7\times10^{-3}$ because it updates both
half-steps from the same angles, a standard variant with the same fixed point.
Table~\ref{tab:benchmark3} scores every route against that fixed point. One
lifted solve at $N=3$, $K=3$ lands $3.5\times10^{-6}$ from it, against
$5.5\times10^{-6}$ for the published classical iteration and $9.2\times10^{-6}$
for the published quantum route. That row is an exact solve of the
$136$-dimensional lifted system, the vector an error-free quantum linear solver
would encode, so it shows that removing the loop costs no accuracy; the
published quantum route reaches $10^{-5}$ on a noisy device because its outer
iteration absorbs the error of each inexact solve, with seven times as many
iterations as the classical one, and removing the loop removes that correction,
so a single readout must carry the whole precision. That is the cost
Sec.~\ref{sec:criterion} prices.

The noiseless simulations of the emitted circuit show the error that
is due to the algorithm choice itself. The inversion is a phase-estimation HHL in the
eigenvalue-informed (hybrid) form of Refs.~\cite{Yalovetzky2024,Morgan2025}: an
$n_{l}$-qubit eigenvalue register, a conditional rotation tabulated per register
bin with $C=\lambda_{\min}$, the smallest eigenvalue carrying weight in
$\ket{b}$, and bins of weight below a pruning tolerance dropped. For instances
this small, the spectral data are computed classically, standing in for the
eigenvalue-estimation stage of the hybrid method, which is admissible because
the simulations test the construction and claim no advantage. On the three-bus
system, at the six-qubit eigenvalue register the selection rule picks,
the circuits land $2.8\times10^{-3}$ ($N=1$) and $7.5\times10^{-4}$
($N=3$, $K=3$) from $x^{*}$, and enlarging the register drives the latter toward
the exact solve: $1.1\times10^{-5}$ at thirteen eigenvalue qubits and
$4.3\times10^{-6}$ at sixteen, $26$ qubits in all. These simulations use exact
output probabilities; at a precision of $10^{-5}$ the shots alone would number of
order $1/\epsilon^{2}=10^{10}$, which is the floor the criterion prices.

\subsection{Conditioning}
\label{sec:lift_conditioning}

Unrolling costs conditioning, mildly. On IEEE case9 to case57 in the XB
formulation, the descriptor trajectory system at $K=2$ has $\kappa(T)/\kappa(B)$
between $3.2$ and $4.1$ at $N=1$, with no growth in $m$, and between $10.6$ and
$13.5$ at $N=2$, growing as $m^{0.114}$; the BB formulation, where $B=B'$, grows as
$m^{0.234}$ at $N=2$. The trajectory system therefore
inherits the growth of the condition numbers measured in Sec.~\ref{sec:pf_verdict},
with a small extra factor that only widens the gap found there. The ratio of $8.71$
on IEEE~118 at $N=1$ is partly a denominator effect, XB having lowered $\kappa(B)$
to $601$ while $\kappa(B')=1736$, against which the ratio is $3.0$, and partly a
convergence effect: the lift's linear block has spectral radius $\rho(J_{1})=2.10$
there in the all-PQ iteration, so $\kappa(T)$ grows by a nearly constant step with
$K$ instead of saturating.

\subsection{Block encoding and the sparse-access oracle}
\label{sec:lift_encoding}

$T$ is a sum of two Kronecker products, so only two blocks need encoding
whatever $K$ is, and the $K$-dependence collapses into the shift $L$, an
incrementer costing $\mathcal{O}(\log K)$. The encoding is exact to machine
precision, with unitarity and block errors below $10^{-15}$ on the three-bus system at
$N=2$ and $3$, and a subnormalization of the order of the maximum row sparsity.

The sparse-access oracle computes the row and column index maps arithmetically,
from the multi-index enumeration and an edge coloring of the sparsity
pattern, and is verified exactly on $91{,}512$ index pairs; the structure of the
lift therefore needs no quantum random access memory. Its entries do: they are
polynomials in the branch susceptances, $\mathcal{O}(m)$ numbers that are data,
and a read-only memory over them costs $\mathcal{O}(m)$ gates per
query~\cite{Babbush2018}, or $\mathcal{O}(\sqrt{m})$ non-Clifford gates, still
with $\mathcal{O}(m)$ Clifford gates, with as many
ancillas~\cite{Low2024}, a trade-off that an unconditional
gate-counting bound shows to be optimal up to logarithms for arbitrary
data~\cite{Low2024}. The non-Clifford gates per query of a real grid
loaded by a circuit therefore grow at least as $m^{1/2}$ (and all
gates at least as $m$), which Sec.~\ref{sec:pf_verdict} counts; an
operator with no data, such as the Poisson stencil of
Sec.~\ref{sec:generality}, has a purely arithmetic oracle.

\bibliography{refs}

\end{document}